\documentclass[11pt,english]{article}
\usepackage{jheppub}
\usepackage{lmodern}
\usepackage[T1]{fontenc}
\usepackage{xcolor}
\usepackage[table,dvipsnames]{xcolor}
\usepackage{amsmath}
\usepackage{amssymb}
\usepackage{cancel}
\usepackage{stackrel}
\usepackage{graphicx} 
\usepackage{setspace}
\usepackage{colortbl}
\usepackage{mathtools}
\usepackage{multirow}
\usepackage{subcaption}

\usepackage{physics}
\usepackage{bm}

\numberwithin{equation}{section}
\usepackage[capitalise, english]{cleveref}
\hypersetup{
  linkcolor  = mylinkcolor,
  citecolor  = mycitecolor,
  urlcolor   = myurlcolor,
  colorlinks = true
}

\makeatletter

\usepackage{longtable}
\usepackage[font=small,labelfont=sc]{caption}
\usepackage[]{subcaption}
\usepackage{float}
\usepackage[compat=1.1.0]{tikz-feynman}
\tikzfeynmanset{warn luatex=false}
\usepackage[normalem]{ulem}
\usepackage{geometry}
\usepackage{mathbbol}
\usepackage{booktabs}
\hypersetup{
linkcolor=purple,
urlcolor=purple,
citecolor=purple,
linktocpage=true
}

\newcolumntype{L}[1]{>{\raggedright\arraybackslash}p{#1}}
\newcolumntype{C}[1]{>{\centering\arraybackslash}p{#1}}
\definecolor{darkred}{rgb}{0.6,0,0}
\definecolor{darkpurple}{rgb}{0.5,0,0.5}

\def\z2{$\mathbb{Z}_2$}
\def\z3{$\mathbb{Z}_3$}
\def\321{$SU(3)_c \times SU(2)_L \times U(1)_Y$}

\def\555{\ensuremath{SU(5)^3}}

\def\24{\ensuremath{\mathbf{24}}}

\def\SU15#1{\ensuremath{\mathbf{#1}}}
\providecommand{\GeV}{\mathrm{GeV}}
\providecommand{\MeV}{\mathrm{MeV}}

\providecommand{\TeV}{\mathrm{TeV}}

\definecolor{ForestGreen}{RGB}{34,139,34}

\newcommand{\marcanc}[1]{\begingroup\let\oldcref\cref\def\cref##1{\mbox{\oldcref{##1}}}\color{orange}\sout{#1}\endgroup}

\newcommand{\LambdaQCD}{\Lambda_{\mathrm{QCD}}}

\newcommand{\NDW}{N_{\textrm{DW}}}

\title{\boldmath Axions from the flavour deconstruction of QCD}

\author[a]{Mario Fern\'andez Navarro,}
\author[b]{Marta Fuentes Zamoro,}
\author[c,d]{Marko Pesut}
\author[e]{and Xavier Ponce D\'iaz}
\affiliation[a]{Physik-Institut, Universitat Z\" urich, 8057 Z\" urich, Switzerland }
\affiliation[b]{Departamento de F\'isica Te\'orica and Instituto de F\'isica Te\'orica UAM/CSIC, \\
Universidad Aut\'onoma de Madrid, Cantoblanco, 28049, Madrid, Spain}
\affiliation[c]{PSI Center for Neutron and Muon Sciences,
5232 Villigen PSI, Switzerland}
\affiliation[d]{DAMTP, University of Cambridge, Wilberforce Road, Cambridge CB3 0WA}
\affiliation[e]{Department of Physics, University of Basel, Klingelbergstrasse 82,
CH-4056 Basel, Switzerland}

\emailAdd{mario.fernandeznavarro@physik.uzh.ch}
\emailAdd{marta.zamoro@uam.es}
\emailAdd{mp2296@cam.ac.uk}
\emailAdd{xavier.poncediaz@unibas.ch}

\abstract{%
Flavour deconstruction addresses fermion hierarchies by introducing distinct gauge sectors for different fermion families, from which the gauge interactions of the Standard Model emerge. When applied to QCD, we show that this framework generically requires one axion for each colour group to fully solve the strong CP problem, naturally leading to a multi-axion theory. In this paper, we study the axion parameter space arising from the partial $SU(3)_{12}\times SU(3)_3$ and complete $SU(3)_1\times SU(3)_2\times SU(3)_3$ deconstructions of QCD. We find a rich spectrum, including light photophobic axions that can be tested through coloron searches, heavy states accessible to collider searches and, for non-universal anomaly coefficients, light axions to the left of the canonical QCD band. In the complete deconstruction, all three axions can instead be collectively displaced to its right by many orders of magnitude. Moreover, we show that the non-standard states can dominate dark matter even when a QCD-like axion is present, motivating searches beyond the usual QCD targets. We also find that collective displacement can alleviate sensitivity to explicit PQ breaking while increasing sensitivity to PQ-preserving sources of CP violation. Finally, we construct UV completions in which the same heavy fermions generate the axion anomalies and CKM mixing, directly connecting the axion decay constants to the scales of flavour deconstruction.
}

\makeatother

\usepackage{babel}
\begin{document}
\vspace*{-1cm}
\begin{flushright}
ZU-TH 45/26\\
IFT-UAM/CSIC-26-168
\end{flushright}
\vspace*{-2cm}
\makeatletter

\gdef\@fpheader{}
\makeatother

\maketitle \flushbottom

\clearpage
\pagenumbering{arabic}
\setcounter{page}{1}
\allowdisplaybreaks

\section{Introduction}

The strong CP problem concerns the apparent suppression of CP violation in strong interactions, despite CP being badly broken in the electroweak sector.
The non-observation of a neutron electric dipole moment (nEDM) implies a suppression of the physical parameter \cite{Abel:2020pzs}
\begin{equation}
\bar{\theta}=\theta_{\mathrm{QCD}}+\arg \det (Y_{u}Y_{d})\lesssim10^{-10}\,.
\end{equation}
Ultraviolet solutions based on CP symmetry are generally sensitive to the complete structure of new physics below the heavy scale of spontaneous CP breaking. In contrast, the axion stands as the canonical infrared solution: it solves the strong CP problem irrespective of generic CP-violating UV physics, provided it does not break the global Peccei-Quinn (PQ) symmetry~\cite{Peccei:1977hh,Peccei:1977ur}, whose spontaneous breaking gives rise to the axion as a pseudo-Goldstone boson~\cite{Weinberg:1977ma,Wilczek:1977pj}.
The presence of generic PQ-breaking effects in the form of higher-dimensional operators is expected from quantum gravity, and achieving a fundamental PQ symmetry sufficiently protected from such breaking effects is the so-called ``quality problem''~\cite{Georgi:1981pu,Dine:1986bg,Barr:1992qq,Holman:1992us,Kamionkowski:1992mf,Ghigna:1992iv}. Well-motivated solutions include accidental PQ symmetries emerging from elaborate four-dimensional gauge sectors~\cite{Chun:1992bn,Babu:1992cu,Barr:1992qq,Babu:2002ic,Dias:2002gg,Cheung:2010hk,Duerr:2017amf,DiLuzio:2017tjx,Fukuda:2017ylt,Ibe:2018hir,Ardu:2020qmo,Darme:2021cxx,Qiu:2023los,Babu:2026yqp,Babu:2026rbh,Davighi:2026khn,DiLuzio:2026vhj}, or PQ symmetries emerging as a consequence of higher-dimensional gauge invariance~\cite{Choi:2003wr,Flacke:2006ad,Cox:2019rro,Craig:2024dnl,Reece:2025thc,Loladze:2025uvf,Petrossian-Byrne:2025mto,Craig:2026dcb,Petrossian-Byrne:2026zwl,FernandezNavarro:2026bed,Biswas:2026ekq}.

An alternative source of PQ breaking effects that destabilises the axion potential emerges in the presence of new instanton effects beyond QCD~\cite{Rubakov:1997vp,Berezhiani:2000gh,Hook:2014cda,Gherghetta:2016fhp,Agrawal:2017ksf,Gaillard:2018xgk,Fuentes-Martin:2019bue,Buen-Abad:2019uoc,Csaki:2019vte,DiLuzio:2021pxd,Kivel:2022emq,Chen:2021jcb,Kondo:2025hdc,Lee:2026umy}. The aforementioned theories that protect the axion potential from gravitational PQ breaking generally do not prevent such new instanton effects, but rather assume that the QCD axion is not coupled to new strong sectors and that QCD itself does not emerge from a non-trivial embedding in the UV, which typically provide new sizeable instanton sources. Fortunately, unlike gravitational breaking, the PQ-breaking induced by non-trivial embeddings/extensions of QCD can be more reliably estimated and computed.

In this paper we point out that the class of theories of flavour known as \textit{flavour deconstruction}~\cite{Li:1981nk,Barbieri:2023qpf,Bordone:2017bld,FernandezNavarro:2023rhv,Davighi:2023evx,Davighi:2023iks,FernandezNavarro:2023hrf,FernandezNavarro:2024hnv}, generically features such new instanton effects that destabilise the axion potential whenever they consider the flavour deconstruction of QCD. This framework postulates that the gauge symmetry of the Standard Model (SM) emerges as the diagonal subgroup of a larger gauge symmetry that contains a separate factor for each fermion family. These theories have attracted increasing attention in recent years because they allow a dynamical origin of fermion mass hierarchies and CKM mixing based on gauge symmetry arguments~\cite{Allanach:2018lvl,Davighi:2022bqf,Davighi:2022fer}, while predicting gauge bosons protected by accidental $U(2)$ flavour symmetries that can exist at the TeV scale \cite{Allwicher:2023shc} and be the target of current and future particle physics experiments \cite{Allwicher:2025bub,Aebischer:2022oqe,Davighi:2023xqn,Davighi:2023evx}. Interesting connections with the electroweak hierarchy problem~\cite{Davighi:2023evx,Covone:2024elw,Pesut:2025ook,Davighi:2025icd},
grand unification~\cite{FernandezNavarro:2023hrf}
and cosmology~\cite{Fabri:2025fsc,Pesut:2026fyl,Greljo:2019xan}
are currently being explored, while implications for the strong CP
problem remain comparatively less studied
~\cite{Agrawal:2017evu,Fuentes-Martin:2019bue, Bera:2026avm}. Ref.~\cite{Fuentes-Martin:2019bue} considered the implications of the  $SU(4)_{3}\times SU(3)_{12} $ symmetry in a 4321 model for an axion solution to the strong CP problem, while its analysis is restricted to a single benchmark of vev and gauge coupling motivated by the so-called $B$-meson anomalies. Instead, we study here the more general implications of the flavour deconstruction of QCD,
\begin{equation}
G\supset SU(3)_{1}\times SU(3)_{2}\times SU(3)_{3}\xrightarrow{v_{12}}SU(3)_{12}\times SU(3)_{3}\xrightarrow{v_{23}}SU(3)_{1+2+3\equiv\mathrm{QCD}}\,,
\label{eq:qcdfromuv}
\end{equation}
while $SU(2)_{L}$ and $U(1)_{Y}$ are assumed to remain universal. The flavour deconstruction of QCD suffices to explain the origin of small CKM mixing in the SM, and is a fundamental component of more elaborate theories of flavour deconstruction based on the 4321 gauge symmetry~\cite{Greljo:2018tuh,Cornella:2019hct,Cornella:2021sby}, the Pati-Salam cubed~\cite{Bordone:2017bld,Bordone:2018nbg}, electroweak-flavour unification \cite{Davighi:2022bqf} or the $SU(5)^{3}$ gauge symmetries~\cite{FernandezNavarro:2023hrf}. We will first explore the implications of the partial deconstruction $SU(3)_{12}\times SU(3)_{3}$ where the first two families remain flavour universal, and later extend our analysis to the complete flavour deconstruction of QCD.

Since QCD emerges as the diagonal subgroup of a larger strong sector in the UV, a single axion potential coupled to the diagonal QCD is 
destabilised: the UV theory contains two or three generic sources of strong CP violation, $\bar{\theta}_{i=1,2,3}$, depending on whether the first two families remain universal or not. In either case, one axion may be introduced to relax the diagonal QCD parameter $\bar{\theta}_{\parallel}=\bar{\theta}_{1}+\bar{\theta}_{2}+\bar{\theta}_{3}$, but the orthogonal parameter(s) $\bar{\theta}_{\perp}$ remain and generically re-introduce the strong CP problem $\Delta\bar{\theta}\propto\bar{\theta}_{\perp}$. These new contributions arise because a single QCD axion unavoidably couples to at least one of the flavour-deconstructed UV factors and is therefore sensitive to instanton effects from the broken directions orthogonal to QCD. These contributions are generally present even if the PQ symmetry is protected against explicit breaking by quantum gravity.

Nevertheless, because the gauge symmetry contains a finite set of at most three strong sectors $SU(3)_{i=1,2,3}$, one for each generation, the strong CP problem can be solved with at most three
axions, one associated with each sector.
Therefore, implementing an axion solution to strong CP in the framework of flavour deconstruction naturally leads to a multi-axion system containing two or three physical axion states associated with the solution to strong CP. We shall see that the phenomenology of these states is strongly controlled by the values of the gauge couplings and symmetry breaking vevs of the theory, giving rise to a rich multi-axion spectrum capable of effectively realising both QCD-PQ (where a PQ symmetry effectively broken only by QCD exists) and general-PQ (where all PQ symmetries experience significant breaking beyond QCD) scenarios, as recently analysed in Ref.~\cite{FernandezNavarro:2026cyu}. This opens the possibility of discovering axions to the left and to the right of the traditional QCD line while bringing new correlations with collider searches of the flavour deconstruction gauge bosons (here the coloron) and a specific, computable framework where multi-axion dark matter can be realised.

As this paper is rather long and detailed, we provide some extended guidance on the structure of the paper. Our aim is that the reader can then navigate through the different sections and be able to identify particular details when these are not completely obvious from section titles alone. With this in consideration, the paper is organised as follows:
\begin{itemize}
    \item In \cref{sec:dec_2}, we introduce the $SU(3)_{12}\times SU(3)_{3}$ flavour deconstruction of QCD, discuss its implications for strong CP and study the resulting two-axion system, its instanton potential and its phenomenology. We commonly use $SU(3)^2$ as shorthand for this partial deconstruction. This section serves as a pedagogical, bottom-up introduction to the idea of flavour deconstruction and its implications for strong CP and axions. It gives a more minimal and predictive framework to identify the main phenomenological features, understand the important role of the gauge structure and the matching conditions, highlight the differences between QCD-like, heavy, light and photophobic or light and photophilic axions. It also emphasises experimental breadth and complementarity between axion searches and high-energy coloron searches, which are able to test otherwise inaccessible regions of parameter space, and it also identifies the crucial differences between universal and non-universal anomaly $E/N$ coefficients. The results here are supported by the small-instanton calculations developed in Appendix \ref{app:small_instantons}, while Appendix~\ref{app:single_axion} expands upon the need for more than one axion to solve strong CP.
    \item In~\cref{sec:dec_3}, we move on to discuss the complete deconstruction $SU(3)_{1} \times SU(3)_{2} \times SU(3)_{3}$, commonly using the shorthand $SU(3)^3$. This section builds upon \cref{sec:dec_2} and assumes the reader is familiar with much of what has already been introduced there. It comments on the extended gauge symmetry, its implications for Yukawa couplings, matching conditions and axion potential, resulting in a three-axion system. It focuses then on the phenomenon of \textit{collective displacement}, where all the three axions are displaced from the QCD band, which is quantified through the sum rule framework of Ref.~\cite{FernandezNavarro:2026cyu}. This effect is much more generic and phenomenologically relevant for $SU(3)^3$ than for $SU(3)^2$, so we refer readers most interested in this effect to this section. Here we also discuss the PQ quality of the theory, distinguishing between PQ-breaking and PQ-preserving contributions to the axion potential, both of which crucially depend on collective displacement, and are supported by the quality analysis developed in Appendix \ref{app:quality}.
    \item The previous sections introduce the theory while remaining agnostic of the origin of the PQ anomalies and the quark mixing operators in flavour deconstruction. \cref{sec:UV_completions} addresses both aspects through the same UV physics: the same heavy quarks that induce the PQ anomalies also generate the effective operators for quark mixing. We find this an intriguing and novel idea that connects the axion decay constants to the scales of flavour deconstruction, increasing predictivity and constraining the phenomenology developed in Sections \ref{sec:dec_2} and  \ref{sec:dec_3}. Further details on different PQ charge options and induced axion-quark couplings are developed in Appendix \ref{app:ALP}.
    \item \cref{sec:cosmo} is instead dedicated to the cosmology of the axion sector, allowing us to estimate the dark matter abundances of the separate axion states. It develops the thermal evolution of the axion potential including QCD and the UV group instantons, and discusses the effects of level crossings, topological defects, and isocurvature bounds. It directly complements the analyses of Sections \ref{sec:dec_2} and  \ref{sec:dec_3} by studying how dark matter fractions are distributed between QCD-like, heavy, light and collectively displaced axions.
    \item Finally, \cref{sec:conclusion} concludes the paper, highlighting our main results along with their significance and broader implications.
\end{itemize}

\section{Deconstructed \texorpdfstring{$SU(3)_{12}\times SU(3)_{3}$}{}}
\label{sec:dec_2}

We first study in detail the case in which the non-universal gauge symmetries discriminate between the third family and the two light families. This structure naturally suppresses renormalisable terms involving third-family and light quarks, thereby generating small CKM mixing. Due to the gauge structure, an axion solution to strong CP generally requires the existence of two axions to relax the respective $SU(3)_i$ $\theta_i$--terms. These two axions populate the axion parameter space, leading to a rich axion phenomenology and complementarity with collider coloron searches.
\subsection{Gauge symmetry and Yukawa couplings}

We initially consider only partial flavour deconstruction of QCD,
\begin{flalign}
SU(3)_{1+2}\times SU(3)_{3}\times SU(2)_{L}\times U(1)_{Y}\,,
\end{flalign}
where third family quarks transform under $SU(3)_{3}$ and light family quarks transform under $SU(3)_{12}$, while the weak and hypercharge sectors remain unchanged. The symmetry breaking down to the diagonal QCD is triggered by the bi-fundamental scalar field $\phi_{23}$ acquiring a vev, such that the symmetry breaking pattern is 
\begin{flalign}
SU(3)_{12}\times SU(3)_{3} \xrightarrow{{\langle\phi_{23}\rangle}}SU(3)_{c}\,.
\end{flalign}
The gauge symmetry above forbids renormalisable Yukawa couplings mixing the third and light families, but they can be induced by higher-dimensional operators involving the bi-fundamental scalar, 
\begin{equation}
Y_{u,d}\sim\left(\begin{array}{cc}
y_{ij}^{u,d} & c_{i3}^{u,d}{\displaystyle \frac{\langle\phi_{23}\rangle}{M_{23}}}\\
c_{3i}^{u,d}{\displaystyle \frac{\langle\phi_{23}\rangle}{M_{23}}} & y_{t,b}
\end{array}\right)\,,\label{eq:partial_Yukawas_effective}
\end{equation}
where $M_{23}$ denotes the cut-off scale of the higher-dimensional
operators. Small CKM mixing is then dynamically generated when the flavour deconstruction is spontaneously broken down to QCD, and can be described in terms of a naturally small parameter $\epsilon_{23}=\langle\phi_{23}\rangle/M_{23}\sim V_{cb}$.
The splitting between $V_{cb}$ and $V_{ub}$, along with a mild suppression for $V_{us}$ will be later generated by a further deconstruction of the $SU(3)_{12}$ factor, while the fermion mass hierarchies are not explained by the deconstruction of QCD alone but would be generated by e.g.~embedding the theory in $\mathrm{PS}^{3}$ or $SU(5)^{3}$ at a high scale \cite{Bordone:2017bld,FernandezNavarro:2023hrf}, or by further deconstructing $SU(2)_{L}$ or $U(1)_{Y}$ at higher energies~\cite{Davighi:2023xqn,FernandezNavarro:2023rhv,Davighi:2022bqf}. In this work, we do not commit to any further layer of deconstruction explaining fermion mass hierarchies and instead retain the deconstruction of QCD, which qualitatively controls the implications for strong CP. We initially work in an effective field theory formalism, remaining agnostic about the origin of $M_{23}$, but we later provide an explicit UV completion which generates
the $M_{23}$ scale from integrating out the heavy vector-like fermions that induce the QCD anomalies for the axions, thereby connecting $M_{23}$ with an axion decay constant.

\subsection{Gauge sector and strong CP problem}

Before the symmetry breaking occurs, the Lagrangian related to the extended gauge sector involves two CP violating terms,
\begin{equation}
\mathcal{L}\supset\frac{\theta_{12}\alpha_{12}}{8\pi}G_{12\mu\nu}^{a}\tilde{G}_{12}^{a\,\mu\nu}+\frac{\theta_{3}\alpha_{3}}{8\pi}G_{3\mu\nu}^{a}\tilde{G}_{3}^{a\,\mu\nu}\,,
\label{eq:2-axion-lag-before-ssb}
\end{equation}
where $\alpha_{i}=g_{i}^{2}/4\pi$ and $\tilde{G}_i^{a\,\mu\nu}=\frac12 \epsilon^{\mu \nu \rho \sigma} G_{i \, \rho \sigma}^a$. These two terms are the equivalent, in flavour deconstruction, of the $\theta$ term in the SM Lagrangian
which gives rise to the strong CP problem, thus suggesting that two
axions are needed in order to relax both $\theta_{i}$ angles. Additionally,
this breaking pattern imposes a matching condition between the gauge
couplings, which reads 
\begin{equation}
g_{s}=\frac{g_{12}g_{3}}{\sqrt{g_{12}^{2}+g_{3}^{2}}}\,,\label{eq:Matching}
\end{equation}
where $g_{s}\sim\mathcal{O}(1)$ is the measured gauge coupling of
QCD,  
enforcing $g_{12,3}> g_{s}$. After diagonalising the gauge boson mass matrix, the heavy colorons, $C_{23\mu}^{a}$, originate as linear combinations from the original gauge fields $G_{i\mu}^{a}$, while $G_{s\mu}^{a}$ is the massless linear combination associated with the diagonal $SU(3)$ gluons of QCD~\cite{Chivukula:2013kw},
\begin{equation}
\left(\begin{array}{c}
G_{s\mu}^{a}\\
C_{23\mu}^{a}
\end{array}\right)=\left(\begin{array}{cc}
\cos\theta_{23} & \sin\theta_{23}\\
-\sin\theta_{23} & \cos\theta_{23}
\end{array}\right)\left(\begin{array}{c}
G_{12\mu}^{a}\\
G_{3\mu}^{a}
\end{array}\right)\,,\qquad\sin\theta_{23}=\frac{g_{12}}{\sqrt{g_{12}^{2}+g_{3}^{2}}}\,.\label{eq:23_fields}
\end{equation}
The heavy coloron acquires a mass through spontaneous symmetry breaking:
\begin{equation}
    M_{C_{23}}=\frac{v_{23}}{\sqrt{2}}\sqrt{g_{12}^2+g_3^2}\,,
\end{equation}
where our convention for the bi-fundamental vev is $\langle \phi_{23}\rangle=\mathbf{1}_{3\times3}v_{23}/\sqrt{2}$. Inserting the fields from \cref{eq:23_fields} into the original Lagrangian, we obtain the effective $\theta$ terms after spontaneous symmetry breaking,
\begin{flalign}
\mathcal{L}  = &\frac{(\theta_{12}+\theta_{3})}{8\pi}\alpha_{s}G_{s\mu\nu}^{a}\tilde{G}_{s}^{a\,\mu\nu} +\frac{1}{8\pi}\left(\theta_{12}\frac{\alpha_{12}^{2}}{\alpha_{12}+\alpha_{3}}+\theta_{3}\frac{\alpha_{3}^{2}}{\alpha_{12}+\alpha_{3}}\right)C_{23\mu\nu}^{a}\tilde{C}_{23}^{a\,\mu\nu} \nonumber \\
 & +\frac{\left(\theta_{3}\alpha_{3}-\theta_{12}\alpha_{12}\right)}{8\pi}\sin\theta_{23}\cos\theta_{23}\left(G_{s\mu\nu}^{a}\tilde{C}_{23}^{a\,\mu\nu}+C_{23\mu\nu}^{a}\tilde{G}_{s}^{a\,\mu\nu}\right)\,.
 \label{eq:2stroncproblem}
\end{flalign}
Gauge matching gives $\theta_{\rm QCD}=\theta_{12}+\theta_3$. For the physical angles $\bar{\theta}_{12}$ and $\bar{\theta}_{3}$, the relation $\bar\theta_{\rm QCD}=\bar\theta_{12}+\bar\theta_3$ also requires the phase of $\det(Y_uY_d)$ to equal the sum of the phases entering the two instanton amplitudes. For generic complex flavour couplings, the texture in \cref{eq:partial_Yukawas_effective} can give $\bar\theta_{\rm QCD}\neq\bar\theta_{12}+\bar\theta_3$. A sufficient condition for alignment at tree level is that both Yukawa matrices are block-upper-triangular in the site basis, so that their determinants factorise into those of the two site blocks. Other textures can also give alignment, for instance when left--right parity enforces Hermitian Yukawa matrices. In the following we assume the block-triangular texture and refer the reader to \cref{app:yukawa_texture_quality} for a discussion of its stability under radiative corrections and matching to the UV completion.

One may attempt to relax this source of strong CP violation by a single QCD axion as in the standard case. However, a single axion coupled to QCD necessarily couples to at least one of the UV $SU(3)_i$ factors, therefore it also couples to the orthogonal coloron direction, and the $\theta$ terms above lead to new contributions that generically destabilise the QCD axion potential and reintroduce the strong CP problem, cf.~\cref{app:single_axion}. Even if the QCD angle is relaxed, the independent UV angles can provide additional sources of CP violation through the nonperturbative dynamics of the broken colour groups. Therefore, we conclude that the simplest QCD-axion solution to the strong CP problem in the partial flavour deconstruction of QCD requires two axions, each relaxing one of the $\theta_{12}$ and $\theta_{3}$ angles, which would make all the CP-violating contributions in \cref{eq:2stroncproblem} vanish, including those involving the coloron.

\subsection{Axions from small instantons} \label{sec:dec2_instantons}
We consider two axions, each of them relaxing one of the $\theta$ terms present in Eq.~\eqref{eq:2-axion-lag-before-ssb},
\begin{equation}
\mathcal{L}\supset \frac{\alpha_{12}}{8\pi}\left(\theta_{12}+\frac{a_{12}}{f_{12}}\right)G_{12\mu\nu}^{a}\tilde{G}_{12}^{a\,\mu\nu}+\frac{\alpha_{3}}{8\pi}\left(\theta_{3}+\frac{a_{3}}{f_{3}}\right)G_{3\mu\nu}^{a}\tilde{G}_{3}^{a\,\mu\nu}\,,
    \label{eq:lag-2axions}
\end{equation}
where $f_{12}$ and $f_3$ stand for the axion decay constants. Notice that this Lagrangian exhibits two $U(1)_{PQ}$ symmetries, $U(1)_{PQ}^{12}$ and $U(1)_{PQ}^{3}$, associated with $a_{12}$ and $a_3$, respectively. These shift symmetries are broken by small size instantons, generating the following potential
\begin{equation}
V(a_{12},a_3) =
-\Lambda_{\text{QCD}}^4 \cos\!\left(
\bar{\theta}_{\text{QCD}} + \frac{a_{12}}{f_{12}} + \frac{a_3}{f_3}
\right) -\Lambda_{12}^4 \cos\!\left(\bar{\theta}_{12} + \frac{a_{12}}{f_{12}}\right)
-\Lambda_3^4 \cos\!\left(\bar{\theta}_3 + \frac{a_3}{f_3}\right),
\label{eq:potential_2_axion}
\end{equation}
where $\bar{\theta}_{\text{QCD}}=\bar{\theta}_{12}+\bar{\theta}_3$
and $\Lambda_I^4=\chi_I(0)$ denotes the zero-temperature susceptibility
of each contribution. 
We evaluate these contributions using the constrained-instanton prescription with two-loop RG improvement, as detailed in \cref{app:susceptibility}. Schematically, the susceptibilities scale as
\begin{equation}
\chi_I(0)\sim v_{23}^4
\left(\frac{8\pi^2}{g_I^2}\right)^6
e^{-8\pi^2/g_I^2}
\frac{\prod_{q\in I}|y_q|}{(16\pi^2)^{n_{f,I}/2}}\,,
\qquad I=12,3\,,
\label{eq:aproxchi}
\end{equation}
where $q\in12$ denotes $(u,d,c,s)$ and $q\in3$ denotes $(t,b)$, with $n_{f,12}=4$ and $n_{f,3}=2$, respectively. The couplings are evaluated at the coloron mass and, for the sake of clarity, we have omitted the dimensionless determinant and running factors in \cref{eq:aproxchi}. 
The susceptibilities hence depend exponentially on the gauge
couplings of the corresponding gauge group and are suppressed by the Yukawas of the quarks charged under each factor. Their competition with the QCD susceptibility determines the mass matrix and the phenomenological regimes discussed in Sect.~\ref{sec:dec_2_param}.

\begin{figure}
    \centering
    \includegraphics[width=\linewidth]{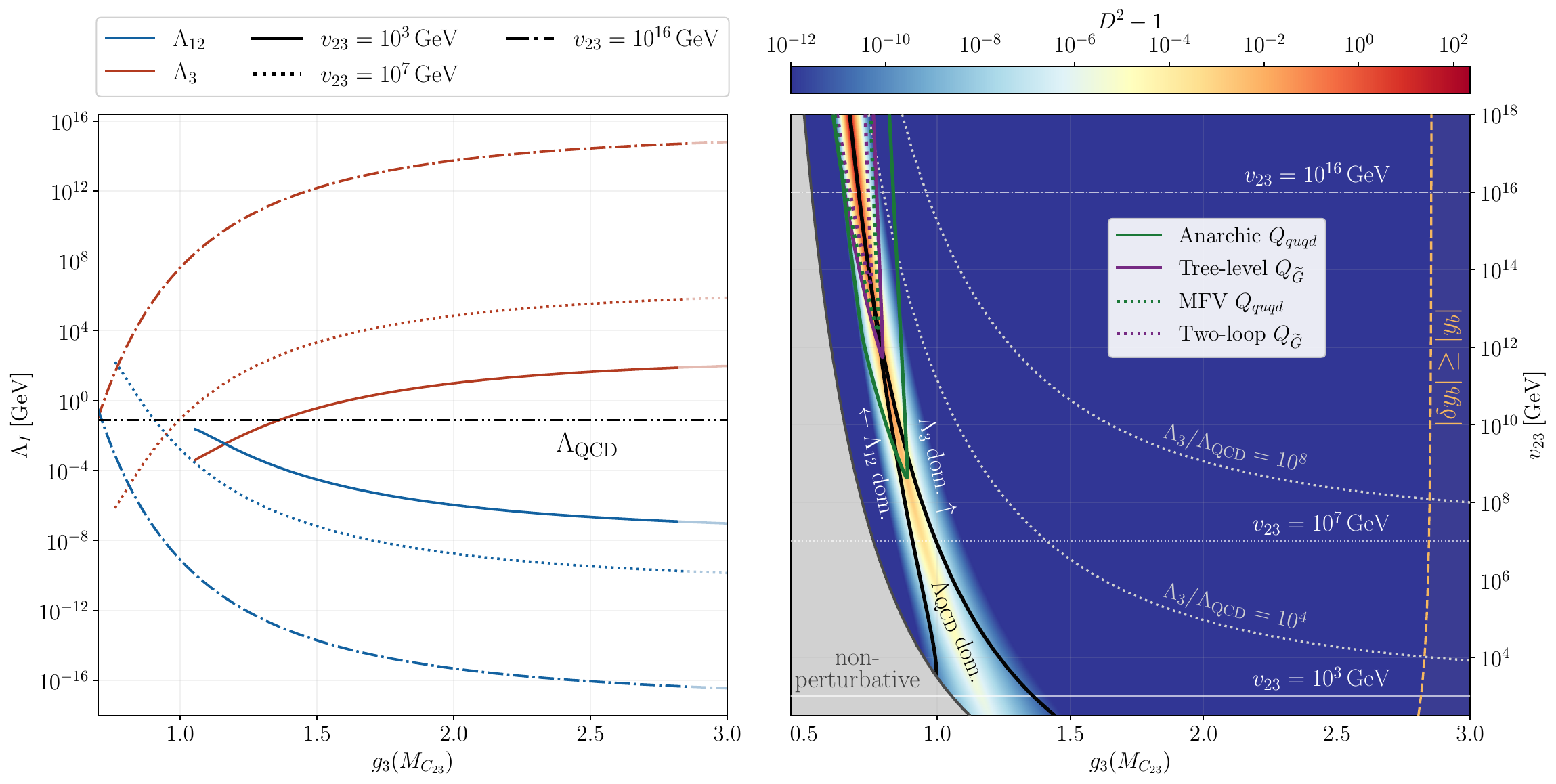}
    \caption{Instanton-induced scales in the
    $SU(3)_{12}\times SU(3)_3$ model at zero temperature. \textit{Left}: $\Lambda_{12}$ (blue) and $\Lambda_3$ (brown) as functions of $g_3(M_{C_{23}})$.
    The fading of each curve indicates the values of $g_3$ above which the instanton contribution to the bottom Yukawa overshoots the observed SM value. \textit{Right}: Black curves separate the regions in the $(g_3(M_{C_{23}}),v_{23})$ plane where different instantons dominate, with dotted white contours indicating selected values of $\Lambda_3$. The coloured curves show where instanton effects can spoil the strong CP solution in the presence of higher-dimensional operators, see \cref{sec:quality_dec_3}, while the dashed orange line marks the threshold beyond which the instanton contribution exceeds the measured bottom Yukawa.
    }
    \label{fig:2-axion-lambda-g3}
\end{figure}

Due to the dependence on the gauge couplings, $\Lambda_{12}^4$ and $\Lambda_3^4$ are not independent quantities.  
Indeed, $g_{12}$, $g_3$ and $g_s$ are related via the matching condition in Eq.~\eqref{eq:Matching}, so there are only two independent parameters, which we choose to be $g_3$ and the vev $v_{23}$. The dependence of $\Lambda_{12}$ and $\Lambda_{3}$ on the gauge coupling $g_3$ is then reflected in Fig.~\ref{fig:2-axion-lambda-g3}, left. Note that both depend heavily on the gauge coupling $g_3$, as a consequence of the exponential suppression present in the instanton amplitudes and the matching condition. For a fixed $v_{23}$, increasing $g_3$ enhances $\Lambda_3$, while $\Lambda_{12}$ is suppressed because $g_{12}$ decreases in order to satisfy the matching condition. Conversely, smaller values of $g_3$ impose higher values of $g_{12}$, which lead to an enhancement of $\Lambda_{12}$, while $\Lambda_3$ is now suppressed. In an intermediate regime of $g_3$, both $\Lambda_{12}$ and $\Lambda_3$ are smaller than $\Lambda_\text{QCD}$. For higher values of $g_3$, the scales show the hierarchy $\Lambda_{12} <\LambdaQCD<\Lambda_{3}$, whereas a region with $\Lambda_{3} <\LambdaQCD<\Lambda_{12}$ is accessible for smaller values of $g_3$ and sufficiently high $v_{23}$. For a fixed value of $g_3$, increasing $v_{23}$ enhances $\Lambda_3$, while $\Lambda_{12}$ becomes more suppressed. This behaviour is a consequence of the running of the strong coupling, $g_s(M_{C_{23}})$, which affects the value of $g_{12}$. In other words, increasing the deconstruction scale does not imply an enhancement of both instanton contributions. However, the intermediate region of $g_3$ (approximately $g_3\in \left(1.0,1.2\right)$) where both $\Lambda_3$ and $\Lambda_{12}$ are smaller than $\Lambda_{\rm QCD}$ becomes progressively narrower as $v_{23}$ increases, until it disappears by $v_{23}\gtrsim 10^{12}\,\mathrm{GeV}$.

The right panel of Fig.~\ref{fig:2-axion-lambda-g3} shows the instanton scale relative hierarchies in the $g_3$-$v_{23}$ plane. Complementary to the left panel of Fig.~\ref{fig:2-axion-lambda-g3}, here we see that $\Lambda_3$ dominates for large $g_3$, while $\Lambda_{12}$ can dominate for small $g_3$ (since $g_{12}$ then
becomes large through the matching condition). There is an intermediate
region in $g_3$ where $\LambdaQCD$ dominates, corresponding roughly
to $1.06\lesssim g_3\lesssim1.4$ at $v_{23}=1\,\mathrm{TeV}$.
This region completely disappears at $v_{23}\sim10^{12}\,\mathrm{GeV}$. For larger $v_{23}$, there exists a narrow region in $g_3$ where both UV instanton scales exceed $\LambdaQCD$. In this region, both axions get their masses from UV instantons and become displaced from the QCD band. Section \ref{sec:Displacement} studies this behaviour in detail through the definition of \textit{collective displacement} $D^2=1+1/(\LambdaQCD^4\Lambda^{-4}_{12}+\LambdaQCD^4\Lambda^{-4}_{3})$ using the sum rule framework developed in Ref.~\cite{FernandezNavarro:2026cyu}. As we increase $v_{23}$ in the $g_3$ region where $\Lambda_3 , \Lambda_{12}>\LambdaQCD$, the two instanton scales grow larger and collective displacement can increase.

However, in the two-axion system of $SU(3)^2$, even GUT-scale deconstruction vevs $v_{23}\sim 10^{16}\,\mathrm{GeV}$ barely reach $D\sim 10$, so the effect has little phenomenological impact. Instead, for $SU(3)^3$, collective displacement can be much larger, the effect becomes phenomenologically very relevant and we present a detailed study in \cref{sec:Displacement}.

On the other hand, collective displacement has implications for the quality of the strong CP solution that we describe in Section \ref{sec:quality_dec_3} and Appendix \ref{app:quality}, but here we anticipate implications for the $SU(3)^2$ scenario. The impact of PQ-breaking operators has to be weighted against the larger instanton scales $\Lambda_{12}$ and $\Lambda_3$ rather than against the smaller $\LambdaQCD$, therefore larger PQ-breaking is required to spoil the solution to strong CP and the gravitational quality problem is ameliorated. However, in this regime the axion potential becomes more sensitive to PQ-preserving sources of CP-violation in the UV, and non-renormalisable operators such as the triple gluonic operator $Q_{\tilde{G}}$ or the chirality-breaking four-quark operator $Q_{quqd}$ (using their SMEFT definitions) with complex coefficients can destabilise the strong CP solution if they are generated in the UV, see also \cite{Kitano:2021fdl,Dine:2022mjw,Bedi:2022qrd,Valenti:2022tsc,Csaki:2023ziz,Bedi:2024wqg}. Since the latter depend on the flavour structure of the UV theory, we include anarchic and MFV-like as two limiting cases, while the former is generated at two-loop order or above in weakly-coupled UV completions, so we include benchmarks with tree-level and two-loop suppression in the coefficients. Fig.~\ref{fig:2-axion-lambda-g3}  right-panel shows that these operators can constrain essentially any meaningful displacement in the $SU(3)^2$ scenario, while the conclusions will be different for $SU(3)^3$.

Finally, at very large $g_3$ values, we find that $SU(3)_3$ small instantons can generate a large non-perturbative contribution to the effective Yukawa coupling of the bottom quark. Both plots of Fig.~\ref{fig:2-axion-lambda-g3} show where this contribution can overcome the observed Yukawa coupling. Note that this happens for large $g_3\gtrsim 2.8$ where the theory is already approaching a non-perturbative regime. Appendix \ref{app:instayb} details the small-instanton calculation of this effect and expands upon its implications. We stress that instanton effects in the bottom Yukawa can be easily suppressed, for instance by including the vector-like quarks (VLQs) needed to UV complete these models, with masses comparable to the deconstruction scale $v_{23}$ (see \cref{fig:instayb_Rb} in \cref{app:instayb}). These regions, and consequently the full range of $g_3$ values, can therefore remain perfectly viable in a full UV completion.

\subsection{Axion parameter space}
\label{sec:dec_2_param}

The axion--photon coupling is one of the most experimentally accessible axion couplings, and its signatures may also reveal the presence of multiple axion species in laboratory searches~\cite{deGiorgi:2025ldc,Grinstein:2026alk}. Even when the UV completion generates no electromagnetic anomaly for the axion, mixing with neutral QCD mesons induces a model-independent contribution to its photon coupling~\cite{GrillidiCortona:2015jxo,Brandt:2026wir}. Combining the UV and QCD contributions gives
\begin{equation}
g_{a\gamma\gamma}^i=\frac{\alpha}{2\pi f_i}\left(\frac{E_i}{N_i}-1.92\right)\equiv \dfrac{C_{a_i \gamma}}{f_{a_i}}\,,
\end{equation}
where $E_i$ and $N_i$ stand for the electromagnetic and QCD anomaly coefficients, respectively. 
 
By expanding the potential of Eq.~\eqref{eq:potential_2_axion} around the minimum at $a_i=\langle a_i\rangle=-f_i\bar{\theta}_i$ for $i=12,3$, we can obtain the squared mass matrix of both axions
\begin{equation}
M_{ij}^2=\frac{\partial^2 V(a_{12}, a_3)}{\partial a_i \partial a_j}\Bigg|_{a_i=\langle a_i \rangle} \Rightarrow \,\, M^2 =
\begin{pmatrix}
\dfrac{\Lambda_{12}^4 + \Lambda_{\text{QCD}}^4}{f_{12}^2} &
\dfrac{\Lambda_{\text{QCD}}^4}{f_{12} f_3} \\[1.2em]
\dfrac{\Lambda_{\text{QCD}}^4}{f_{12} f_3} &
\dfrac{\Lambda_{3}^4 + \Lambda_{\text{QCD}}^4}{f_3^2}
\end{pmatrix}.
\end{equation}
After rotating to the mass basis, these axion states mix. In Ref.~\cite{FernandezNavarro:2026cyu} we showed that the parameter space populated by the two axion system is heavily dependent on the scales $\Lambda$ involved in the potential, as well as on $E/N$. The quantity that determines the position of the axion in the mass--coupling parameter space is the ratio between the two, namely 
\begin{align}
    \label{eq:heavy_line}
\frac{\tilde{g}_{a_H \gamma}^2}{m_H^2}&=\frac{(C_{a_{12}\gamma} \cos\theta f_3+C_{a_3\gamma} \sin\theta f_{12})^2}{f_{12}^2\Lambda_3^4\sin^2\theta+f_3^2\Lambda_{12}^4\cos^2\theta+(f_{12}\sin\theta+f_3\cos\theta)^2\LambdaQCD^4}\, , \\
\label{eq:light_line}
     \frac{\tilde{g}_{a_L\gamma}^2}{m_L^2}&=\frac{(C_{a_{12}\gamma} \sin\theta f_3-C_{a_3\gamma} \cos\theta f_{12})^2}{f_{12}^2\Lambda_3^4\cos^2\theta+f_3^2\Lambda_{12}^4\sin^2\theta+(f_{12}\cos\theta-f_3\sin\theta)^2\LambdaQCD^4} \, ,
     \end{align}
where $\tilde{g}$ denotes the coupling of a mass eigenstate and where $\theta$ is the mixing angle defined as 
\begin{align}
      \tan\theta=\frac{2 f_{12} f_3 \LambdaQCD^4}{f_3^2 (\Lambda_{12}^4 +\LambdaQCD^4) -f_{12}^2(\Lambda_3^4+\LambdaQCD^4)+\Delta}\,,
\end{align}
with $\Delta = \left(4f_{12}^2 f_3^2 \LambdaQCD^8 +(f_3^2 \Lambda_{12}^4-f_{12}^2\Lambda_3^4-(f_{12}^2-f_3^2)\LambdaQCD^4)^2\right)^{1/2}  $.

We consider the scenario in which both axions share the same anomaly coefficient ratios, $E/N$; and the scenario in which this condition is relaxed, allowing for different ratios. In both cases, the spectrum consists of a light and heavy axion. In the first case, both axions must lie to the right of the QCD axion band, while in the second case, the light axion could populate part of the parameter space to the left~\cite{FernandezNavarro:2026cyu}. 
\begin{figure}[ht]
    \centering
    \includegraphics[width=\linewidth]{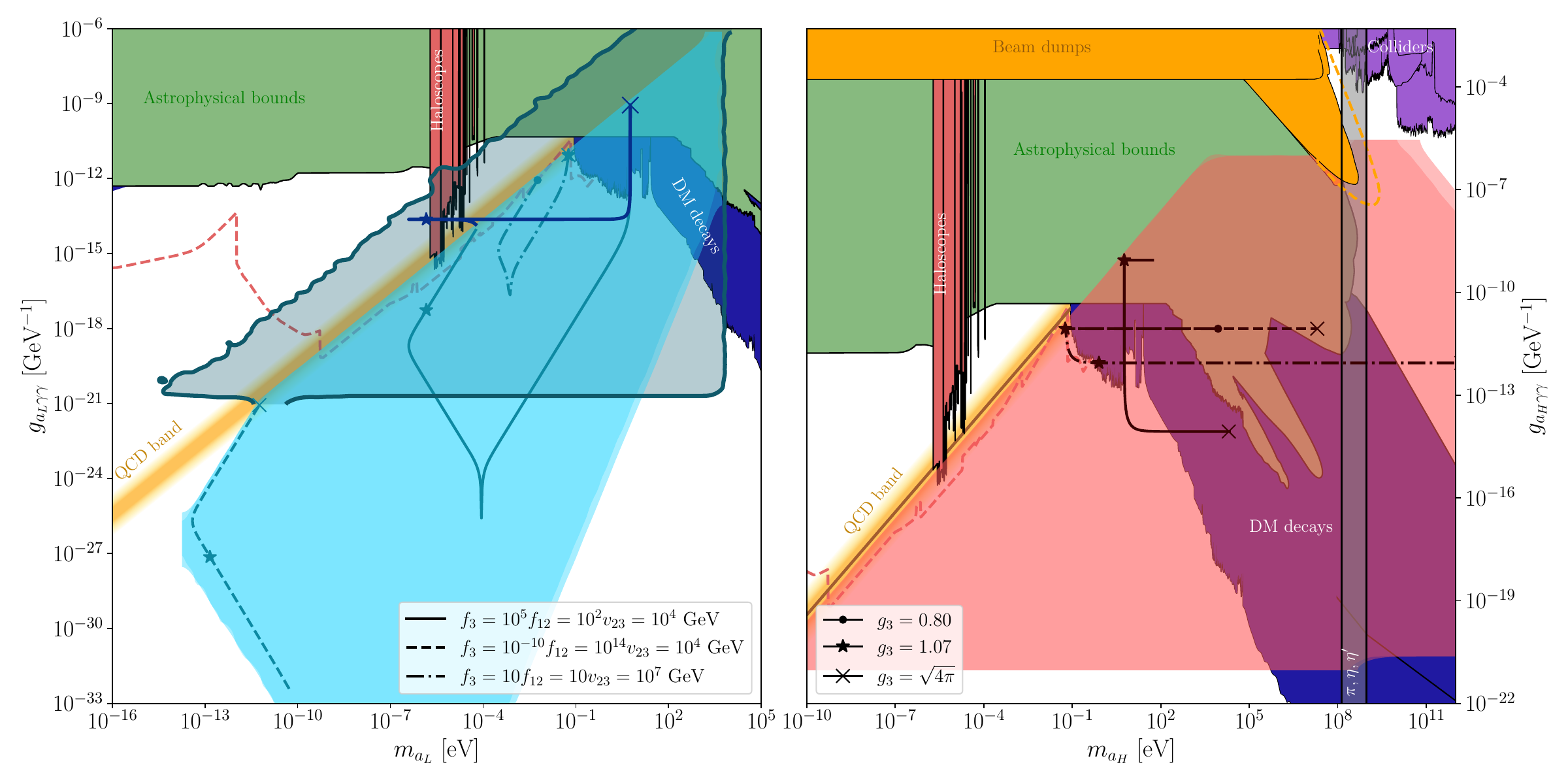}
    \caption{Photon coupling as a function of mass for the light (in blue, left) and heavy (in red, right) axions. The lighter blue region corresponds to equal $E/N=8/3$, while the region delimited by the darker blue line represents the case $E_{12}/N_{12} =8/3$ and $E_{3}/N_{3} =2/3$. The darker shaded regions correspond to the parameter space in which $v_{23}/f_{12}  = 10^{-2}$. The flavour-motivated shading is shown only for universal $E/N$. The lines represent three different benchmark scenarios.
    The dot, star and cross represent benchmark points in which $g_3= 0.8\,, 1.07\,, \sqrt{4\pi}$, corresponding to the minimum value of $g_3$ that still complies with the matching condition and perturbativity of $g_{12}$, an intermediate point and the perturbativity limit, respectively. In the regime near the meson resonances $\pi^0$, $\eta$ and $\eta'$ we impose a smooth transition from $C_\chi=1.92$ to $C_\chi=0$.
    }
    \label{fig:2axion_full_scan}
\end{figure}

\Cref{fig:2axion_full_scan} shows the parameter space $(m_a,g_{a\gamma\gamma})$ as a function of $v_{23},f_{12},f_{3}$ and $g_3$ for the light (left, in blue) and heavy (right, in red) axions. We fix $g_{12}$ to reproduce $g_s$ according to Eq.~\eqref{eq:Matching} and assume an anomaly ratio of $E/N=8/3$ (light blue), which corresponds to the anomaly ratio of a KSVZ-model with $U-$type heavy quarks, and $E_{12}/N_{12}=8/3$, $E_3/N_3=2/3$ for the dark blue shaded region. The darker shaded regions correspond to the points in the parameter space in which $v_{23}/f_{12}= 0.01$, which is the condition associated with reproducing the $V_{cb}$ CKM value in the models explored in \cref{sec:UV_completions}. We study three benchmark scenarios, where the coupling to the third generation varies between $g_3\in \left[0.7, \sqrt{4\pi}\right]$, to be compatible with the matching condition and with perturbativity. 

In the regime $\Lambda_3\gg \LambdaQCD\gg \Lambda_{12}$, which occurs for moderate to large $g_3$, the couplings and masses of the light and heavy axions are
\begin{equation}
    \begin{aligned}
        g_{a_L\gamma\gamma}\approx \frac{C_{a\gamma}^L}{f_{12}}\,,\quad&m_{a_L}^2\approx \frac{\LambdaQCD^4}{f_{12}^2}\,,\\
        g_{a_H\gamma\gamma}\approx \frac{C_{a\gamma}^H}{f_{3}}\,,\quad&m_{a_H}^2\approx \frac{\Lambda_3^4}{f_3^2}\,.
    \end{aligned}
\end{equation}
Both $C_{a\gamma}$ coefficients receive pion-mixing contribution so $E/N$ is typically just an $\mathcal{O}(1)$ variation. The large hierarchy between scales results in the heavy axion being completely displaced to the right of the QCD band and aligned with $\Lambda_3$, while the lighter one is QCD-like. Since the mixing between states is heavily suppressed, each axion retains a standard gluon coupling. Furthermore, we note that the axion phenomenology in the very large $g_3$ regime ($2.8 \lesssim g_3 \lesssim  \sqrt{4\pi}$) becomes sensitive to the instanton effects in $y_b$, as explained in \cref{app:instayb}. We do not discuss these effects here, as they matter only in a narrow region, and hence tuned, close to the limit $\kappa_b=1$ where the instanton effects overshoot the SM bottom Yukawa\footnote{An intuitive way to understand this effect is to consider the limit in which the instanton contribution alone reproduces the measured bottom quark mass. In this limit, the perturbative bottom Yukawa can vanish. If no other coupling breaks the chiral $U(1)$ symmetry of $b_R$, a chiral rotation can then remove $\bar\theta_3$, so this sector does not require an axion. This is the massless-quark solution applied to the third site, see Refs.~\cite{Agrawal:2017evu,Bedi:2024kxe,Cordova:2024ypu,Delgado:2026lwj}.}. Additionally, these effects can be even completely absent over the whole range of $g_3$ values in the presence of vector-like fermions (VLFs).

In the following, we focus on the case of equal $E/N=8/3$. As we vary $g_3$ to smaller values, the light axion moves towards lighter masses and weaker couplings, effectively moving away and to the right of the QCD line; while the heavier axion moves closer to the QCD line. For  $g_3=1.07$ (star in \cref{fig:2axion_full_scan}), we are in the regime $\LambdaQCD\gg \Lambda_{12},\Lambda_3$, and the heavy axion now lies in the QCD line while the lighter axion is now photophobic and difficult to test in axion experiments~\cite{Agrawal:2022lsp}. Indeed, the masses and couplings are given by

\begin{equation}
    \begin{aligned}
        g_{a_H\gamma\gamma}=\frac{C_{a\gamma} \sqrt{f_{12}^2+f_3^2}}{f_{12} f_3 }&\,, \quad m_H^2 \simeq \frac{\LambdaQCD^4(f_{12}^2+f_3^2)}{f_{12}^2f_3^2} \, ,\\
        g_{a_L\gamma\gamma}=\mathcal{O}\left(\frac{\Lambda_{12,3}^4}{\LambdaQCD^{4}}\right) &\,, \quad m_L^2 \simeq \frac{\Lambda_{12}^4+\Lambda_{3}^4}{f_{12}^2+f_3^2}\, .
    \end{aligned}
\end{equation}
Clearly, the light axion coupling is severely suppressed. 
Focussing on the dot-dashed line we see that for even lower values of $g_3$, the roles get interchanged again and the light axion goes back to the QCD line. In this part of the parameter space, $\Lambda_{12}\gg \LambdaQCD \gg \Lambda_{3}$. In particular, the couplings of the light and heavy states are given by
\begin{equation}
    \begin{aligned}
        g_{a_L\gamma\gamma}\approx \frac{C_{a\gamma\gamma}}{f_3}\,,\quad&m_{a_L}^2\approx \frac{\LambdaQCD^4}{f_3^2}\,,\\
        g_{a_H\gamma\gamma}\approx \frac{C_{a\gamma\gamma}}{f_{12}}\,,\quad&m_{a_H}^2\approx \frac{\Lambda_{12}^4}{f_{12}^2}\,,
    \end{aligned}
\end{equation}
implying that the directions along which they are aligned have interchanged. 

The peak on both the solid and dot-dashed lines of  \cref{fig:2axion_full_scan} for the light axion corresponds to the point in parameter space in which $\Lambda_{12}\sim\Lambda_{3}\ll \LambdaQCD$. The exact position will depend on the value of $v_{23}$. In fact, for higher values of $v_{23}$ the peak is located at higher couplings and heavier masses. Interestingly, light photophobic axions are associated with small vevs, and the smallest possible photon coupling in this scan increases as the vev increases, and eventually is accessible at present or future experiments for large vevs. Indeed, for $v_{23}=10^4\,\mathrm{TeV}$, the figure shows that the most photophobic axion lies only 2-3 orders of magnitude away from the QCD line, and may be eventually accessible to axion experiments. Instead, for smaller vevs such as $v_{23}=10\,\mathrm{TeV}$, the light axion can be more photophobic, but these scenarios can be indirectly tested by coloron searches at high energy hadron colliders, such as LHC and FCC-hh, as we discuss in the following.

\begin{figure}[ht]
     \centering
    \includegraphics[width=\linewidth]{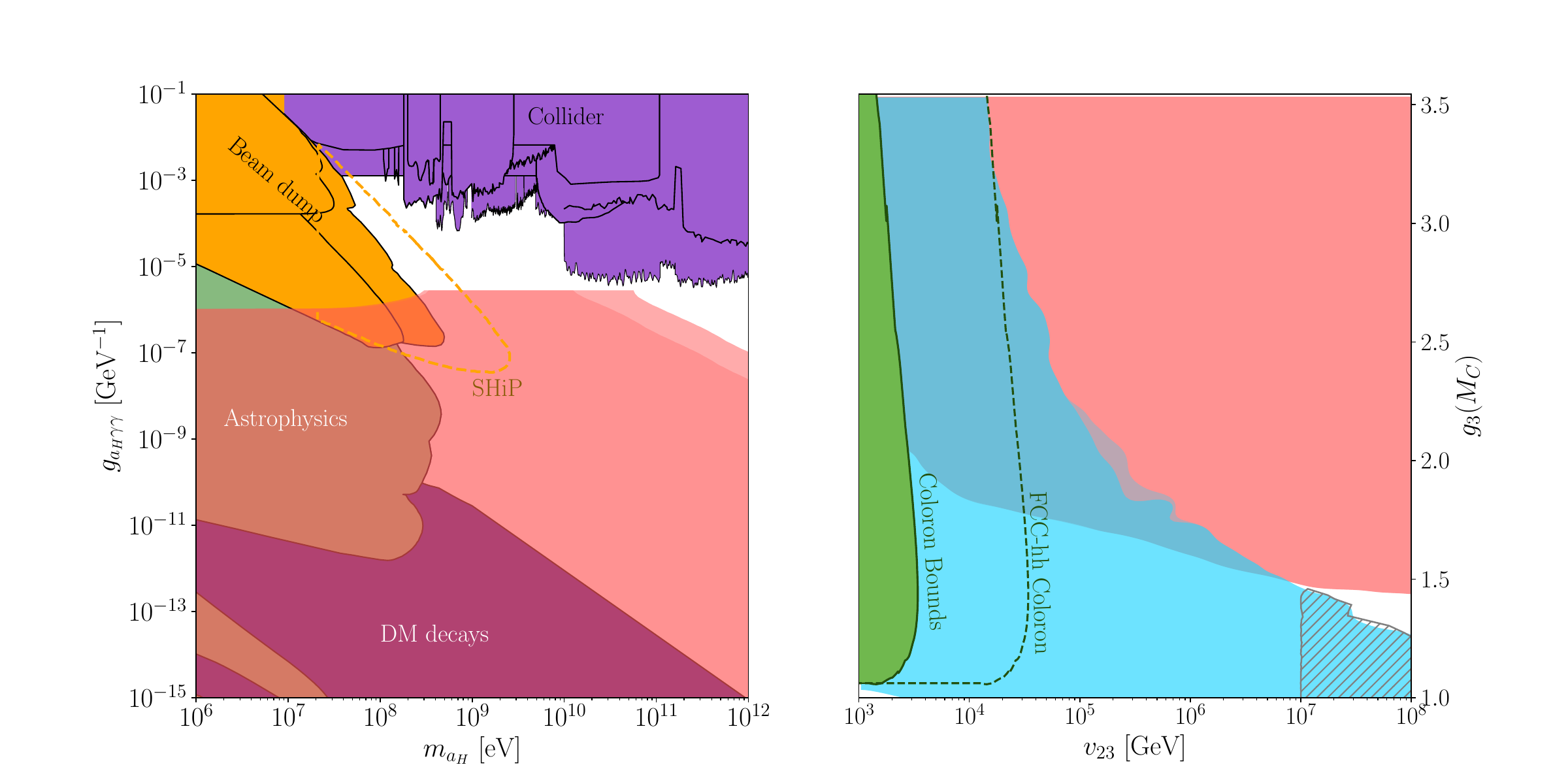}
        \caption{ \textit{Left:} Phenomenology of the heavier axion. The red shaded region represents the parameter space populated by the heavy axion, while the darker shaded region corresponds to the flavour motivated benchmark, $v_{23}/f_{12}=10^{-2}$.
        \textit{Right:} Gauge coupling of $SU(3)_3$ vs the vev corresponding to the symmetry breaking. The red region corresponds to heavy axion states, blue region corresponds to light photophobic states, and darker shading corresponds again to the flavour motivated prediction $v_{23}/f_{12}=10^{-2}$. The grey hatched region corresponds to photophobic states that result from large hierarchies between $f_i$'s, rather than from small UV instanton scales. The green region represents current bounds on coloron searches taken from \cite{Cornella:2021sby}, while the dashed green (orange) line stands for the future FCC-hh (SHiP) prospects. For the FCC-hh, we rescale current bounds by a factor 10, following \cite{Harris:2022kls}. }
        \label{fig:heavy-pheno}
\end{figure}

Bounds coming from colliders are still not as restrictive as in other regions of parameter space. However, new colliders such as the FCC are expected to improve the current bounds by several orders of magnitude. Figure \ref{fig:heavy-pheno} shows a close-up of the parameter space populated by the heavy axion (red shaded region). In yellow we show the constraints coming from beam dump experiments, while the purple lines show the existing limits from colliders. The dashed lines represent the future reach of SHiP. Notice that for lighter masses of the heavier axions, the parameter space can be tested at beam dumps and astrophysical and cosmological probes. However, there is ample parameter space that currently evades experimental tests, but that will become closer to test at future facilities. Figure~\ref{fig:heavy-pheno} right-panel shows the parameter space of the heavy (red) and light photophobic $g_{a_L\gamma\gamma}<10^{-24}$ GeV$^{-1}$ (blue) axions as a function of $v_{23}$ and $g_3$ for all $f_i$'s considered in the parameter scan and removing points excluded by astrophysical, DM and laboratory constraints. In green we show the bounds coming from current and future (dashed) coloron searches, while the orange dashed line shows the region to be probed at SHiP. Notice that the photophobic state exists predominantly for smaller deconstruction scales $v_{23}$, which allow for $\Lambda_{12},\Lambda_3 \ll \LambdaQCD$ as shown in Figure~\ref{fig:2-axion-lambda-g3}. Figure~\ref{fig:heavy-pheno} right-panel shows that direct coloron searches at high energy colliders indirectly test this region, and most photophobic states surviving these searches have larger photon couplings that eventually approach the QCD band and could be testable in axion experiments. Above $v_{23}\gtrsim 10^{7}\,\mathrm{GeV}$, the scales $\Lambda_{12}$ and $\Lambda_3 $ cannot be simultaneously much smaller than $\LambdaQCD$ and the photophobic region shrinks, with the remaining photophobic points localised in the grey hatched region of the plot and necessarily due to highly hierarchical decay constants. These surviving regimes contain a heavy QCD-like axion associated with a small decay constant, whose detection would allow one to infer the position of the missing photophobic partner. This clearly shows the complementarity of different experimental searches, and the necessity of a comprehensive experimental plan spanning over several orders of magnitude in mass and representing varied set-ups. 

In \cref{fig:2axion_full_scan,fig:heavy-pheno}, above the three-pion threshold, $m_a > 3 m_\pi$, the collider bounds derived for a photophilic axion can no longer be applied directly. The axion now decays mostly into hadrons, which suppresses the di-photon branching ratio. Furthermore, the production channels happen mainly through its gluon coupling. In this region we instead include bounds that account for both couplings. Up to about $5$~GeV these come from the radiative quarkonium decays $J/\psi \to \gamma a$ and $\Upsilon \to \gamma a$, following Ref.~\cite{Merlo:2019anv,DiLuzio:2024jip}. At higher masses we use the limits collected in Ref.~\cite{CidVidal:2018eel}, the CMS searches for dijet resonances~\cite{CMS:2025ybc} and diphoton resonances produced through gluon fusion~\cite{CMS:2026zsp}, and a recast of the ATLAS di-photon resonance searches~\cite{ATLAS:2014jdv,ATLAS:2021uiz,ATLAS:2024bjr}.

Finally, when $E_{12}/N_{12} \neq E_3/N_3$, the non-universality of anomaly coefficients leaves a surviving coupling for the previously light and photophobic axion of the regime $\Lambda_{12},\Lambda_3 \ll \LambdaQCD$, as noted in Ref.~\cite{FernandezNavarro:2026cyu} from the low energy structure of the axion systems. Therefore, we now find one axion in the QCD line, and another, generally lighter, to the left of the QCD-line and with sizeable photon coupling, possibly accessible to existing projections for axion experiments. The darker blue shaded region in Fig.~\ref{fig:2axion_full_scan} shows the parameter space for the light axion in the specific case $E_{12}/N_{12}=8/3$ and $E_3/N_3=2/3$. Part of the parameter space lies to the left of the canonical QCD axion band, which is a contrasting feature with respect to the scenario of equal coefficient ratios. The heavy axion parameter space remains qualitatively unchanged. 

Summarising, we have three very distinct regimes depending on the scale hierarchy and the ratios $E/N$: a QCD axion and photophobic axion; a QCD axion with a heavy axion; and a QCD axion with an axion to the left of the QCD axion band. Coloron searches at high energy colliders bring complementary tests for the otherwise challenging photophobic axion scenario.

\section{Deconstructed \texorpdfstring{$SU(3)_{1}\times SU(3)_2\times SU(3)_3$}{}}
\label{sec:dec_3}

We will now consider the complete flavour deconstruction of QCD, 
\begin{equation}
SU(3)_{1}\times SU(3)_{2}\times SU(3)_{3}\,,
\end{equation}
where each family transforms under its own $SU(3)_{i}$ factor, while the weak and hypercharge sectors remain flavour universal. Among the possible symmetry-breaking patterns, we consider the following two:
\begin{itemize}
\item \textit{Two-step} hierarchical breaking: 
\begin{equation}
    SU(3)_{1}\times SU(3)_{2}\times SU(3)_{3}\xrightarrow{\langle\phi_{12}\rangle}SU(3)_{1+2}\times SU(3)_{3}\xrightarrow{\langle\phi_{23}\rangle}SU(3)_{c}
\end{equation}
This is the typical sequential pattern considered in the case of low-scale flavour deconstruction, as it delivers an accidental $U(2)^{n}$ flavour symmetry that allows the low-scale dynamics to live at the TeV scale, see e.g.~\cite{Bordone:2017bld,Davighi:2023iks}. Here we will consider $\langle\phi_{12}\rangle\sim10^{3}\langle\phi_{23}\rangle$. In Ref.~\cite{FernandezNavarro:2024hnv}, it was shown that such correlation between vevs can be a consequence of explaining the fermion mass hierarchies in particular UV complete constructions.

\item \textit{One-step} breaking: 
\begin{equation}
    SU(3)_{1}\times SU(3)_{2}\times SU(3)_{3}\xrightarrow{\langle\phi_{12}\rangle,\langle\phi_{23}\rangle}SU(3)_{c}
\end{equation}
This pattern was motivated to achieve gauge coupling unification in Ref.~\cite{FernandezNavarro:2023hrf}, where flavour deconstruction emerges from a gauge unified framework.
\end{itemize}

\subsection{Gauge symmetry and Yukawa couplings}

In either case, the symmetry is broken by two bifundamental scalars $\langle\phi_{12}\rangle=\mathbb{1}\,v_{12}/\sqrt{2}$, $\langle\phi_{23}\rangle =\mathbb{1}\,v_{23}/\sqrt{2}$, differing only in whether these vevs are hierarchical or not. The masses of the colorons are given by
\begin{equation}
M_{C_{12}} \simeq \frac{v_{12}}{\sqrt{2}}
\sqrt{g_1^2+g_2^2},
\qquad
M_{C_{23}} \simeq \frac{v_{23}}{\sqrt{2}}
\sqrt{g_{12}^2+g_3^2},
\label{eq:coloron_site}
\end{equation}
in the hierarchical case, or 
\begin{equation}
M_{C_{\pm}}^2 =
\frac{v^2}{4}
\left[
g_1^2+2g_2^2+g_3^2
\pm\sqrt{(g_1^2-g_3^2)^2+4g_2^4}
\right],
\label{eq:coloron_mass_basis}
\end{equation}
in the one-step breaking, assuming $v_{12}=v_{23}=v$.

As in partial deconstruction, the gauge couplings are also correlated by the breaking to diagonal QCD. The corresponding matching conditions are fundamental 
for the phenomenology of the axions. For the hierarchical breaking case, it can be written as
\begin{equation}
\left.
\frac{g_1 g_2}{\sqrt{g_1^2+g_2^2}}
\right|_{M_{C_{12}}}
=
g_{12}(M_{C_{12}})
\;\xrightarrow{\;\mathrm{RG}\;}\;
g_{12}(M_{C_{23}})
=
\left.
\frac{g_s g_3}{\sqrt{g_3^2-g_s^2}}
\right|_{M_{C_{23}}}\, ,
\label{eq:matching_chain}
\end{equation}
while for the one-step breaking, we match both conditions at the geometric mean of the coloron masses $M_C\equiv \sqrt{M_{C_{-}}M_{C_{+}}}$, without any intermediate RG.

The gauge symmetry now forbids Yukawa couplings mixing the three families, but they can be induced by a higher-dimensional operator involving the bi-fundamental
scalars, 
\begin{equation}
Y_{u,d}\sim\left(\begin{array}{ccc}
y_{1}^{u,d} & c_{12}^{u,d}{\displaystyle \frac{\langle\phi_{12}\rangle}{M_{12}}} & c_{13}^{u,d}{\displaystyle \frac{\langle\phi_{12}\rangle}{M_{12}}}{\displaystyle \frac{\langle\phi_{23}\rangle}{M_{23}}}\\
c_{21}^{u,d}{\displaystyle \frac{\langle\phi_{12}\rangle}{M_{12}}} & y_{2}^{u,d} & c_{23}^{u,d}{\displaystyle \frac{\langle\phi_{23}\rangle}{M_{23}}}\\
c_{31}^{u,d}{\displaystyle \frac{\langle\phi_{12}\rangle}{M_{12}}}{\displaystyle \frac{\langle\phi_{23}\rangle}{M_{23}}} & c_{32}^{u,d}{\displaystyle \frac{\langle\phi_{23}\rangle}{M_{23}}} & y_{3}^{u,d}
\end{array}\right)\,,\label{eq:complete_Yukawas_effective}
\end{equation}
where $M_{23}$ and $M_{12}$ denote cut-off scales of the higher-dimensional operators. While the partial deconstruction delivered a natural common suppression for $V_{cb}$ and $V_{ub}$, the complete deconstruction delivers a natural splitting $V_{ub}/V_{cb}\sim{\displaystyle \langle\phi_{12}\rangle/M_{12}}$ and a natural suppression for the Cabibbo angle $V_{us}\sim\langle\phi_{12}\rangle/M_{12}$. In \cref{sec:UV_completions}, we will present an explicit renormalisable UV completion in which the scales $M_{12,23}$ arise from integrating out heavy vector-like fermions. In this UV completion, these same fermions induce the QCD anomalies of the axions, and their masses are set by the corresponding axion decay constants, linking the scales of the axions with the scales of flavour deconstruction.

\subsection{Strong CP problem, new axion and instantons} \label{sec:dec3_strongCP}

\begin{figure}[t]
    \centering
    \includegraphics[width=\textwidth]
    {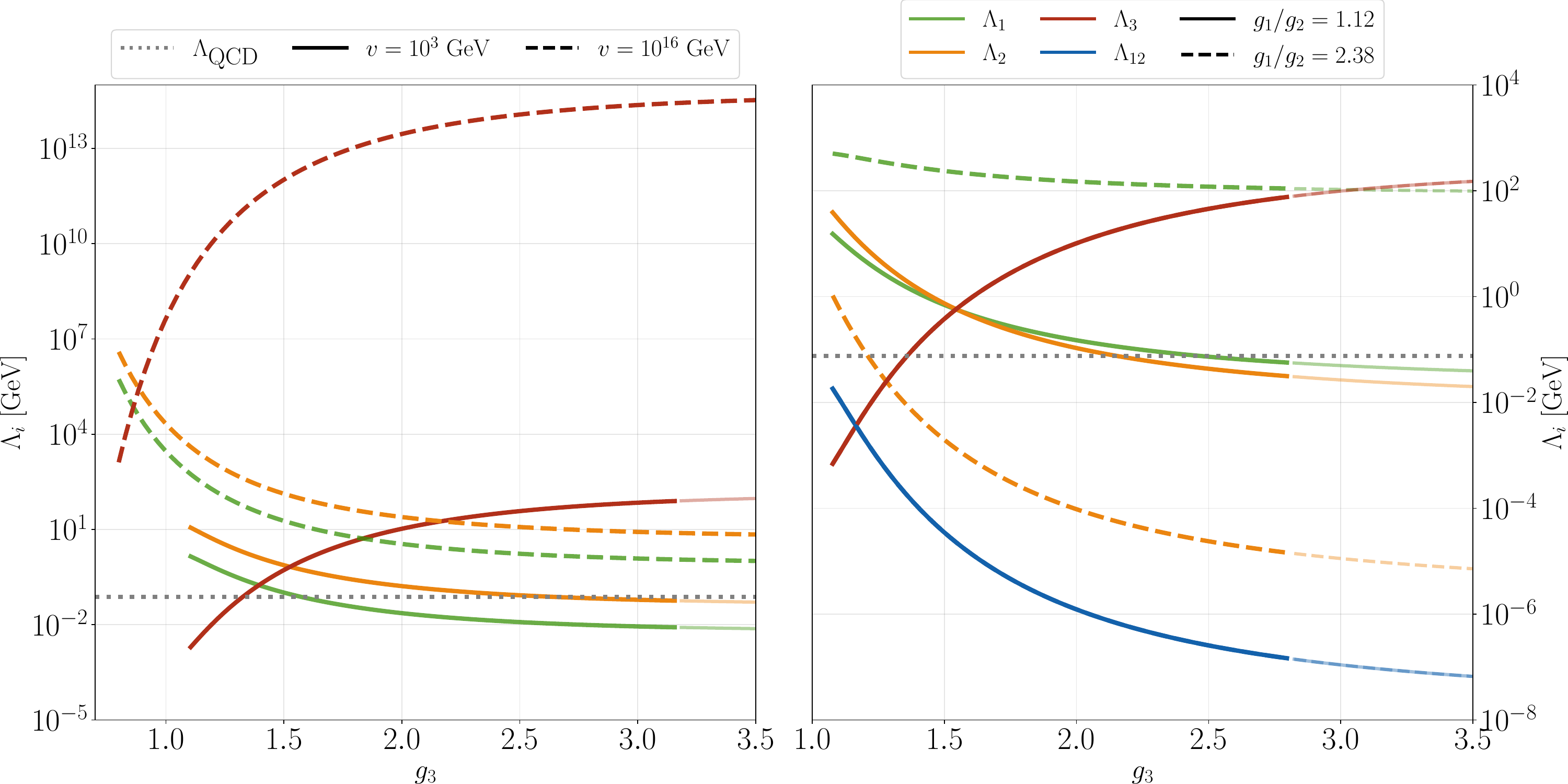}
    \caption{Small-instanton scales at fixed vevs. Green, orange and
    red denote $\Lambda_1$, $\Lambda_2$ and $\Lambda_3$, while the dotted black horizontal line is $\LambdaQCD\simeq76\,\MeV$. The left panel shows simultaneous breaking, at $v=1\,\TeV$ and $10^{16}\,\GeV$. The right panel shows the two-step hierarchical breaking with $v_{12}=1000\,\TeV$, $v_{23}=1\,\TeV$ for two choices of $g_1/g_2$, and the blue curve is the intermediate $\Lambda_{12}$ contribution. Similarly to the two axion cases, instanton effects in $y_b$ can overshoot the SM bottom Yukawa for sufficiently large $g_3$ values. We indicate these regions with a change in line style.}
    \label{fig:three_axion_lambdas}
\end{figure}

In the complete deconstruction, the Lagrangian now contains three CP-violating angles in the strong sector
\begin{equation}
\mathcal{L}\supset\frac{\theta_{1}\alpha_{1}}{8\pi}G_{1\mu\nu}^{a}\tilde{G}_{1}^{a\,\mu\nu}+\frac{\theta_{2}\alpha_{2}}{8\pi}G_{2\mu\nu}^{a}\tilde{G}_{2}^{a\,\mu\nu}+\frac{\theta_{3}\alpha_{3}}{8\pi}G_{3\mu\nu}^{a}\tilde{G}_{3}^{a\,\mu\nu}\,.\label{eq:2-axion-lag-before-ssb-1}
\end{equation}
After breaking to the diagonal subgroup, the QCD angle is the sum of the three UV angles $\bar\theta_{\rm QCD}=\bar\theta_1+\bar\theta_2+\bar\theta_3$. As in partial deconstruction, a block-upper-triangular Yukawa texture ensures alignment at tree level. In complete deconstruction, however, the charm quark occupies its own colour site, and the one-loop running of $Y_{22}$ can generate a relative phase between the $SU(3)_2$ and QCD instanton amplitudes. The resulting mismatch also depends on finite corrections from the UV completion. In \cref{app:yukawa_texture_quality} we discuss how a left--right parity can protect the alignment, and how light vector-like quarks can suppress the mismatch. This is relevant to ensure the strong CP solution in the region of collective displacement, not necessarily when there is a state in the QCD band.

It can also be shown that, as in partial deconstruction, relaxing only this combination is not sufficient, since two independent orthogonal combinations remain and enter the small-instanton contributions associated with the broken colour groups. Therefore, a generic axion solution requires three PQ symmetries in this case, with one axion $a_i$ associated with each $SU(3)_i$. As a consequence, the zero-temperature axion potential for one-step breaking now is
\begin{equation}
\begin{aligned}
V \approx{}&
-\Lambda_{\rm QCD}^4
\cos\left[ \sum _{i=1}^{3} \left( \frac{a_i}{f_i}+\bar{\theta}_i \right)
\right]
-\sum_{i=1}^{3}
\Lambda_i^4
\cos\left(
\frac{a_i}{f_i}+\bar\theta_i
\right).
\end{aligned}
\end{equation}
Similarly to the partial deconstruction, the matching condition between CP-angles imposed by the gauge structure ensures that relaxing the three UV angles also relaxes the angle in the QCD cosine. The three scales $\Lambda_i$ are generated by small instantons of the respective $SU(3)_i$ factors. As in the two-site theory, their exponential dependence on the gauge couplings makes the matching conditions crucial for the axion spectrum.

For hierarchical breaking there is an additional intermediate $SU(3)_{12}$ gauge symmetry between the two breaking scales. Its instantons generate a further contribution,
\begin{equation}
\begin{aligned}
V \approx{}&
-\Lambda_{\rm QCD}^4
\cos\left(
\frac{a_1}{f_1}+\frac{a_2}{f_2}+\frac{a_3}{f_3}
+\bar\theta_1+\bar\theta_2+\bar\theta_3
\right)-\Lambda_1^4
\cos\left(\frac{a_1}{f_1}+\bar\theta_1\right) \\
&
-\Lambda_2^4
\cos\left(\frac{a_2}{f_2}+\bar\theta_2\right)
-\Lambda_{12}^4
\cos\left(
\frac{a_1}{f_1}+\frac{a_2}{f_2}
+\bar\theta_1+\bar\theta_2
\right)
-\Lambda_3^4
\cos\left(\frac{a_3}{f_3}+\bar\theta_3\right).
\end{aligned}
\end{equation}
Analogously to the two axion case, we do not include here the instanton effects in $y_b$, which affect how $\Lambda_3$ and $\bar{\theta}_3$ enter in the axion potential, see \cref{app:instayb}. As shown in \cref{fig:three_axion_lambdas}, despite the additional $\Lambda_{12}$ term, the phenomenology is essentially controlled by $\Lambda_{1,2,3}$, because the intermediate $\Lambda_{12}$ contribution is smaller than the weakest of $\Lambda_1$ and $\Lambda_2$. This follows from the matching, which imposes $g_{1,2}>g_{12}$ from the larger upper breaking scale, and from the stronger fermion suppression of the $SU(3)_{12}$ instanton contribution. We therefore retain $\Lambda_{12}$ in the numerical analysis, but it does not qualitatively change the classification of the three-axion spectrum. 

On the other hand, for symmetric light family couplings $g_1/g_2\approx 1$, we find $\Lambda_1\approx\Lambda_2$ with mild differences given by the stronger fermion suppression of $\Lambda_1$. The value of $g_3$ then controls whether $\Lambda_3 \ll \Lambda_{1,2}$ or $\Lambda_3 \gg \Lambda_{1,2}$, following the matching condition. Instead, for asymmetric couplings $g_1/g_2\gg1$, the scale $\Lambda_1$ becomes large for large $g_1$, $g_2$ saturates $g_{12}$, and the size of $g_3$ fixes whether $\Lambda_3$ or $\Lambda_2$ is large by setting the value of $g_{12}$ through the matching condition.

As in the partial deconstruction case, increasing the vevs can make the instanton scales larger, but here there are significant regimes where all instanton scales overcome QCD, i.e. $\Lambda_{1,2,3}\gg \LambdaQCD$. 
As we shall see later, this leads to the possibility of all axions being heavier and displaced to the right from the canonical QCD band while solving the strong CP problem.

Expanding the potential to quadratic order around its minimum gives the mass-squared matrix
\begin{equation}
\begin{aligned}
M^2 ={}& \Lambda_{\rm QCD}^4
\begin{pmatrix}
\dfrac{1}{f_1^2} & \dfrac{1}{f_1 f_2} & \dfrac{1}{f_1 f_3} \\[8pt]
\dfrac{1}{f_1 f_2} & \dfrac{1}{f_2^2} & \dfrac{1}{f_2 f_3} \\[8pt]
\dfrac{1}{f_1 f_3} & \dfrac{1}{f_2 f_3} & \dfrac{1}{f_3^2}
\end{pmatrix}
+\begin{pmatrix}
\dfrac{\Lambda_1^4+\Lambda_{12}^4}{f_1^2} & \dfrac{\Lambda_{12}^4}{f_1 f_2} & 0 \\[8pt]
\dfrac{\Lambda_{12}^4}{f_1 f_2} & \dfrac{\Lambda_2^4+\Lambda_{12}^4}{f_2^2} & 0 \\[8pt]
0 & 0 & \dfrac{\Lambda_3^4}{f_3^2}
\end{pmatrix}.
\end{aligned}
\label{eq:three_axion_mass_matrix}
\end{equation}
Notice that the rank-1 QCD contribution mixes all axions and competes with the second contribution, the non-QCD PQ-breakings. For such more complex systems, Ref. \cite{FernandezNavarro:2026cyu} defined the QCD anomaly vector that describes the PQ-direction broken by QCD and contains the decay constants, in our case $\boldsymbol{N}=(1/f_1,1/f_2,1/f_3)$, and defined the mass matrix as $M^2=\LambdaQCD^4 \boldsymbol{N}\boldsymbol{N}^T+M^2_{\cancel{\mathrm{PQ}}}$ . This notation will be used later for the sum rule analysis that quantifies collective axion displacement from the QCD band.

\subsection{Collective displacement and deviation from QCD band}\label{sec:Displacement}

 The three-axion theory has significant regions of parameter space in which none of the physical states remains close to the usual QCD relation. As discussed in Ref.~\cite{FernandezNavarro:2026cyu}, this effect can happen in axion systems where all PQ symmetries receive extra breaking effects beyond QCD, denoted by general-PQ.  Ref.~\cite{FernandezNavarro:2026cyu} further develops a general sum rule, as a modified version of the sum rule of \cite{Gavela:2023tzu} that takes into account the presence of extra breaking beyond QCD, capturing the effect of modified mass-coupling relations leading to departures from the QCD band.

The sum rule of Ref.~\cite{FernandezNavarro:2026cyu} then allows one to characterise this effect without referring to a particular choice of decay constants. 
Using the same notation, the gluonic sum rule reads
\begin{equation}
\Lambda_{\rm QCD}^4\left(\frac{2 \pi}{\alpha_s}\right)^2 \sum_i \frac{\tilde{g}_{a_i G}^2}{m_i^2}=\Lambda_{\rm QCD}^4 \boldsymbol{N}^T M^{-2} \boldsymbol{N}=\frac{r}{1+r}=D^{-2}
\end{equation}
where $r \equiv \Lambda_{\rm QCD}^4
\boldsymbol{N}^TM^{-2}_{\cancel{\mathrm{PQ}}} \boldsymbol{N}$. A QCD-PQ system has $D=1$, while $D>1$ signals a collective suppression of the gluonic sum rule.
In particular, it shows that the mass-coupling relations of all axions are displaced by at least a factor $D$ from the traditional QCD mass-coupling relation.

This collective displacement also extends to the photon coupling--mass relation. For universal anomaly ratios $E_i/N_i=E/N$, the photon coupling sum rule is \cite{FernandezNavarro:2026cyu}
\begin{equation}
\frac{\Lambda_{\rm QCD}^4}{C_{a\gamma}^2}
\sum_i\frac{\tilde g_{a_i\gamma}^2}{m_{a_i}^2}
=
\frac{r}{1+r}\equiv D^{-2}\,.\label{eq:photon_sum_rule}
\end{equation}
Note that in the photon coupling plane, the collective displacement is defined with respect to the QCD line given by the universal anomaly coefficient $E/N$. We could have written the sum rule including the possibility of non-universal anomaly coefficients as well, using the framework of \cite{FernandezNavarro:2026cyu}, but the collective displacement $D$ is essentially insensitive to them. Non-universal anomaly coefficients modify the photon couplings, but for generic fractional and quantised coefficients (rather than very hierarchical or fine-tuned ones) they preserve the parametric suppression of these couplings in the strongly displaced regime. Therefore, the collective displacement is controlled by the general-PQ effect shown in \cref{eq:photon_sum_rule}. The non-universality of anomaly coefficients is instead very relevant for axion displacement when some instanton contributions are smaller than $\LambdaQCD$, as already discussed in the partial deconstruction case, or when there are PQ-breaking effects fully aligned with QCD \cite{FernandezNavarro:2026cyu}, which does not happen in the case of flavour deconstruction. 

The deviation from the QCD sum rule is then entirely produced by the small instanton contributions to the potential, which control $M^{-2}_{\cancel{\mathrm{PQ}}}$ in \eqref{eq:three_axion_mass_matrix}. For one-step breaking, we have
\begin{equation}
D^2
=
1+
\frac{1}{
\Lambda_{\rm QCD}^4
\left(
\Lambda_1^{-4}
+\Lambda_2^{-4}
+\Lambda_3^{-4}
\right)
}.
\label{eq:D_one_step}
\end{equation}
This result is independent of the axion decay constants\footnote{For a KSVZ anomaly sector, as in our UV completion of Section \ref{sec:UV_completions}, the masses of KSVZ quarks are tied to $f_i$ and should be included in the $\Lambda_i$ calculation when $f_i <v_{12,23}$~\cite{Chen:2026nqe}. We take this effect into account for the phenomenology of Section \ref{sec:dec_3_param}.}. It also makes the
physical interpretation particularly transparent: the collective displacement is controlled by the smallest UV instanton contribution. If any of the $\Lambda_i$ is much smaller than $\Lambda_{\rm QCD}$, the corresponding displacement is driven to $D\rightarrow1$. A large displacement therefore requires all three UV instanton contributions to be larger than $\Lambda_{\rm QCD}$.

For hierarchical breaking, the first two sites are also coupled by the
intermediate $\Lambda_{12}$ contribution. The collective displacement becomes
\begin{equation}
D^2
=
1+
\frac{1}{
\Lambda_{\rm QCD}^4
\left[
\left(\Lambda_{12}^4
+
\frac{\Lambda_1^4\Lambda_2^4}
{\Lambda_1^4+\Lambda_2^4}\right)^{-1}
+\Lambda_3^{-4}
\right]
}\,,
\label{eq:D_two_step}
\end{equation}
which reduces to \eqref{eq:D_one_step} when $\Lambda_{12}\ll\Lambda_{1,2}$, as happens in most of the parameter space. Large collective displacement requires both the effective 12 sector and the third-site contribution to be larger than the QCD susceptibility. Therefore, a QCD-like direction is again recovered if one of them becomes smaller than $\LambdaQCD$.

\subsection{Axion parameter space}
\label{sec:dec_3_param}

\begin{figure}
    \centering
    \renewcommand{\thesubfigure}{\Alph{subfigure}}
    \makebox[0pt][l]{%
        \captionsetup[subfigure]{labelformat=empty,skip=0pt}%
        \subfloat[]{\label{fig:full_displacement_one-step}}%
        \subfloat[]{\label{fig:photon_displacement_one-step}}%
        \subfloat[]{\label{fig:full_displacement_two-step}}%
        \subfloat[]{\label{fig:photon_displacement_two-step}}%
    }%
    \includegraphics[width=\linewidth]{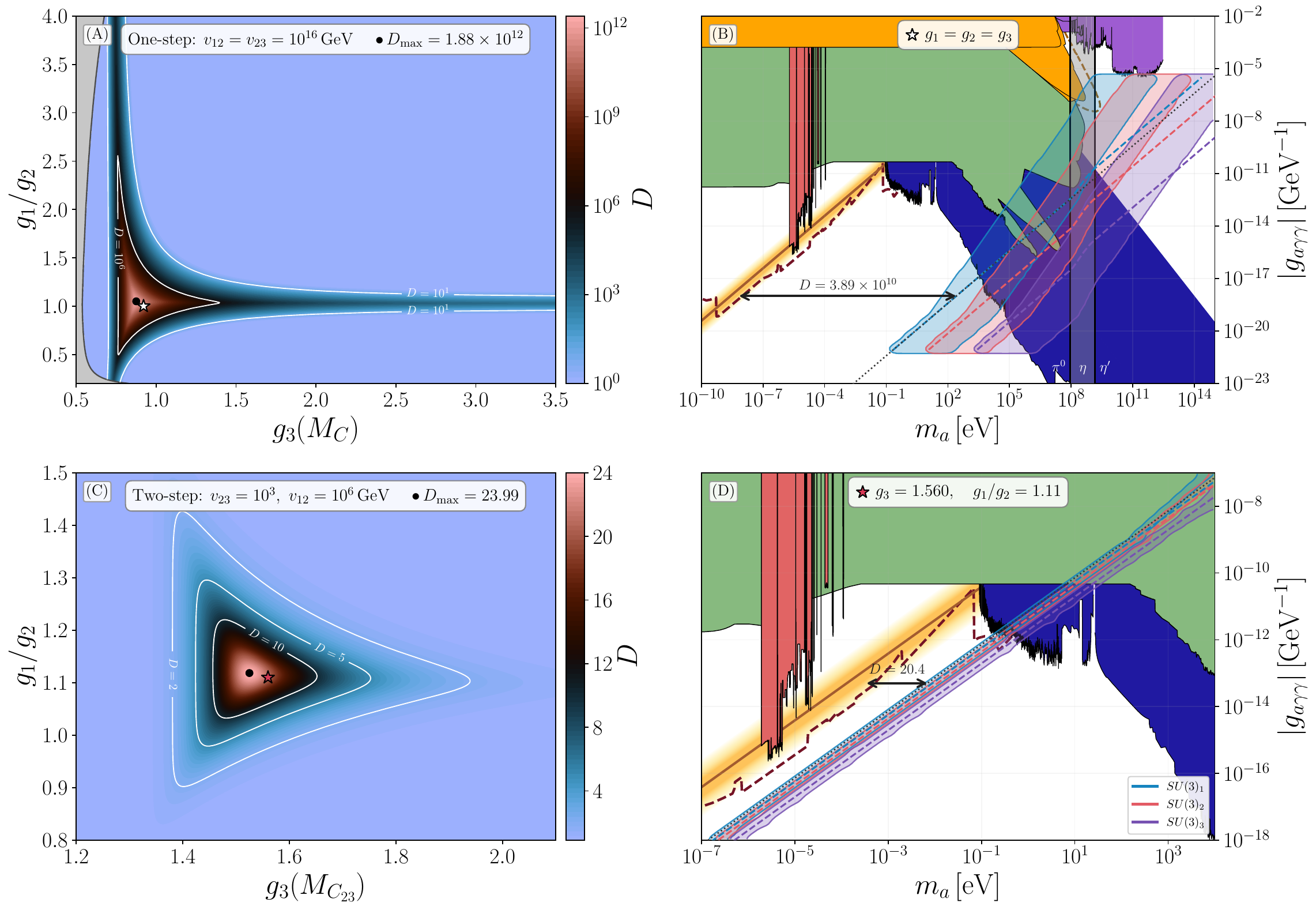}
    \caption{ \textit{Left}: Collective displacement as a function of $g_3$ and $g_1/g_2$ for a high-scale one-step breaking (A) and a low-scale two-step breaking (C). \textit{Right}: Collective displacement in photon coupling-mass plane for the high-scale gauge unification point (B) and a low-scale point from the $D\sim 20$ contour (D). Dashed lines scan $f_i=10^3-10^{18}\,\mathrm{GeV}$ assuming no KSVZ fermions, the shaded regions show the same scan with KSVZ fermions included.
    }
    \label{fig:displacement_space}
\end{figure}

The three-axion phenomenology is fundamentally controlled by how the gauge couplings distribute the three instanton scales $\Lambda_{1,2,3}$ as a consequence of the gauge-coupling matching conditions. For comparable gauge couplings $g_1 \sim g_2 \sim g_3$, the three instanton scales can be simultaneously larger than $\LambdaQCD$, as shown in \cref{fig:three_axion_lambdas}. According to Eqs. \eqref{eq:D_one_step} and \eqref{eq:D_two_step}, this leads to collective displacement of the three axions to the right of the QCD band. \Cref{fig:full_displacement_two-step} shows that mild displacement  $D\sim 10$ already occurs in the two-step scenario with TeV scale $v_{23}$. \Cref{fig:full_displacement_one-step} then shows that, for one-step breaking and GUT-scale vev $v=10^{16}\,\mathrm{GeV}$ (as in the benchmark of \cite{FernandezNavarro:2023hrf}), collective displacement is accessible to broad regions of parameter space, and the gauge unification point achieves $D\sim 10^{10}$. 

\Cref{fig:photon_displacement_one-step} shows the implications of the high scale benchmark in the mass-photon coupling plane: mixing through the QCD cosine is essentially negligible, and the axion mass eigenstates remain associated with the UV groups $SU(3)_i$. Despite having a common vev and equal gauge couplings, the three instanton scales receive different fermion suppression, such that $a_1$ is closer to the QCD line, $a_2$ is intermediate and $a_3$ is the most displaced state. Assuming no effect from KSVZ quarks, scanning $f_i$ leads to three dashed diagonal lines parallel to the QCD band, except through the region of meson resonances where we impose a smooth transition\footnote{A proper treatment of the meson resonance region would instead show abrupt and resonant behaviour, see e.g.~\cite{Alonso-Alvarez:2018irt,DiLuzio:2024jip}.} from $C_\chi=1.92$ to $C_\chi=0$, such that above the meson resonance region we recover only the contribution from $E_i/N_i=8/3$, which are fixed according to our UV model of Section~\ref{sec:UV_completions}. Enforcing the flavour-PQ connection of Section~\ref{sec:UV_completions}, we fix $f_1=10 v$ and $f_2=100 v$ while scanning $f_3$. When $f_3<v$ we include the KSVZ quark $U_3$ in the instanton calculation, which changes the slope of the mass-coupling relation for $a_3$, and indirectly changes $\Lambda_{1,2}$ through modified QCD running, hence affecting as well $a_1$ and $a_2$ which become heavier despite having their decay constants fixed. Finally, scanning the three $f_i$ including $f_i<v$ leads to modified mass-coupling relations for the three axions and modified RGE effects, leading to broad shaded regions that the axions can occupy in parameter space. For small decay constants, these can reach the regions of future experimental projections by e.g.~SHiP~\cite{Ovchynnikov:2023cry}.

\Cref{fig:photon_displacement_two-step} shows displacement in a two-step low-scale benchmark with $D\sim 20$, indicating that low-scale deconstruction can already displace the three axion system away from experimental projections for the QCD band. We use the same plotting conventions as in Fig. \ref{fig:photon_displacement_one-step}, in particular we find that including the KSVZ quarks also leads to modified QCD running and therefore the axion mass-coupling relations can move mildly as $f_i$ are scanned.

\begin{figure}
    \centering

    \includegraphics[width=0.8\textwidth]{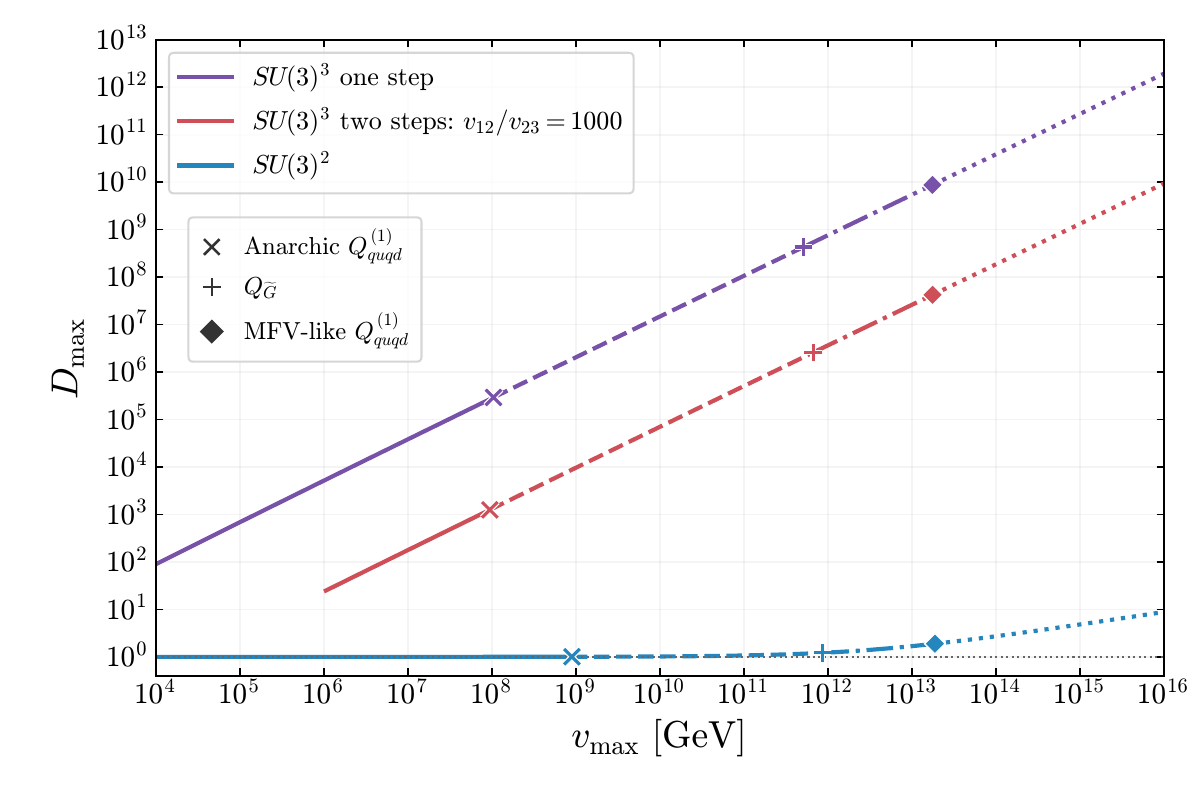}
    \caption{Maximum collective displacement $D_{\mathrm{max}}$ as a function of the largest vev $v_{\mathrm{max}}$ for our two $SU(3)^3$ scenarios and $SU(3)^2$. The plot also shows illustrative constraints in case specific higher-dimensional operators are present. The different linestyles show how the bound changes under different UV flavour-spurion assumptions, see the main text for more details. 
    }
    \label{fig:displacement-vs-vev}
\end{figure}

\Cref{fig:displacement-vs-vev} shows the maximum displacement $D$ as a function of the largest vev. For one-step $SU(3)^3$ this is the common vev $v$, for two-step it is $v_{12}$, while for $SU(3)^2$ the only vev is $v_{23}$. The plot shows that $SU(3)^3$ can reach up to $D\sim 10^{12}$ and $D\sim 10^{10}$ for one-step and two-step, respectively. In contrast, $SU(3)^2$ can barely reach $D\sim 10$ for the GUT scale vevs. This is understood for
two reasons: 1) The instanton scales are suppressed by the diagonal Yukawa couplings of each family, parametrically for fixed gauge couplings and vevs $\Lambda_i\sim (y^u_i y^d_i)^{1/4}$, while $\Lambda_{12}\sim (y_uy_dy_cy_s)^{1/4}$. Since $D$ is dominated by the smallest instanton scale, a weaker $\Lambda_{12}$ leads to smaller $D$ than $\Lambda_{1,2}$. 2) Due to the matching conditions, comparable $\Lambda_i$ require comparable gauge couplings. In $SU(3)^3$ this is achieved for $g_i\sim \sqrt{3}g_s$ while in $SU(3)^2$ this is achieved for $g_i\sim \sqrt{2}g_s$, so comparable $\Lambda_i$ in $SU(3)^3$ originate from larger gauge couplings than in $SU(3)^2$, and therefore achieve larger values.

\Cref{fig:displacement-vs-vev} also illustrates how the presence of certain PQ-preserving but CP-violating higher-dimensional operators can destabilise the CP-conserving minimum in scenarios of large displacement. Specifically, we show a first family four-quark operator $Q^{(1)}_{quqd}$ and the CP-odd triple gluon
operator $Q_{\tilde{G}}$, which is assumed to receive contributions from the three UV colour groups, see \cref{sec:quality_dec_3}. The former is a diagonal chirality-breaking operator, and therefore requires the insertion of chirality-breaking spurions: we show a benchmark where this is generated from $\mathcal{O}(1)$
UV spurions, and another benchmark where this is generated from SM-like spurions and therefore experiences an MFV-like suppression. For $Q_{\tilde{G}}$ we assume an $\mathcal{O}(1)$
coefficient, although weakly coupled UV theories typically generate it at loop level. If these operators are generated in the UV, they constrain any meaningful displacement in the $SU(3)^2$ scenario, while $SU(3)^3$ can still reach large displacements of $D\sim10^3-10^5$ in the two-step and one-step scenarios, respectively, even in the less forgiving UV assumptions. If the operators are instead generated through small spurions and/or at loop level, it is possible to reach larger displacements $D\sim 10^{10}$. See also the quality discussion of Section \ref{sec:quality_dec_3}.

\begin{figure}[t]
\centering
\includegraphics[width=\linewidth]{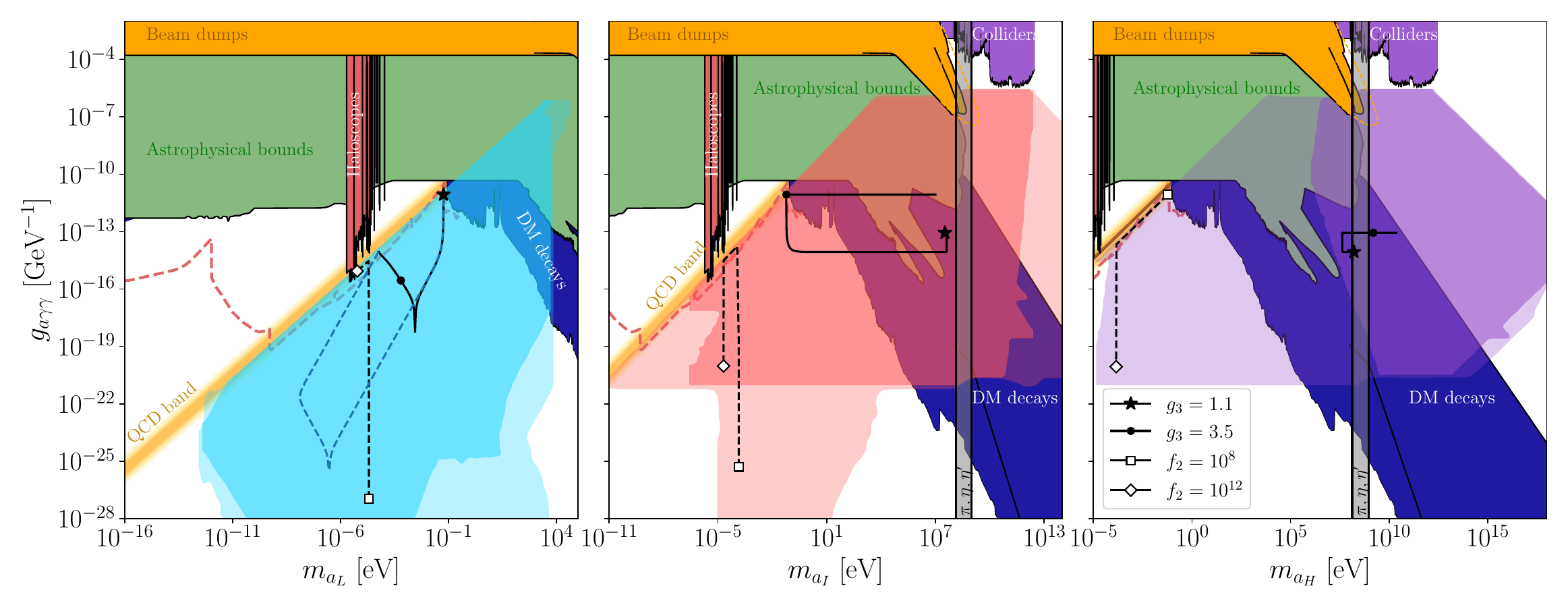}
\caption{Light, intermediate and heavy mass eigenstates for $g_1/g_2=2.38$ and $E_i/N_i=8/3$ in the two-step scenario. Both shadings scan $v_{23}=10^3$--$10^{12}$ GeV, and $g_3$ with $v_{12}=1000v_{23}$, while imposing $g_i\leq3.5$ and the matching conditions. Pale shading allows independent $f_i=10^3$--$10^{18}$ GeV, dark shading fixes the flavour-PQ connection $f_1=10v_{12}$ and $f_2=100v_{23}$. Both include anomaly quark thresholds as $M_{U_i}=f_i$. The solid black trajectory fixes $v_{23}=10^6\,\mathrm{GeV}$ and $f_3=10^{11}\mathrm{GeV}$ and varies $g_3$, with the other parameters fixed by the flavour-PQ connection. The dashed blue curve gives the $SU(3)^2$ reference for the same benchmark. The black dashed trajectory fixes $(v_{23}=10^{3}\,\mathrm{GeV}, f_1=f_3=10^{17}\,\mathrm{GeV},g_3=2.5)$ and varies $f_2=10^8-10^{12}\,\mathrm{GeV}$. In the regime near the meson resonances $\pi^0$, $\eta$ and $\eta'$ we impose a smooth transition from $C_\chi=1.92$ to $C_\chi=0$.
}
\label{fig:regions}
\end{figure}

Away from the regions of collective displacement, which involve comparable gauge couplings according to Figs.~\ref{fig:full_displacement_one-step} and \ref{fig:full_displacement_two-step}, the system recovers a QCD-like state plus two non-standard axions. The ratio $g_1/g_2$ controls the hierarchy between $\Lambda_1$ and $\Lambda_2$: away from the equilibrium point where the two light-sector instantons are comparable, the exponential dependence on the gauge couplings makes one contribution dominate while the other becomes much smaller, so that one axion is driven into the heavy-axion regime and the remaining typically reproduce the familiar two-axion system of $SU(3)^2$. The shaded region of Fig.~\ref{fig:regions} shows that this is the case when we enforce the flavour-PQ connection of Section \ref{sec:UV_completions} and fix an asymmetric $g_1/g_2=2.38$: we always have a heavier state displaced from the QCD band, typically $a_1$ in this benchmark, while the remaining subsystem can be either QCD-like plus photophobic or QCD-like plus heavy. The role of $g_3$ is mostly to choose this two-axion subsystem: for very small or very large $g_3$, either $\Lambda_2$ or $\Lambda_3$ becomes large and the second state becomes heavy. For a relatively small interval at small $g_3$, both $\Lambda_3$ and $\Lambda_2$ can be smaller than $\LambdaQCD$, in which case the second state becomes photophobic. The photophobic scenario is however more constrained here than in $SU(3)^2$, simply because $\Lambda_{12}$ is further suppressed than $\Lambda_{1,2}$ by small Yukawa couplings, by the smaller gauge-coupling $g_{12}<g_{1,2}$, and by the smaller vev $v_{23}<v_{12}$, so the same benchmark generally experiences smaller UV instantons in $SU(3)^2$. This is shown by the solid trajectory depicted in Fig.~\ref{fig:regions} along with the blue dashed trajectory. 

\Cref{fig:regions} also shows that the flavour-PQ connection predicted by the UV completion in Section \ref{sec:UV_completions} is allowed for deconstruction scales $v_{23}\gtrsim 10^5\,$GeV, otherwise at least two of the decay constants are very small and it is not possible to avoid astrophysical bounds. At low $v_{23}$, the maximum collective displacement is $D\sim 10^2-10^3$, not enough to displace all axions in this region away from astrophysics bounds and into the collider region. Instead, if we scan decay constants without enforcing the flavour-PQ connection of \cref{sec:UV_completions}, then it is possible to find a QCD-like axion plus two photophobic partners. The black dashed trajectory shows how a very large hierarchy of decay constants can compensate even for very hierarchical $\Lambda_i$ values, making the QCD-like state the heaviest, and forcing the two remaining states to become approximately orthogonal to the QCD direction. As described in Section \ref{sec:dec_2} and more generally in Ref. \cite{FernandezNavarro:2026cyu}, states approximately orthogonal to the QCD direction become approximately photophobic unless $E_i/N_i$ are non-universal, in which case they remain photophilic, see also \cref{fig:2axion_full_scan}.

In summary, the three-axion spectrum of the flavour deconstruction of QCD reduces qualitatively to two possibilities: a three-state system collectively displaced to the right of the QCD band, by many orders of magnitude in significant regions of parameter space, or a system with a QCD-like state and two non-standard partners. One of the non-standard partners is typically much heavier, while the other can also be heavier, lighter and photophobic or lighter and photophilic, depending on universality or non-universality of $E_i/N_i$, as in the $SU(3)^2$ case. Very hierarchical decay constants, not allowed by our flavour-PQ connection, can also deliver two photophobic states.

\subsection{Quality of the strong CP solution} \label{sec:quality_dec_3}
Considering explicit PQ-breaking affecting the axion potential of our complete flavour deconstruction, we use \cref{eq:quality_master} to obtain the induced CP-angle for simultaneous breaking,
\begin{equation}
\bar{\theta}_{\rm ind}^{\mathrm{PQ}}=\sum_A \epsilon_A^4 \sin\delta_A\,\frac{p_{A,1}/\chi_1+p_{A,2}/\chi_2+p_{A,3}/\chi_3}{1+\chi_{\rm QCD}(1/\chi_1+1/\chi_2+1/\chi_3)
}\,, 
\label{eq:three_site_explicit_quality}
\end{equation} 
where we use the same notation and conventions as \cref{eq:two_site_explicit_quality}. We see that a large susceptibility suppresses the response to PQ breaking along the corresponding direction, but does not necessarily protect the complete axion system. For example, if $\chi_1\ll\chi_{\rm QCD}\ll\chi_2,\chi_3$, an operator breaking PQ only on the first site, with $p_{A,1}=1$, induces $\bar{\theta}_{\rm ind}
\simeq
\epsilon_A^4\sin\delta_A/\chi_{\rm QCD}$, hence suffering the same PQ-breaking quality problem of the usual QCD axion,
while breaking localised on the second or third site is strongly suppressed. The first axion can compensate the small shifts of the other two directions, preserving the QCD minimum. In the two-step case, the presence of $\Lambda_{12}$ induces corrections to \cref{eq:three_site_explicit_quality} (see \cref{app:quality}) proportional to $\chi_{12}/\chi_i$ in the denominator, but since $\Lambda_{12}\ll \Lambda_{1,2,3}$, these corrections are negligible.

Instead, in the collectively displaced regime $\chi_1,\chi_2,\chi_3\gg\chi_{\rm QCD}$, all three directions are controlled by the UV instanton contributions, and the induced angle simplifies to
\begin{equation}
\bar{\theta}_{\rm ind}\simeq\sum_A \epsilon_A^4\sin\delta_A\left(\frac{p_{A,1}}{\chi_1}+\frac{p_{A,2}}{\chi_2}+\frac{p_{A,3}}{\chi_3}\right).
\label{eq:PQ-breaking_quality_3-axion}
\end{equation}
Therefore, large UV susceptibilities can ameliorate the quality problem for a given PQ-breaking amplitude. For example, consider the usual PQ-scalar tower which generates $\epsilon_A^4\sim f_i^{n}/M^{n-4}_{\mathrm{Pl}}$, using the PQ scalars of \cref{tab:uv_two_panel}. The collectively displaced regime suppresses the induced angle from large susceptibilities, and can even allow for smaller decay constants $f_i$ than a QCD-like axion in suitable regions of parameter space, as in \cref{fig:photon_displacement_one-step}.

However, while the collectively displaced regime can alleviate the PQ-breaking induced contributions, the CP-conserving minimum can be disturbed in the presence of PQ-preserving but CP-violating operators, as also mentioned for $SU(3)^2$ in \cref{fig:2-axion-lambda-g3}. These operators induce corrections to the UV instanton potentials of the form $\delta V_{\rm CP}=\sum_i\epsilon_i^4\sin\vartheta_i$, where $\epsilon_i^4=\epsilon_{\tilde{G},i}^4+\epsilon_{F,i}^4$ are the contributions from the CP-odd gluonic and chirality-changing four-quark operators, respectively. For simultaneous symmetry breaking, using the results of Appendix \ref{app:quality},
\begin{equation}
    \bar{\theta}_{\rm ind}^{\rm CP}
    = -(1-D^{-2})\left(\frac{\epsilon_1^4}{\chi_1}+\frac{\epsilon_2^4}{\chi_2}+\frac{\epsilon_3^4}{\chi_3}\right).
\end{equation}
We see that the induced QCD angle is suppressed in the presence of a QCD-like axion $D\simeq 1$, even if the other axions receive large masses from UV instantons. Instead, in the collectively displaced regime ($D\gg 1$), this suppression disappears and the induced angle approaches $-\sum_i\epsilon_i^4/\chi_i$. With respect to $SU(3)^2$, however, $SU(3)^3$ can instead reach large displacements for smaller deconstruction vevs.

To quantify the resulting quality constraints, we consider the CP-odd triple gluonic operator $Q_{\tilde{G}}$, along with four-quark chirality breaking operators $Q_{quqd}$. The $Q_{\tilde{G}}$ operator is included independently for each UV colour group, as in \cref{eq:weinberg_gluon_operator} with $c_{\tilde{G},i}=1$ and $\Lambda_{\tilde{G},i}=M_{\mathrm{Pl}}$ with $M_{\mathrm{Pl}}=10^{19}\,\mathrm{GeV}$ and $i=1,2,3$. Each contribution is evaluated using the corresponding constrained-instanton measure. Parametrically we obtain for simultaneous breaking
\begin{equation}
\frac{\epsilon_{\tilde{G},i}^4}{\chi_i}\sim
\frac{c_{\tilde{G},i}}{g_i^3}\frac{v^2}{\Lambda_{\tilde{G},i}^2}\,.
\end{equation}
For the two-step breaking, we also include the
intermediate $SU(3)_{12}$ contribution, with its coefficient obtained by matching the UV group operators.

For the four-quark contribution, we consider the first-family chirality-changing operator $Q_{quqd}^{(1)}$, comparing an anarchic coefficient $\mathrm{Im}\,C_{ud}=1$ with an MFV-like coefficient $\mathrm{Im}\,C_{ud}=y_u y_d$, as different assumptions about the unknown flavour spurions generating such operator in the UV theory. Both benchmarks assume $\Lambda_{F,i}=M_{\mathrm{Pl}}$. Parametrically, we obtain for simultaneous breaking
\begin{equation}
\frac{\epsilon_{F,i}^4}{\chi_i}\sim
\frac{\mathrm{Im}\,C_{rs,i}}{y_r y_s}
\frac{v^2}{\Lambda_{F,i}^2}.
\end{equation}
Taking all these expressions together, for collective displacement scenarios $D\gg1$, the presence of these operators translates into a constraint on the deconstruction vev $v$, or on $v_{12}$ in the two-step scenario. Note that these are only parametric scalings, the complete expressions for $\epsilon_{(\tilde{G},F),i}$ can be found in \cref{eq:quality_CP_insertions}.

The quality thresholds in \cref{fig:displacement-vs-vev} are obtained by evaluating the induced QCD angle at the gauge-coupling configurations maximising $D$ for each deconstruction scale, and imposing
$|\bar{\theta}_{\rm ind}|<10^{-10}$. We consider each operator benchmark separately, summing the contributions from the relevant colour sectors without assuming cancellations. We then interpret the resulting constraints as caveats to take into account when incorporating heavier new physics: one should ensure that such sources of CP-violation are either absent or sufficiently suppressed. For the four-quark operators, one can for example control the chirality-breaking spurion sector, while the gluonic Weinberg operators are suppressed at two-loop order or above when generated by perturbative UV completions \cite{Abe:2017sam}. For the UV completion presented in Section~\ref{sec:UV_completions}, the triangular Yukawa texture ensures tree-level protection. Radiative corrections can affect the strong-CP solution in the collectively displaced regime, but their impact is suppressed when a state is sufficiently close to the QCD band; see \cref{app:yukawa_texture_quality}.

In conclusion, in the parameter space where the theory has a QCD-like axion state, the usual PQ-breaking quality problem applies through operators that break the corresponding direction in PQ space, while operators that affect a PQ direction associated with a heavier axion partner do not destabilise the strong CP solution. Finally, collective displacement ameliorates the PQ-breaking quality problem, but increases sensitivity to PQ-preserving sources of CP-violation in the UV. Quantum gravity is suggested to generate PQ-breaking operators, there is no such argument about the PQ-preserving ones, but they may be induced through generic UV physics. In either case, our results show that one must be careful to preserve the strong CP solution when building UV completions of the flavour deconstruction of QCD.

\section{UV completion: a flavour-PQ connection}
\label{sec:UV_completions}
In flavour-deconstructed QCD, we have shown how small CKM mixing emerges dynamically from non-renormalisable Yukawa operators involving the bifundamental scalars that break the flavour deconstruction spontaneously. The origin of these operators was left unspecified, as well as the anomaly sector inducing the QCD anomalies for the PQ symmetries of the two and three axions (for the partial and complete deconstruction, respectively). Here we attempt to address both completions at once with the same fermion content.

UV completions of the Yukawa sector in flavour deconstruction typically
introduce heavy extra vector-like fermions, see e.g.~\cite{FernandezNavarro:2024hnv,Davighi:2023evx,Barbieri:2023qpf,Greljo:2018tuh}. Similarly, the KSVZ approach to axion anomaly sectors uses heavy fermions that are vector-like under the SM but chiral under PQ~\cite{Kim:1979if,Shifman:1979if}. These features
point towards the intriguing idea of whether the same fermions that complete the axion sector could complete the Yukawa operators generating small quark mixing in the flavour deconstruction.

\begin{table}[t]
\centering
\renewcommand{\arraystretch}{1.17}
\setlength{\tabcolsep}{3pt}
\begin{minipage}[t]{0.505\textwidth}
\centering
\vspace{0pt}
\small\textbf{(a) Partial deconstruction}\par\medskip
\footnotesize
\begin{tabular}{@{}lccc@{}}
\hline
Field & $SU(3)_{12}\times SU(3)_3$ & $SU(2)_L\times U(1)_Y$ & $\left(U(1)^{\mathrm{PQ}}_{12},U(1)^{\mathrm{PQ}}_{3}\right)$ \\
\hline
$U_{12L}$ & $(\mathbf{3},\mathbf{1})$ & $(\mathbf{1},2/3)$ & $(1,0)$ \\
$U_{12R}$ & $(\mathbf{3},\mathbf{1})$ & $(\mathbf{1},2/3)$ & $(0,0)$ \\
$U_{3L}$ & $(\mathbf{1},\mathbf{3})$ & $(\mathbf{1},2/3)$ & $(0,1)$ \\
$U_{3R}$ & $(\mathbf{1},\mathbf{3})$ & $(\mathbf{1},2/3)$ & $(0,0)$ \\
\hline
$\Phi_{12}$ & $(\mathbf{1},\mathbf{1})$ & $(\mathbf{1},0)$ & $(1,0)$ \\
$\Phi_3$ & $(\mathbf{1},\mathbf{1})$ & $(\mathbf{1},0)$ & $(0,1)$ \\
$\phi_{23}$ & $(\mathbf{3},\overline{\mathbf{3}})$ & $(\mathbf{1},0)$ & $(1,0)$ \\
\hline
\end{tabular}
\end{minipage}%
\hfill
\begin{minipage}[t]{0.475\textwidth}
\centering
\vspace{0pt}
\small\textbf{(b) Complete deconstruction}\par\medskip
\footnotesize
\begin{tabular}{@{}lcc@{}}
\hline
Field & $SU(3)^3$ & $\left(U(1)^{\mathrm{PQ}}_{1},U(1)^{\mathrm{PQ}}_{2},U(1)^{\mathrm{PQ}}_{3}\right)$ \\
\hline
$U_{1L}$ & $(\mathbf{3},\mathbf{1},\mathbf{1})$ & $(1,0,0)$ \\
$U_{1R}$ & $(\mathbf{3},\mathbf{1},\mathbf{1})$ & $(0,0,0)$ \\
$U_{2L}$ & $(\mathbf{1},\mathbf{3},\mathbf{1})$ & $(0,1,0)$ \\
$U_{2R}$ & $(\mathbf{1},\mathbf{3},\mathbf{1})$ & $(0,0,0)$ \\
$U_{3L}$ & $(\mathbf{1},\mathbf{1},\mathbf{3})$ & $(0,0,1)$ \\
$U_{3R}$ & $(\mathbf{1},\mathbf{1},\mathbf{3})$ & $(0,0,0)$ \\
\hline
$\Phi_1$ & $(\mathbf{1},\mathbf{1},\mathbf{1})$ & $(1,0,0)$ \\
$\Phi_2$ & $(\mathbf{1},\mathbf{1},\mathbf{1})$ & $(0,1,0)$ \\
$\Phi_3$ & $(\mathbf{1},\mathbf{1},\mathbf{1})$ & $(0,0,1)$ \\
$\phi_{12}$ & $(\mathbf{3},\overline{\mathbf{3}},\mathbf{1})$ & $(1,0,0)$ \\
$\phi_{23}$ & $(\mathbf{1},\mathbf{3},\overline{\mathbf{3}})$ & $(0,1,0)$ \\
\hline
\end{tabular}
\end{minipage}
\caption{New fields and PQ charge assignments in the minimal UV completions of (a) partial and (b) complete flavour deconstruction. In panel (b), gauge representations are ordered as $SU(3)_1\times SU(3)_2\times SU(3)_3$. All vector-like quarks in panel (b) are $SU(2)_L$ singlets with hypercharge $Y=2/3$, while all new scalars are electroweak singlets. The SM fields are PQ neutral in both constructions.}
\label{tab:uv_two_panel}
\end{table}

To achieve this, we add $SU(2)_L$ singlet up-type quarks that are vector-like under the electroweak symmetry and the flavour deconstructed QCD, but chiral under the PQ symmetries. We later comment on the motivation for choosing this representation with respect to other possibilities. In partial deconstruction we only have one bifundamental scalar and two quark pairs $U_{12L,R}$ and $U_{3L,R}$, while in the complete deconstruction we have two bifundamentals and three quark pairs $U_{iL,R}$. We further add one PQ scalar for each PQ symmetry, 
which will break spontaneously the PQ symmetry and provide the axion angular modes.

As usual, sufficient quality of the PQ symmetries requires protection against PQ-breaking scalar singlet operators, from operators involving the KSVZ quarks, and also from operators involving the deconstruction scalars when these are charged, as we consider in \cref{tab:uv_two_panel}.
Building a UV quality-protective sector is beyond the scope of this work.

The minimal PQ assignments of Table~\ref{tab:uv_two_panel} allow the heavy quarks to induce the desired QCD anomalies. Charging the flavour-deconstruction scalars also allows us to retain the necessary couplings to induce the required light-quark mixing that generates the CKM matrix dynamically. The interactions relevant for flavour mixing are
\begin{equation}
\begin{aligned}
\mathcal L\supset{}&
\sum_i\left(y_i\,\overline U_{iL}\Phi_iU_{iR}
+\lambda_i\,\overline q_{iL}\widetilde H U_{iR}\right)+\sum_{i,j}\left(
\kappa_{ij}\,\overline U_{iL}\phi_{ij}u_{jR}
+\eta_{ij}\,\overline U_{iL}\phi_{ij}U_{jR}\right)+\mathrm{h.c.}\,,
\end{aligned}
\label{eq:uv_minimal_lagrangian}
\end{equation}
where the second sum contains only the bifundamental scalars present in the corresponding model. For $i=12$, $q_{12L}$ denotes the two light-family doublets and $\lambda_{12}$ a vector of couplings. The diagonal Yukawa couplings for SM quarks are also present, as in \cref{eq:partial_Yukawas_effective,eq:complete_Yukawas_effective}. Other allowed terms mixing $U_{iL}$ with right-handed quarks on the same site can be removed by rotations among fields with identical gauge and PQ charges.

The vevs of the PQ scalars are associated with the axion decay constants. For the PQ scalars involved in generating quark mixing, we consider the case where their vevs are much larger than those of the corresponding deconstruction scalars. The PQ vevs then dominate the masses of the corresponding heavy quarks $M_i\simeq y_i\langle\Phi_i\rangle$, which become proportional to the axion decay constants. Assuming $y_i\sim 1$, integrating out these heavy quarks generates Yukawa operators suppressed by the axion decay constants rather than by unrelated flavour scales.

For $SU(3)_{12}\times SU(3)_3$, integrating out $U_{12}$ gives
\begin{equation}
Y_u\sim
\begin{pmatrix}
y^u_{ij} & c^u_{i3}\,\dfrac{v_{23}}{\langle \Phi_{12}\rangle}\\[4pt]
\boldsymbol 0 & y_t
\end{pmatrix},
\qquad
V_{cb}\sim V_{ub}\sim\frac{v_{23}}{\langle \Phi_{12}\rangle}\sim\frac{v_{23}}{f_{12}},
\label{eq:uv_minimal_two_site}
\end{equation}
where $c^u_{i3}\sim\lambda_i \kappa_{12,3}$ and $i,j=1,2$. Instead, the down-quark mass matrix remains diagonal, and CKM mixing originates only from the up sector. Remarkably, the relation above connects one of the axion decay constants with the bifundamental vev through the condition of generating the correct CKM mixing. This correlation leads to the shaded region highlighted in the plots of \cref{sec:dec_2}.

For $SU(3)_1\times SU(3)_2\times SU(3)_3$, integrating out the heavy quarks of the Lagrangian in \cref{eq:uv_minimal_lagrangian} gives 
\begin{equation}
Y_u\sim
\begin{pmatrix}
y_u & c^u_{12}\dfrac{v_{12}}{\langle\Phi_1\rangle}
&c^u_{13}\dfrac{v_{12}v_{23}}{\langle\Phi_1\rangle \langle\Phi_2\rangle}\\[7pt]
0&y_c&c^u_{23}\dfrac{v_{23}}{\langle\Phi_2\rangle}\\[7pt]
0&0&y_t
\end{pmatrix}.
\label{eq:uv_minimal_three_site}
\end{equation}
where $c_{ij}\sim\lambda_i \kappa_{ij}$. Here we keep the correlation between $v_{23}$ and $f_2$, while achieving an extra parametric correlation connecting $v_{12}$ and $f_1$ in order to generate the CKM mixing involving the first quark family,
\begin{equation}
V_{cb}\sim\frac{v_{23}}{\langle \Phi_2\rangle}\sim\frac{v_{23}}{f_2},
\qquad
V_{us}\sim\frac{V_{ub}}{V_{cb}}\sim\frac{v_{12}}{\langle \Phi_1\rangle}\sim\frac{v_{12}}{f_1}.
\label{eq:uv_minimal_ckm}
\end{equation}
Note that these correlations imply that, if flavour deconstruction happens at low scale (e.g. near the TeV scale), two of the axion decay constants are just a few orders of magnitude larger. For example, for the two-step benchmark of Section \ref{sec:dec_3}, $v_{23}=1\,\mathrm{TeV}$ and $v_{12}=1000\,\mathrm{TeV}$, we obtain parametrically $f_{2}\sim 100\,\mathrm{TeV}$ and $f_{1}\sim 10^{4}\,\mathrm{TeV}$. Instead, in either case, $f_3$ and correspondingly the mass of $U_{3,L/R}$ remain uncorrelated to the flavour structure and can be higher or lower than the deconstruction scales.\footnote{Note that these estimates are valid provided that $c^u_{12}\sim y_c$.} These constructions are reminiscent of flaxion and axiflavon models~\cite{Ema:2016ops,Calibbi:2016hwq}. In the present framework, the PQ-breaking scalar VEVs generate the masses of the vector-like flavour messengers, as in related constructions~\cite{Bonnefoy:2019lsn,Hor:2025gxo}, while the bifundamental VEVs break the flavour-deconstructed gauge symmetry
and generate inter-site quark mixing.

The block-triangular textures in \cref{eq:uv_minimal_two_site,eq:uv_minimal_three_site} ensure alignment at tree level for local Yukawa insertions. Small instantons can, however, resolve the exchange of the vector-like quarks, so that the phases of the individual site amplitudes need no longer contribute to the QCD phase. In the three-site model, the resulting charm-site contribution can be suppressed by lowering the messenger masses and the link couplings, keeping the ratios that determine the CKM matrix fixed. Alternatively, a UV completion with left--right parity acting within each colour site could protect the alignment, provided that parity-breaking thresholds remain sufficiently small. We discuss this source of misalignment and its implications in \cref{app:yukawa_texture_quality}. This is relevant to ensure the strong CP solution in the region of collective displacement, not necessarily when there is a state in the QCD band.

Since each heavy quark transforms as a fundamental under its colour factor, is an $SU(2)_{L}$ singlet with $2/3$ hypercharge and carries one unit of chiral PQ charge under its family PQ, the corresponding anomaly coefficients are $N_i=1$ and $E_i=8/3$, i.e. a common $E_i/N_i=8/3$ ratio. This also avoids the production of dangerous domain walls for the two or three PQ symmetries, $N_{i,\mathrm{DW}}=1$, see also the discussion in \cref{sec:cosmo}. Considering heavy quark doublets instead of singlets would have the advantage of minimally breaking the accidental $U(2)^5$ flavour symmetry that allows TeV scale deconstruction in the hierarchical breaking benchmark\footnote{And the flavour-PQ correlations with quark doublets would involve $f_3$ rather than $f_{1}$, namely $V_{cb}\sim  v_{23}/f_3$ and $V_{us}\sim V_{ub}/V_{cb}\sim  v_{12}/f_2$. }, but it would lead to $N_{i,\mathrm{DW}}=2$ and one is forced to pre-inflationary cosmology and consequently large decay constants and fermion masses. Instead, considering quark singlets typically delivers non-minimal flavour spurions, but since we expect them to be at least 100 TeV or heavier and our CKM originates from the up sector only, the analysis of Ref.~\cite{FernandezNavarro:2024hnv} suggests one may still have $v_{23}\sim1\,\mathrm{TeV}$ despite the non-minimal flavour spurions. In this direction, a dedicated flavour-physics analysis would be interesting for future work. If we had considered quark singlets of down-type, then the CKM would be generated from the down sector and flavour limits would be stronger. Finally, the bifundamental scalars contain gauge-invariant determinant phases in addition to the phases of the $\Phi_i$. These can be lifted by allowing the determinant couplings $\mu \det \phi_{12,23}$, which leaves three anomalous PQ symmetries with a less minimal charge assignment, see \cref{app:ALP}. Alternatively, non-renormalisable scalar interactions preserving the minimal PQ charge assignments can also lift these extra angular modes. Other charge assignments to lift these phases at renormalisable level, while retaining the origin of the CKM and flavour-PQ correlations achieved in this section, are discussed in \cref{app:ALP}, which also derives the induced couplings to SM quarks and the corresponding flavour-violating effects.

We conclude that it is possible to UV complete both the Yukawa sector of flavour deconstruction and the axion anomaly sector using the same simple set of heavy quarks, delivering interesting correlations between axion decay constants and the deconstruction scales through the dynamical explanation of small CKM mixing.

\section{Cosmological history}
\label{sec:cosmo}
Besides being a particularly elegant solution to the strong CP problem, axions are also natural DM candidates. The misalignment mechanism~\cite{Preskill:1982cy,Abbott:1982af,Dine:1982ah} allows the production of cold axions in the early universe that can account for the observed dark matter abundance, making the QCD axion one of the most important targets for experiments over the past several decades~\cite{Irastorza:2018dyq}. The models studied in this paper share this same production mechanism, with the caveat that several axions with coupled potentials can not only share the role of DM candidate, but also transfer their populations among one another during their cosmological evolution~\cite{Hill:1988bu,Kitajima:2014xla,Ho:2018qur,Cyncynates:2023esj,Dunsky:2025sgz,Lee:2026umy, Li:2025uwq, Li:2026yyx}.

The axion fields evolve in an expanding universe as 
\begin{equation}
    \ddot \theta_i+3H\dot \theta_i+\frac{\partial  V(\bm{\theta})}{f_i^2\partial \theta_i}=0,
    \label{eq:dm:eom}
\end{equation}
with $\theta_i \equiv a_i/f_i+\bar{\theta}_i$. Note that, in this expression repeated indices are not summed. The potential given in deconstruction models can be generically written as
\begin{align}
    \label{eq:th_pot}
    -V(\bm{\theta}) = \LambdaQCD^4(T) \cos(\sum_i \theta_i N_i)+\sum_{C\in C_B} \Lambda_C^4(T) \cos \left(\sum_{i \in C}\theta_i \right)\,,
\end{align}
where bold letters, such as $\bm{\theta}=\left(\theta_1,\dots, \theta_N\right)$, correspond to vectors in axion space. Here, the different breakings of QCD deconstructions can be captured by the corresponding indices. For instance, a two-step breaking $SU(3)_1\times SU(3)_2\times SU(3)_3 \to SU(3)_{12}\times SU(3)_3 \to SU(3)_{\textrm{QCD}}$ is captured by the breaking indices $C_B=\{\{1\},\{2\},\{3\},\{1,2\}\}$, and similarly for the other scenarios.

At early times, when the axion masses are much smaller than the Hubble expansion rate, the fields remain approximately frozen at their initial misalignment angles, $\theta_{i,\mathrm{ini}}$. As the universe expands and the Hubble rate decreases, each axion mode begins to oscillate when its mass becomes comparable to $3H$. Since the potential couples the axion fields, these modes are generally linear combinations of the original fields. To characterise these directions, the mass matrix can be obtained by expanding the original potential in \cref{eq:th_pot},  
\begin{equation}
\bm{M}_{ij}^2 =\frac{1}{f_i f_j}\left[\LambdaQCD^4+\sum_{C\in C_B} \Lambda_C^4 \delta_{i C}\delta_{j C} \right],
\end{equation}
where $\delta_{iC}$ is one if $i\in C$ and zero otherwise. However, what determines the evolution and DM abundances of the different axions are the eigenvalues $m_\alpha^2(T)$ and eigenvectors of the mass matrix. When the eigenvectors vary sufficiently slowly, the onset of oscillations for each mode can be estimated from
\begin{equation}
\label{eq:mis_onset}
    m_\alpha(T_{\mathrm{osc},\alpha})\simeq 3H(T_{\mathrm{osc},\alpha}),
\end{equation}
which is valid as long as the angles are small and the mixing varies slowly near the onset of oscillations.

Once the axions are oscillating in the harmonic regime, their evolution can be described in terms of the number density of each mass eigenstate, $n_\alpha=\rho_\alpha/m_\alpha$, where $\rho_\alpha$ is the energy density averaged over oscillations. If the masses and mixing angles evolve adiabatically, the comoving number density of each eigenstate is approximately conserved,
\begin{equation}
\frac{d}{dt}\left[R^3(t)\frac{\rho_\alpha(t)}{m_\alpha(t)}\right]
\simeq 0,
\label{eq:dm}
\end{equation}
where $R(t)$ denotes the scale factor. Assuming conservation of comoving entropy, this is equivalent to conservation of the axion yield,
\begin{equation}
Y_\alpha \equiv \frac{n_\alpha(T)}{s(T)}
= \frac{\rho_\alpha(T)}{m_\alpha(T)s(T)},
\end{equation}
with $s(T)$ the entropy density.

However, as the universe evolves, even after the onset of oscillations, the individual axion yields can change through conversion between mass eigenstates, while their sum remains approximately conserved. Such conversion can occur near an avoided level crossing, where two mass eigenvalues approach one another but remain separated by their mixing. Across the crossing, the corresponding eigenstates can exchange their dominant components in terms of the original axion fields. Depending on how rapidly the composition of these states changes, a transfer of population may occur~\cite{Murai:2024nsp}. 

Restricting ourselves to an approximately isolated pair of axion fields, $a_i$ and $a_j$, an avoided crossing occurs at a temperature $T_\times$ when
\begin{equation}
    \LambdaQCD^4(T_\times)
    \left(\frac{1}{f_i^2}-\frac{1}{f_j^2}\right)
    +
    \sum_{C\in C_B}\Lambda_C^4(T_\times)
    \left(
    \frac{\delta_{iC}}{f_i^2}
    -
    \frac{\delta_{jC}}{f_j^2}
    \right)=0,
    \label{eq:dm:crossing}
\end{equation}
provided that this expression changes sign and the off-diagonal entry $(\bm M^2)_{ij}$ is non-zero, preventing the physical masses from becoming equal. Denoting the two mass eigenstates by $H$ and $L$, the probability of a transition between them is given in the Landau--Zener approximation by~\cite{Dunsky:2025sgz}
\begin{equation}
    P_{\mathrm{LZ}}=e^{-\pi\gamma_{ij}/2},
    \qquad
    \gamma_{ij}
    =
    \left.
    \frac{
    4\left[(\bm M^2)_{ij}\right]^2
    }{
    (m_H+m_L)
    \left|
    \frac{d}{dt}
    \left[(\bm M^2)_{ii}-(\bm M^2)_{jj}\right]
    \right|
    }
    \right|_{T=T_\times}.
    \label{eq:dm_LZ}
\end{equation}
For this conversion to happen both modes need to be already oscillating. Furthermore, this formula holds if the variation in the off-diagonal terms is negligible and the difference of the diagonals varies approximately linearly. Under these assumptions, the conversion of yields can be approximated as
\begin{equation}
    Y_H^{\mathrm{f}}
    \simeq    (1-P_{\mathrm{LZ}})Y_H^{\mathrm{i}}    +P_{\mathrm{LZ}}Y_L^{\mathrm{i}}, \quad   Y_L^{\mathrm{f}} \simeq(1-P_{\mathrm{LZ}})Y_L^{\mathrm{i}}+P_{\mathrm{LZ}}Y_H^{\mathrm{i}}.
    \label{eq:yield_conversion}
\end{equation}
For $\gamma_{ij}\gg1$, the evolution through the crossing is adiabatic, and each mass eigenstate retains its yield. In the opposite limit, $\gamma_{ij}\ll1$, the crossing is sudden, and the populations are exchanged. The total yield is conserved, yet its redistribution among states of different masses can alter the final dark matter abundance. Further isolated crossings can carry this transfer through the axion spectrum, leaving the final abundances shaped by the succession of crossings and the degree of adiabaticity at each encounter. When several crossings overlap, however, this pairwise picture gives way to a collective evolution, which must be followed beyond the two-state approximation.

Although we will perform the phenomenological analysis numerically, in some limiting cases we can perform an analytical estimate of the DM abundance. To do this, we first need to understand the temperature dependence of the instanton potentials. For the QCD axion potential we use a power-law approximation of the form of Ref.~\cite{DiLuzio:2020wdo},
\begin{equation}
\Lambda_{\rm QCD}^4(T)\equiv\chi_{\rm QCD}(T)\simeq\chi_{\rm QCD}(0)\,\min\left[1,\left(\frac{T_{\rm QCD}}{T}\right)^{2\gamma}\right],
\label{eq:QCD_potential}
\end{equation}
with $\gamma=4$ and $T_{\rm QCD}=160$~MeV, while
for the different small-instanton potentials, we can obtain an estimate by integrating the one-loop instanton density over the instanton size,
\begin{equation}
    \Lambda_C^4(T)
    \simeq
    \Lambda_C^4(0)
    \left[
    \frac{V_{\mathrm{eff},C}^2(0)}
         {V_{\mathrm{eff},C}^2(T)}
    \right]^{(b_C-4)/2},\quad \textrm{with }   V_{\mathrm{eff},C}^2(T)
    =
    V_{\mathrm{br},C}^2(T)
    +
    \frac{c_C}{12}T^2\, ,
    \label{eq:dm_small_instanton_temperature}
\end{equation}
where $b_C$ is the one-loop coefficient of the gauge beta function of the corresponding sector. The effective scale, $V_{\mathrm{eff},C}(T)$ in \cref{eq:dm_small_instanton_temperature}, captures two different contributions: the suppression from the link condensates, described by $V_{\mathrm{br},C}(T)$, and thermal screening, with coefficient $c_C$. Although we do not discuss the details, this result follows from integrating the instanton contribution
$\rho^{b_C-5}\exp[-4\pi^2V_{\mathrm{eff},C}^2(T)\rho^2]$ at one-loop, see \cref{app:thermal_pot} for details. At low temperatures the potential approximately approaches its zero-temperature value, whereas above the relevant symmetry-restoration temperatures it scales as
\begin{equation}
    \Lambda_C^4(T)\propto T^{-(b_C-4)}.
\end{equation}
Thus, as we can see from the previous expression, the different matter content can therefore give different temperature dependences to the small-instanton contributions.

Considering these classes of potentials, two limiting scenarios can arise from misalignment: QCD-dominated or small-instanton-dominated production. Assuming radiation domination, and small initial angles both can be described by
\begin{equation}
    m_X(T)\simeq m_{X,0}\left(\frac{T_{*,X}}{T}\right)^{n_X},
    \qquad
    T_{\mathrm{osc},X}\simeq
    \left[
    \frac{m_{X,0} M_{\ast}T_{*,X}^{n_X}}
    {3\sqrt{\pi^2g_*(T_{\mathrm{osc},X})/90}}
    \right]^{1/(n_X+2)},\label{eq:Tosc_X}
\end{equation}
when oscillations begin in the high-temperature regime, with $n_X=(b_C-4)/2$. Here $T_{\ast,C}=\sqrt{12 V_{\textrm{eff}}^2(0)/c_C}$ and $M_{\ast}$ is the reduced Planck mass. For QCD the same formula applies substituting the shape and values of \cref{eq:QCD_potential}. Conservation of the yield then gives
\begin{equation}
    \Omega_Xh^2\simeq
    \frac{s_0}{\rho_{\mathrm{crit},0}/h^2}
    \frac{
        m_{X,0}\,m_X(T_{\mathrm{osc},X})\,
        f_X^2\theta_{X,\mathrm{ini}}^2
    }{
        2s(T_{\mathrm{osc},X})
    },
    \label{eq:dm_abundance}
\end{equation}
where $\theta_{X,\mathrm{ini}}$ is the initial displacement angle and $f_X$ is the effective decay scale. Note that we have explicitly kept the mass at the oscillation and the mass at current times, since at the onset one state needs not be associated with the same instanton potential as at current times. For this formula, we have assumed no non-adiabatic transfer between mass eigenstates, however, one could approximatively account for it using \cref{eq:yield_conversion}. Note that for the small-instanton-dominated scenario, the potential can be assumed constant $n_X=0$, if the oscillation begins after the phase transition, $T_{\textrm{osc}, X}\ll T_{C}$.

\begin{figure}
    \centering
    \includegraphics[width=0.85\linewidth]{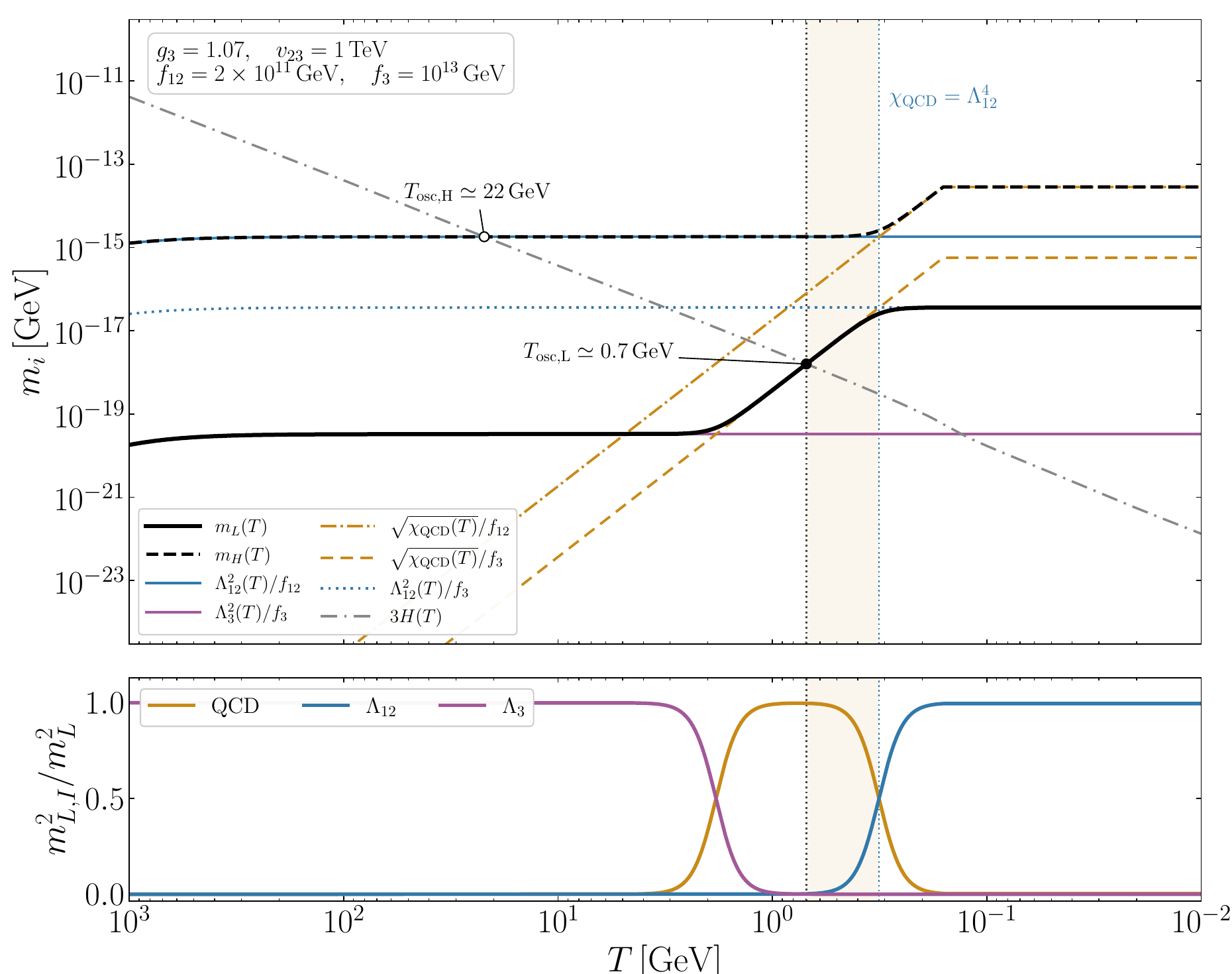}
    \caption{Illustrative misalignment scenario, where at the onset of oscillations $m(T_{\rm{osc}})$ is given by a different scale than at zero-temperature. \textit{Top}: masses of the light and heavy modes as functions of $T$. \textit{Bottom}: fraction of the light-axion mass squared from each instanton scale.}
    \label{fig:illustrative_case_mis}
\end{figure}

We can already see that departures from the standard axion behaviour are possible. Even if an axion follows the same scaling as the standard QCD axion, the temperature dependence of its mass at the onset of oscillations need not be governed by QCD instantons. In \cref{fig:illustrative_case_mis}, we illustrate this possibility in the two-axion theory: the low-$T$ masses are dominated by one contribution to the potential, while a different contribution controls the mass of each state at the onset of its oscillations. Hence, it is important to keep both masses distinct in \cref{eq:dm_abundance}. Note as well that this may or may not happen with a crossover. For instance, \cref{fig:illustrative_case_mis} shows this behaviour where the light and heavy states are always associated with $a_{12}$ and $a_3$ respectively, so there is no exchange of population here. This leads to a very interesting behaviour. A priori, even in the scenario in which one of the axions is QCD-like at zero temperature, its DM production can be given by one of the other instanton contributions of the theory, modifying the predictions along the QCD line.

Before specialising to the different flavour-deconstruction scenarios, we must distinguish the possible cosmological histories according to whether each PQ symmetry is broken before or after inflation. Since different sectors need not share the same history, several combinations are possible, with their main differences arising in two respects. First, in the post-inflationary scenario, the initial misalignment angle varies between causally disconnected regions. If explicit PQ breaking is negligible at the transition, the angle samples its full periodic range, giving $\langle\theta_i^2\rangle=\pi^2/3$ for a uniform distribution over $[-\pi,\pi)$. In the pre-inflationary scenario, provided that PQ breaking occurs sufficiently early during inflation and the symmetry is not restored afterwards, one patch is expanded to encompass the observable universe. Its approximately homogeneous initial angle can then be treated as a free parameter.

Second, the relevant cosmological constraints and additional production mechanisms differ. In the post-inflationary scenario, global strings can form through the Kibble mechanism~\cite{Kibble:1976sj}. Domain walls subsequently attach to them when the explicit-breaking potentials become dynamically important. For the standard QCD axion this occurs around the QCD epoch, whereas in our models the small-instanton potentials can affect the network earlier. In the usual single-axion case, a network with one wall attached to each string, $N_{\mathrm{DW}}=1$, is unstable and collapses. For $N_{\mathrm{DW}}>1$, inequivalent degenerate vacua can support a long-lived network which would eventually dominate the energy density unless a mechanism causes it to disappear. With several coupled axions, the fate of the network instead depends on the full vacuum structure and the sequence in which the different potentials become important. Axions emitted by strings and by the decay of the string-wall network provide an additional contribution to the relic abundance.

In the pre-inflationary scenario, inflation dilutes any pre-existing defects. However, axion modes that are sufficiently light during inflation acquire quantum fluctuations, which can generate dark matter isocurvature perturbations, that is, fluctuations in the axion density relative to radiation. Bounds on these perturbations from the cosmic microwave background constrain combinations of the inflationary Hubble scale and the axion contribution to dark matter. We examine these cosmological possibilities before presenting the relic-abundance predictions for the different flavour-deconstruction scenarios.  

\subsection{Topological defects and isocurvature bounds}

Although hybrid histories are possible, in which some PQ symmetries are broken before inflation and others afterwards, we focus on the two limiting cases where all PQ symmetries share the same history. In the pre-inflationary case, we assume that the symmetries are broken sufficiently early during inflation and are not restored afterwards. 

\paragraph{Domain walls.} To determine whether the axion potential supports domain walls between physically distinct degenerate vacua, we must first identify its disconnected minima. We take the angles $\theta_i$ to have fundamental periodicities $\theta_i\equiv\theta_i+2\pi$, and assume that the instanton contributions have aligned minima. For one axion with potential $V=\Lambda^4[1-\cos(\NDW\theta)]$, the vacuum condition is $\NDW\theta=0\pmod{2\pi}$, giving $|\NDW|$ distinct vacua.

For $N$ axions and $M$ nonzero contributions to the potential, the corresponding conditions can be written as
\begin{equation}
    \mathcal A\bm{\theta}=2\pi\bm m,
    \qquad \bm m\in\mathbb Z^M,
    \label{eq:dw:vacuum_conditions}
\end{equation}
where the rows of the integer $M\times N$ matrix $\mathcal A$ are the anomaly vectors of the different contributions. If $M=N$ and the matrix has full rank, the number of physically distinct vacua is $N_{\mathrm{vac}}=|\det\mathcal A|$~\cite{Kondo:2025hdc}. A unique vacuum therefore requires $|\det\mathcal A|=1$.

In deconstruction models, intermediate instantons and the QCD contribution can give $M>N$. All nonzero contributions must then be included, since an additional term can lift degeneracies left by a subset of the potential. For $\operatorname{rank}\mathcal A=N$, the general result is\footnote{This result can be also obtained by rewriting the vacuum conditions in terms of independent $2\pi$-periodic angles, each with an integer number $d_i$ of allowed values. This procedure, known as the Smith normal form, gives $N_{\mathrm{vac}}=\prod_i d_i$, equal to the greatest common divisor above, see also Ref.~\cite{Lee:2026umy}.}
\begin{equation}
    N_{\mathrm{vac}}
    =
    \gcd\left\{
    |\det\mathcal A_I|:\ |I|=N
    \right\},
    \label{eq:dw:rectangular}
\end{equation}
where $\mathcal A_I$ is obtained by selecting $N$ rows of $\mathcal A$. This is a natural generalisation of the result of Ref.~\cite{Kondo:2025hdc}: each choice of $N$ rows of $\mathcal A$ fixes $|\det\mathcal A_I|$ candidate vacua, and the remaining rows can only lift part of this degeneracy, so that the true vacua are those common to all choices. Note that full rank, $\operatorname{rank}\mathcal A=N$, is required to obtain isolated vacua, otherwise continuous flat directions remain.

For the breaking patterns considered here, in which the product colour group is broken to diagonal QCD either directly or in two steps, provided that the nonzero potentials fix all independent axion directions, the vacuum conditions reduce to
\begin{equation}
    N_i\theta_i=0\pmod{2\pi},
    \qquad i=1,\ldots,N.
\end{equation}
These conditions also minimise every intermediate contribution, whose argument is a sum of the corresponding site angles $N_i\theta_i$, and the QCD contribution, whose argument is $\sum_i N_i\theta_i$. Each $2\pi$-periodic angle therefore has $|N_i|$ distinct vacuum values, giving
\begin{equation}
    N_{\mathrm{vac}}=\prod_{i=1}^{N}|N_i|.
\end{equation}
A unique vacuum thus requires $|N_i|=1$ for every site. 

This is the reason why the UV completions of \cref{sec:UV_completions} are built with $SU(2)_L$-singlet vector-like quarks. For a single vector-like quark of unit PQ charge in the representation $(\mathcal C_Q,\mathcal I_Q)$ of $SU(3)_i\times SU(2)_L$, the anomaly coefficient is $N_i=2\,T(\mathcal C_Q)\,d(\mathcal I_Q)$~\cite{DiLuzio:2020wdo}, which for a colour triplet reduces to the dimension of the $SU(2)_L$ representation, $N_i=d(\mathcal I_Q)$. Any quark charged under $SU(2)_L$ therefore gives $N_i\geq2$, and hence, a unique vacuum requires an $SU(2)_L$ singlet, up to cancellations between several quarks with opposite PQ charges.

\paragraph{Contribution from global strings.}
In the post-inflationary scenario, each PQ transition can produce a network of global strings through the Kibble mechanism~\cite{Kibble:1976sj}. Then, the evolution of this network approaches a scaling regime, with energy density $\rho_{\rm str}\simeq4\xi\mu H^2$ and tension $\mu\simeq\pi f_X^2\ln(m_r/H)$, where $m_r$ is the mass of the radial mode and $\xi$ parametrises the string density. Numerical simulations indicate that $\xi$ can grow logarithmically with time~\cite{Gorghetto:2018myk,Gorghetto:2020qws}. For simplicity, here we consider a mode approximately aligned with an individual PQ sector, so that $f_X$ also determines its string tension.

The network continuously radiates axions at a rate $\Gamma_a\simeq2H\rho_{\rm str}$, where the emission is dominated by momenta of order $\bar x H$, with $\bar x\sim10$. Integrating this emission during radiation domination gives
\begin{equation}
    n_X^{\rm str}(T)
    \simeq
    \frac{8\pi\,\xi(T)\ln[m_r/H(T)]}{\bar x}\,
    f_X^2H(T),
    \label{eq:str_n}
\end{equation}
while the network remains in the scaling regime. This expression estimates the number density of axions emitted up to temperature $T$. Evaluating it near $T_{{\rm osc},X}$ allows a comparison with the harmonic misalignment estimate,
$n_X^{\rm mis}\simeq\tfrac32\langle\theta_{X,\rm ini}^2\rangle f_X^2H(T_{{\rm osc},X})$, giving
\begin{equation}
    \frac{n_X^{\rm str}}{n_X^{\rm mis}}
    \simeq
    \frac{16\pi\,\xi\ln(m_r/H)}
    {3\bar x\langle\theta_{X,\rm ini}^2\rangle}.
\end{equation} 
For an isolated sector with $N_X=1$, the domain walls that attach to the strings render the network unstable. However, the disappearance need not coincide with the onset of homogeneous oscillations. Further emission and nonlinear evolution~\cite{Gorghetto:2020qws} can modify the population estimated in \cref{eq:str_n}. Once these processes have ended, the resulting yield is approximately conserved if the axions remain decoupled and evolve adiabatically.

In our models, the different PQ transitions can produce several string populations. When individual site potentials dominate and mixing is small, we treat these populations independently, with their evolution governed by the corresponding temperature-dependent masses.\footnote{If the QCD potential becomes important before the orthogonal directions are lifted by the other instanton potentials, it can instead connect strings of different species into bundles~\cite{Lee:2024toz,Kondo:2025hdc}. We are neglecting this collective evolution by treating the different string networks as independent.} For the numerical computations in \cref{sec:dec_2_DM,sec:dec_3_DM}, we use the nonlinear prescription of Ref.~\cite{Gorghetto:2020qws} when the mass continues to grow during the relevant evolution, and the constant-mass estimate of Ref.~\cite{Gorghetto:2025uls} when the potential has already saturated. The resulting populations are projected onto the mass eigenstates, with subsequent conversion at level crossings described by \cref{eq:dm_LZ} and added to the misalignment contribution. Although this treatment improves the DM prediction for the post-inflationary scenario, these computations still have large uncertainties, which we will comment on in the following section.

\paragraph{Isocurvature bounds.}
In the pre-inflationary scenario, the initial angles are approximately homogeneous over the observable Universe, up to quantum fluctuations acquired during inflation. Assuming that all axion modes are light, $m_\alpha\ll H_I$, and that the decay constants remain unchanged, the canonically normalised fields acquire independent fluctuations of amplitude $H_I/(2\pi)$. These fluctuations induce variations in the final dark-matter abundance through its dependence on the initial angles. If the axions are spectator fields during inflation, their fluctuations are uncorrelated with the curvature perturbation, giving
\begin{equation}
    \mathcal P_S=
    \left(\frac{H_I}{2\pi}\right)^2
    \sum_i\frac{1}{f_i^2}
    \left(
    \frac{1}{\Omega_{\rm DM}}
    \frac{\partial\Omega_{\rm ax}}
    {\partial\theta_{i,\rm ini}}
    \right)^2,
    \label{eq:iso_PS}
\end{equation}
where $\Omega_{\rm ax}=\sum_\alpha\Omega_\alpha$ denotes the present abundance of the axion states contributing to cold dark matter. The derivatives are taken with respect to the original initial angles, using the abundance obtained after the full cosmological evolution. 
For independent harmonic modes, $\Omega_X\propto\theta_{X,\rm ini}^2$, this reduces to
\begin{equation}
    \mathcal P_S=
    \left(\frac{H_I}{\pi}\right)^2
    \sum_X\frac{r_X^2}
    {f_X^2\theta_{X,\rm ini}^2},
    \qquad
    r_X\equiv\frac{\Omega_X}{\Omega_{\rm DM}}.
    \label{eq:iso:harmonic}
\end{equation}
Planck constrains an uncorrelated, approximately scale-invariant cold-dark-matter isocurvature mode to $\beta_{\rm iso}<0.038$ at $95\%$ confidence level~\cite{Planck:2018jri}. Imposing this bound, we obtain
\begin{equation}
    H_I\lesssim2.9\times10^{-5}
    \left[
    \sum_X\frac{r_X^2}
    {f_X^2\theta_{X,\rm ini}^2}
    \right]^{-1/2}.
    \label{eq:iso_HI}
\end{equation}
When a single mode accounts for all of the dark matter, its initial angle is fixed by the relic-abundance condition, and the bound reduces to the usual single-axion bound on the inflationary Hubble scale, $H_I\lesssim2.9\times10^{-5}f_X|\theta_X^{\rm DM}|$.

\begin{figure}[tb]
    \centering
    \includegraphics[width=\linewidth]{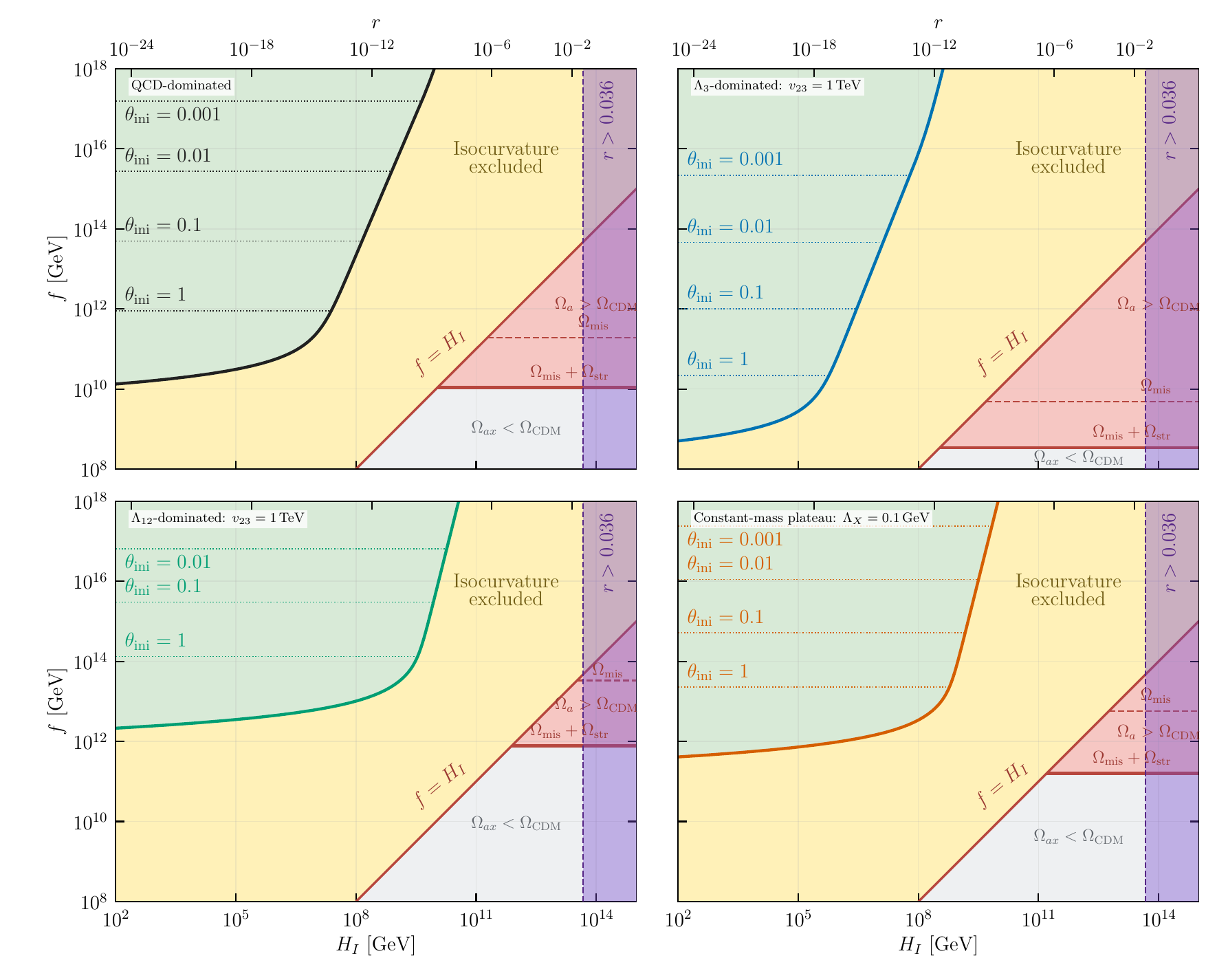}
    \caption{Isocurvature bounds and dark-matter abundance for several benchmarks dominated by a single axion. The orange diagonal line corresponds to $H_I=f$ and schematically separates the pre- and post-inflationary scenarios. In the post-inflationary scenario, the red dashed (solid) horizontal line marks the observed DM abundance from misalignment alone (misalignment plus strings), with the regions above and below the solid line overproducing and underproducing DM, respectively. The yellow region is excluded by isocurvature bounds, while the green region shows the allowed parameter space where the axion accounts for all DM, with the corresponding initial misalignment angles indicated. The purple band indicates the region excluded by the bound on the tensor-to-scalar ratio, $r<0.036$ at 95\% confidence, from Ref.~\cite{BICEP:2021xfz}.}
    \label{fig:isocurvature_bounds}
\end{figure}

To have a more practical idea of how the isocurvature bounds change with respect to the standard axion case, we can compute the analytical misalignment estimates for the $SU(3)_{12}\times SU(3)_3$ deconstruction scenario. The bound on the inflationary Hubble scale scales as (see next sections for the scalings)
\begin{equation}
    H_I^{\rm max}\propto
    \begin{cases}
        f_{\rm QCD}^{5/12} \, ,
        & \text{QCD-dominated},\\
        f_3^{43/110}\left(f_{12}^{35/94}\right)v_{23}^{-1/2}\, ,
        & \text{$\Lambda_3(\Lambda_{12})$-dominated},\\
        f_{\rm X}^{1/4}\Lambda_{\rm X}^{-1/2},
        & \text{instanton-dominated plateau}.
    \end{cases}
    \label{eq:iso_scalings}
\end{equation}
Here each mode is assumed to account for all of the dark matter, with its initial angle fixed by the corresponding relic-abundance condition. The constant-mass plateau corresponds to the regime where the small-instanton potential has reached its zero-temperature value before oscillations begin, see the discussion below Eq.~\eqref{eq:dm_abundance}. These scaling estimates are only valid for $\theta_i\ll \pi$, and anharmonic contributions must be taken into account for large angles.

Including anharmonicities, we summarise the isocurvature bounds and the different DM production scenarios in \cref{fig:isocurvature_bounds}, assuming that a single axion accounts for all of the dark matter. The benchmarks are mainly chosen for illustrative purposes. The QCD-dominated case reproduces the familiar behaviour of the standard QCD axion, while the small-instanton contributions can substantially modify the allowed parameter space. Even for the same deconstruction scale, $v_{23}=1\,\mathrm{TeV}$, the different instanton sectors and gauge couplings lead to different axion masses and cosmological histories. These differences arise because the relic-abundance condition fixes the initial misalignment angle for each value of $f$. A potential that produces a larger abundance at a given $f$ requires a smaller initial angle, making the relative inflationary fluctuations larger and tightening the isocurvature bound. For instance, at $f=10^{12}\,\mathrm{GeV}$, the QCD benchmark allows $H_I\lesssim2\times10^7\,\mathrm{GeV}$, whereas the $\Lambda_3$ benchmark requires $H_I\lesssim3\times10^6\,\mathrm{GeV}$.

\subsection{Dark Matter of \texorpdfstring{$SU(3)_{12}\times SU(3)_{3}$}{}}
\label{sec:dec_2_DM}

As we have seen, predictions for DM in deconstruction models can differ substantially from those for the standard QCD axion. In this section, we illustrate the interesting signals and computational challenges that can arise.

\begin{figure}[tb]
    \centering
    \includegraphics[width=\linewidth]{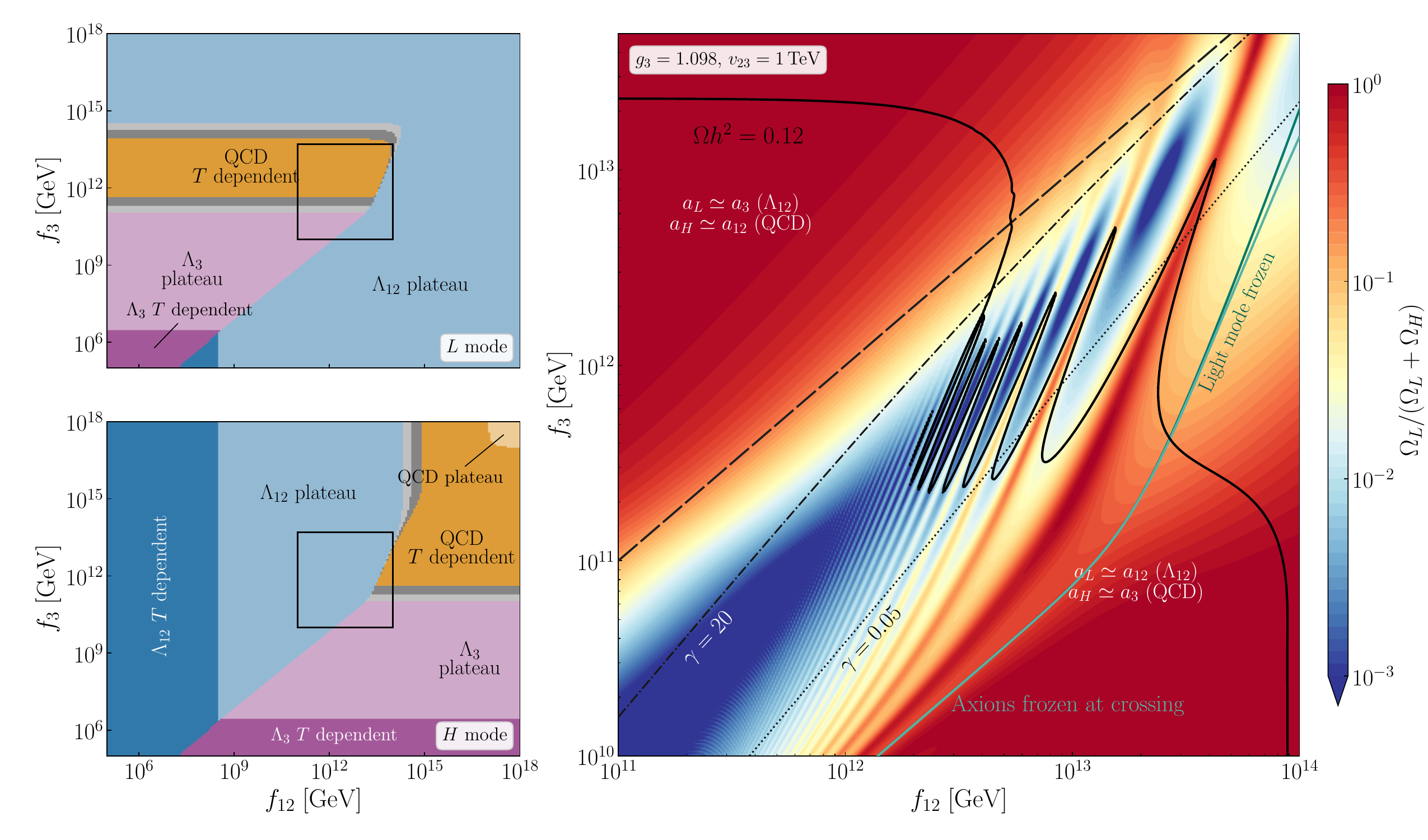}
    \caption{
Pre-inflationary DM production for $g_3=1.098$, $v_{23}=1\,\mathrm{TeV}$ and $\theta_{12,\mathrm{ini}}=\theta_{3,\mathrm{ini}}=1$. \textit{Left}: dominant potential at oscillation onset for the light (top) and heavy (bottom) modes. Lighter shades denote plateaus and grey denotes mixed regions. The black rectangles indicate the parameter region shown in the right panel. \textit{Right}: light-mode abundance fraction, with the observed DM abundance marked by the solid black contour. White labels indicate the zero-temperature composition. The dashed line bounds the crossing region, while dotted and dash-dotted lines mark sudden $\gamma=0.05$ and adiabatic $\gamma=20$ conversion regions. The light green line marks the region where both axions are frozen at the crossing time. Below this line, no population of axions is converted at crossing time.
}
    \label{fig:DM_regions_2axions_pre}
\end{figure}

One feature that we have already hinted at is that, even when an axion is approximately aligned with the QCD combination at zero temperature, its abundance need not have been set by the temperature-dependent QCD potential. This can shift the usual axion prediction for DM. In the two left panels of \cref{fig:DM_regions_2axions_pre}, we show the dominant contribution to the potential at the onset of oscillations, $m_X(T_{\mathrm{osc}})\simeq 3H(T_{\mathrm{osc}})$, for both the light and heavy axion modes, seeing how the leading contribution changes across the $f_{12}$--$f_3$ plane. These panels also illustrate the rich variety of possible histories that axions may undergo, with oscillations beginning either after the dominant potential has saturated or while it is still evolving with temperature, and with late-time masses set by different instanton contributions from those governing the onset of oscillations.

The right panel of \cref{fig:DM_regions_2axions_pre} shows the fraction of the total axion abundance carried by the light mode, obtained by computing the misalignment contributions in the pre-inflationary scenario. The field composition and the dominant contribution to each mode's mass at zero temperature are indicated by the white labels. Here we can already see that, for $f_3\gg f_{12}$, the QCD potential can determine the onset of oscillations of the light mode, even though its zero-temperature mass is set by $\Lambda_{12}$. Similarly, for $f_{12}\gg f_3$, the heavy mode, which becomes the QCD-like axion at zero temperature, can have its abundance set by the $\Lambda_3$ instanton potential after it has saturated. This modifies the usual relation between the axion parameters and the resulting DM abundance.

For this plot, we evolve the coupled equations in \cref{eq:dm:eom} from $\theta_{12,\mathrm{ini}}=\theta_{3,\mathrm{ini}}=1$ and vanishing initial velocities\footnote{Interestingly, axions with non-zero velocity and its implications for dark matter production have recently been studied in multi-axion systems in the context of kinetic misalignment and axiogenesis~\cite{Asadi:2026zbc}.}. Once the oscillations become harmonic and adiabatic, we use conservation of the yields to follow their evolution~\cite{DiLuzio:2020wdo}. Around level crossings, we follow the coupled evolution numerically or use the Landau--Zener approximation when applicable~\cite{Dunsky:2025sgz}, and keep the oscillation phases when they significantly affect the conversion. Although in some regimes the only method to obtain the correct abundances is numerical, in the limiting cases we can easily obtain an analytical estimate. For instance, in the regions of the parameter space with $f_{12}\gg f_3$ or $f_3\gg f_{12}$, we both have that the leading zero-temperature mass and leading mass at the onset of oscillations are well approximated by only one instanton source. In these scenarios the abundances for the light axions are:
\begin{equation}
\frac{\Omega_{\mathrm{tot}}h^2}{0.12}\simeq
\begin{cases}
\displaystyle\left(\frac{f_3}{1.3\times10^{13}\,\mathrm{GeV}}\right)^{7/6}\left(\frac{\Lambda_{12}}{11.5\,\mathrm{MeV}}\right)^2\theta_{3,\mathrm{ini}}^2,& f_3\gg f_{12},\\
\displaystyle\left(\frac{f_{12}}{9.5\times10^{13}\,\mathrm{GeV}}\right)^{3/2}\left(\frac{\Lambda_{12}}{11.5\,\mathrm{MeV}}\right)\theta_{12,\mathrm{ini}}^2,& f_{12}\gg f_3.
\end{cases}
\label{eq:dm:two_site_limits}
\end{equation}
 We can see that these estimates match correctly the numerical results obtained in \cref{fig:DM_regions_2axions_pre}. Note that for the lower right region of the plot \cref{fig:DM_regions_2axions_pre}, both modes are frozen at the crossing time, and hence no population of axions is converted at the crossing time.

\begin{figure}[tb]
    \centering
    \includegraphics[width=\linewidth]{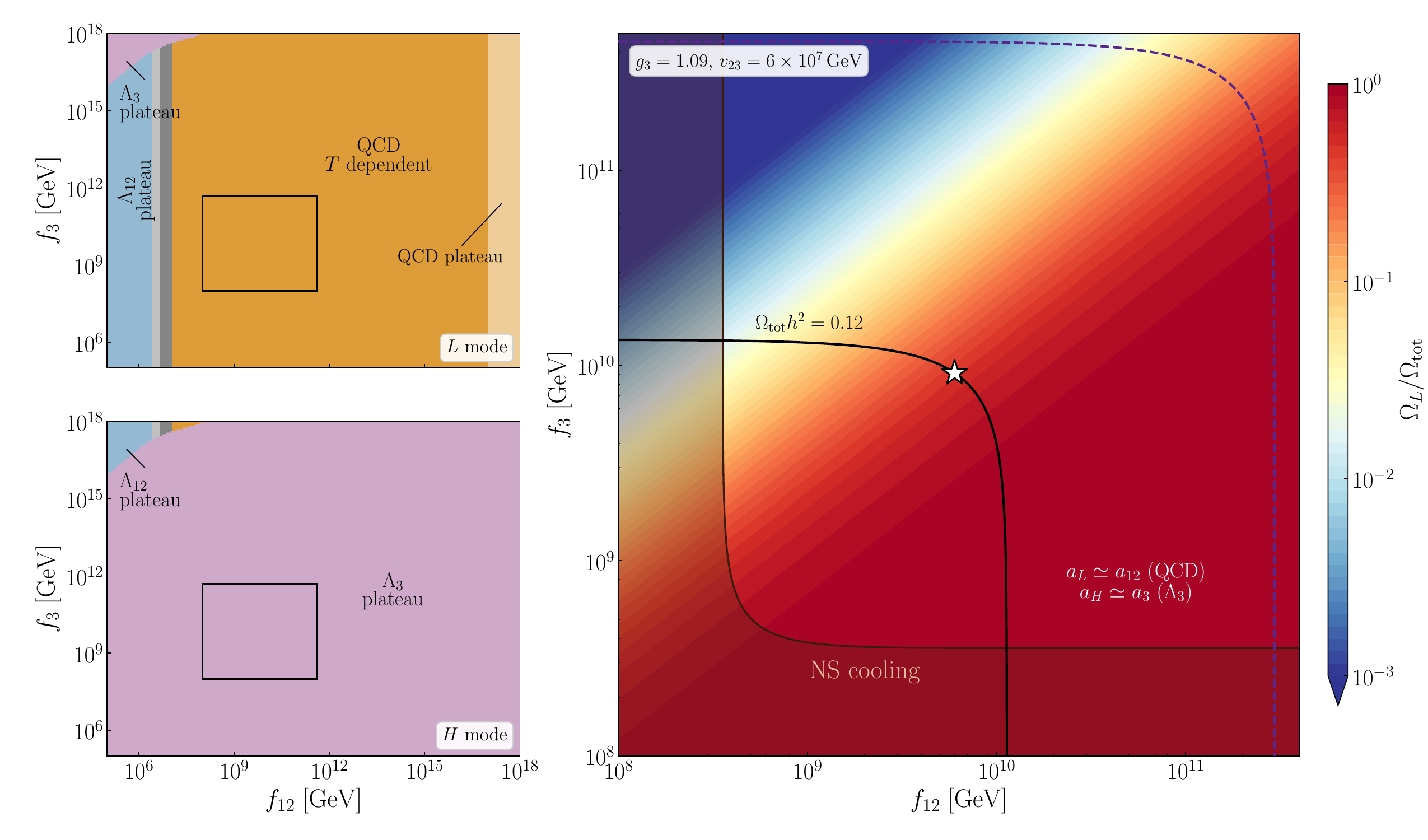}
    \caption{Post-inflationary DM production for $g_3=1.09$, $v_{23}=6\times10^7\,\mathrm{GeV}$ and initial angles $\theta_{12,\mathrm{ini}}=\theta_{3,\mathrm{ini}}=2.15$. \textit{Left}: dominant potential at oscillation onset for the light (top) and heavy (bottom) modes. Lighter shades denote plateaus and grey denotes mixed regions. \textit{Right}: light-mode abundance fraction including misalignment only (purple-dashed) and strings (solid black). White labels indicate the zero-temperature composition. Brown shading shows the neutron-star cooling exclusion under the gluon-only coupling assumption and the star marks the flavour motivated point for the UV models.}
    \label{fig:DM_regions_2axions_post}
\end{figure}

The previous benchmark was chosen to illustrate low-scale deconstruction. However, as discussed in \cref{sec:UV_completions}, minimal UV completions can predict relations between the axion decay constants and the deconstruction vevs. For these relations to be compatible with axion bounds, the deconstruction scale must lie well above the TeV scale. In \cref{fig:DM_regions_2axions_post}, we therefore show a benchmark that accommodates the flavour-motivated scale relation. For this case, we consider both PQ symmetries to be broken after inflation, and hence we account for axions emitted by cosmic strings. We approximate the post-inflationary misalignment average, including anharmonic effects, using the effective initial angles $\theta_{12,\mathrm{ini}}=\theta_{3,\mathrm{ini}}=2.15$~\cite{GrillidiCortona:2015jxo}. To estimate the string contribution, we treat each network separately, using the corresponding prescription depending on whether the potential is still thermally evolving or has already saturated. For the flavour-motivated point, these are the QCD-dominated and $\Lambda_3$-dominated contributions, respectively. The emitted populations are then projected onto the mass eigenstates and added to the misalignment contribution.

However, these computations still have important uncertainties. In particular, the prescriptions we use do not consistently describe the transition from a temperature-dependent potential to a plateau during the decay of the network and the subsequent non-linear evolution. We are also neglecting the interactions between the different string networks. Hence, these predictions should be taken as naive estimates of the DM region, especially when the evolution takes place between the two limiting regimes.

We note that, for this benchmark, DM is mainly accounted for by the QCD-like light axion in the $f_{12}\gg f_3$ regime, with only a tiny fraction carried by the heavy axion, while for $f_3\gg f_{12}$ the heavy axion gives the dominant contribution. However, in the post-inflationary scenario the initial misalignment angles cannot be freely chosen to suppress the abundance, and hence both modes are generally populated. In \cref{fig:DM_regions_2axions_post}, we see that moving to smaller decay constants eventually conflicts with the neutron-star (NS) cooling bound~\cite{Buschmann:2021juv} within the range considered. On the one hand, at sufficiently small decay constants, the axions may become heavy enough to decay before BBN, and hence cosmologically irrelevant, with the total amount of DM given by the light axion. On the other hand, if we focus on the scales above the NS bounds, both axions have a non-negligible DM abundance of at least $\sim 10^{-2}$, and hence both axions are observable in DM searches. 

\begin{figure}[tb]
    \centering
    \includegraphics[width=\linewidth]{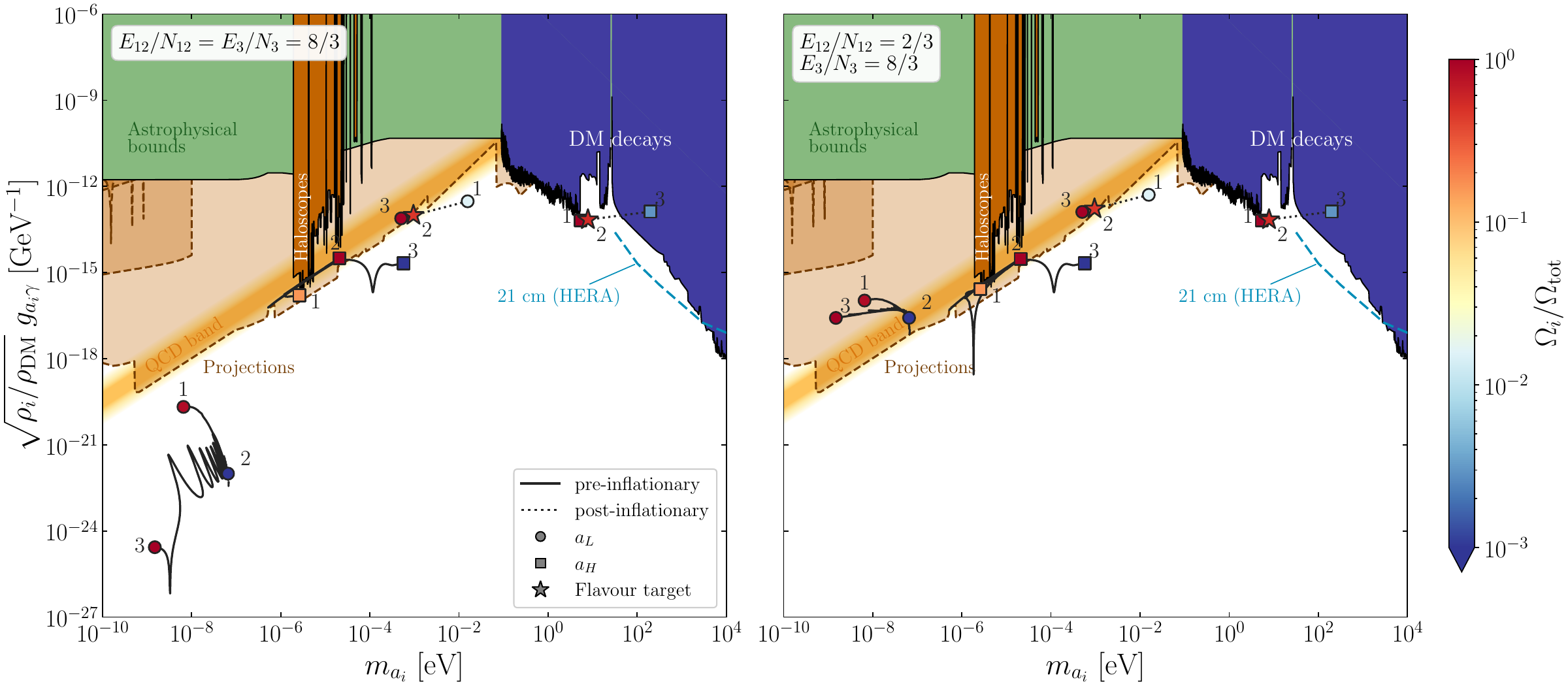}
    \caption{Photon coupling--mass parameter space of the two DM benchmarks. Solid (dotted) curves correspond to the pre- (post-) inflationary scenario, with the total axion abundance matching the observed DM abundance. Circles and squares denote the light and heavy states, respectively, coloured by their individual DM fractions. Matching numbers identify the same parameter point, with stars marking the flavour-motivated target. The two plots show two distinct anomaly choices.}
    \label{fig:dm_pheno_2axions}
\end{figure}

In fact, in \cref{fig:dm_pheno_2axions}, we show the two benchmarks presented in \cref{fig:DM_regions_2axions_pre,fig:DM_regions_2axions_post} in the mass--photon-coupling plane, selecting the points for which the total axion abundance reproduces the observed DM abundance. Solid and dotted lines correspond to the pre- and post-inflationary scenarios, respectively. We consider two choices of anomaly coefficients: one with a universal $E/N$ ratio and another with different ratios for the two PQ sectors. These assignments can be realised by coupling the PQ scalars to heavy quarks with the SM gauge quantum numbers of right-handed up- or down-type quarks. Note that in \cref{fig:dm_pheno_2axions} we rescale by the fraction of dark matter of each axion, such that, in this way, the bounds from haloscopes and decaying DM can be directly read from the plot.

For the pre-inflationary benchmark, one axion is QCD-like while the other is much lighter. When the anomaly ratios are universal, the light axion approximately aligns with the direction orthogonal to QCD, and its photon coupling is strongly suppressed, see Ref.~\cite{FernandezNavarro:2026cyu}, even when it accounts for almost all of the DM. The QCD-like axion instead follows the QCD band before accounting for its smaller DM fraction, which shifts its effective coupling downwards by $\sqrt{\Omega_H/\Omega_{\rm DM}}$. Nonetheless, it can remain relatively close to the band. In this benchmark, smaller decay constants allow the QCD-like state to avoid overproducing DM while increasing both its mass and photon coupling, moving it to the right and partly compensating for the suppression from its smaller abundance. Thus, a subdominant QCD-like axion need not be experimentally inaccessible. When the electromagnetic and QCD anomaly vectors are not aligned, the light axion is no longer photophobic. Its coupling can then enter the projected sensitivity of low-mass axion DM searches such as ABRACADABRA and DMRadio~\cite{Ouellet:2018beu,DMRadio:2022pkf}, allowing these experiments to probe regions that are otherwise difficult to test.

For the post-inflationary benchmark, the QCD-like axion lies close to the QCD band when it accounts for most of the DM. As the heavier axion takes up a larger share of the abundance, the QCD-like state can have a smaller decay constant and hence a larger mass. Its smaller local DM fraction also reduces the effective photon coupling probed by haloscopes, $\sqrt{\rho_{a_L}/\rho_{\rm DM}}\,|g_{a_L\gamma}|$. The two choices of anomaly coefficients give similar predictions for this branch, as expected from the structure of the mass matrix and the anomaly vectors, see Ref.~\cite{FernandezNavarro:2026cyu}. The flavour target lies close to the projected sensitivity of the electron quantum cyclotron search~\cite{Fan:2024mhm}, while BREAD~\cite{BREAD:2021tpx} could probe part of the branch around $m_{a_L}\simeq 2\, \mathrm{meV}$. Since part of the branch extends just beyond the projected reach, this benchmark motivates haloscope searches below the usual QCD band in effective photon coupling. The heavier axion offers a complementary target for DM decay searches in the $1$--$100\,\mathrm{eV}$ range, where future 21-cm observations could probe part of the predicted parameter space, see Refs.~\cite{Sun:2023acy,AxionLimits,Agius:2025nfz}.

The two benchmarks illustrate how the observed DM abundance can be shared between the two axions over a broader region of parameter space. Once the heavier state contributes appreciably to the abundance, the QCD-like axion can be heavier than in the standard post-inflationary scenario and still give a weaker haloscope signal because it makes up a smaller fraction of the local DM. The same cosmological history can therefore motivate both haloscope searches below the usual QCD band and searches for the decay of the heavier component.

\subsection{Dark Matter of \texorpdfstring{$SU(3)_{1}\times SU(3)_{2}\times SU(3)_{3}$}{}}
\label{sec:dec_3_DM}

We can now extend the previous discussion to the complete deconstruction of QCD. If the heaviest of the axions is relatively light, it does not need to be cosmologically irrelevant, that is, the observed abundance can be shared between all three mass eigenstates. To illustrate this possibility, we consider two benchmarks, one with a light axion, a QCD-like axion and a heavier state, and another in which all three states are displaced from the usual QCD relation. For simplicity, we assume that the three PQ symmetries are broken before inflation and never restored, with $\theta_{1,\mathrm{ini}}=\theta_{2,\mathrm{ini}}=\theta_{3,\mathrm{ini}}=1$ and vanishing initial velocities. For these benchmarks we will consider the decay constants as independent parameters and not impose the flavour-PQ scale relations.

\begin{figure}
    \centering
    \includegraphics[width=\linewidth]{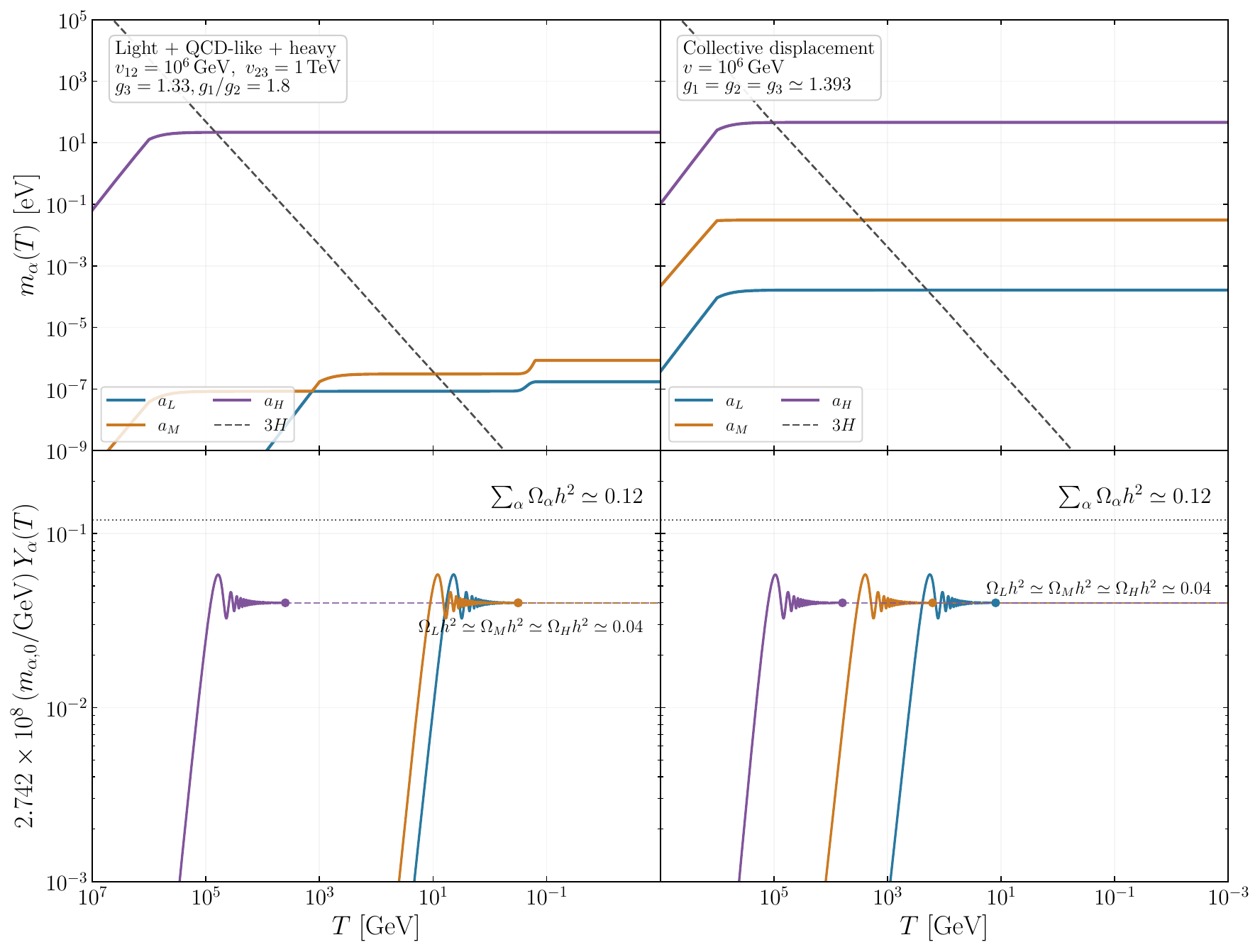}
    \caption{Cosmological evolution of the hierarchical (left) and collectively displaced (right) benchmarks, with $\theta_{i,\mathrm{ini}}=1$. \textit{Top:} thermal axion masses and $3H$. \textit{Bottom:} yields weighted by the final masses, giving $\Omega_\alpha h^2\simeq0.04$ per mode. Solid and dashed curves show numerical evolution and adiabatic continuation, respectively.}
    \label{fig:cosmo_history_3axion}
\end{figure}

 The cosmological histories of the two benchmarks are shown in \cref{fig:cosmo_history_3axion}. Their mass hierarchies and mixing determine which fields need to be evolved together. For instance, in the first benchmark, the heavy field is already oscillating with a small amplitude when the two lighter fields become dynamical. We therefore evolve it separately and retain the coupled nonlinear evolution of the remaining two fields. In the second benchmark, the site potentials dominate throughout production and the mixing is negligible, allowing the three fields to be evolved separately. We can also see in the two upper-left panels of \cref{fig:cosmo_history_3axion} that, in the first benchmark, the avoided crossing between the two lighter modes occurs around $T\sim10^3\,\mathrm{GeV}$, while their oscillations begin at $T\sim10\,\mathrm{GeV}$. Both modes are therefore still frozen at the crossing, and there is no oscillating population to which the Landau--Zener conversion prescription needs to be applied. In the second benchmark, the three axions evolve without crossings, and each begins oscillating after its corresponding potential has approximately reached its zero-temperature plateau.

For these benchmarks, we have chosen the DM abundance to be distributed democratically, as can be seen in the two lower panels of \cref{fig:cosmo_history_3axion}. However, it is possible to perturb these solutions to obtain different and unequal abundances by varying the decay constants while keeping the total relic abundance fixed. The relative contributions can therefore change, allowing one or two axions to account for most of the DM and leading to scenarios similar to those discussed in the previous section.

Since in both scenarios the onset of oscillation is given by the plateau regime of one of the QCD-group factors, the estimate of DM abundances can be obtained using the following formulae:
\begin{equation}
 \frac{\Omega_\alpha h^2}{0.04}\simeq
 \begin{cases}
 \displaystyle
 \left(\frac{\Lambda_1}{59\,\mathrm{GeV}}\right)
 \left(\frac{f_1}{1.6\times10^{11}\,\mathrm{GeV}}\right)^{3/2},
 &\alpha=H,\\
 \displaystyle
 \left(\frac{m_{L,0}}{1.7\times10^{-7}\,\mathrm{eV}}\right)
 \left(\frac{0.03\,\mathrm{GeV}}{\Lambda_2}\right)
 \left(\frac{f_2}{1.3\times10^{13}\,\mathrm{GeV}}\right)^{5/2},
 &\alpha=L,\\
 \displaystyle
 \left(\frac{m_{M,0}}{8.5\times10^{-7}\,\mathrm{eV}}\right)
 \left(\frac{0.05\,\mathrm{GeV}}{\Lambda_3}\right)
 \left(\frac{f_3}{8.3\times10^{12}\,\mathrm{GeV}}\right)^{5/2},
 &\alpha=M.
 \end{cases}
 \label{eq:three_dm_gen}
\end{equation}
Note that, for the light and intermediate states of the first benchmark, the masses at oscillation onset differ from their late-time values. As shown in \cref{fig:cosmo_history_3axion}, both masses grow as QCD becomes important, with the intermediate state becoming QCD-like while the light state remains mostly controlled by the small-instanton contributions. The final masses must therefore be kept explicit in the abundance estimate. In the collectively displaced benchmark, all three masses have approximately saturated by their respective oscillation onsets, giving $m_{\alpha(i),0}\simeq\Lambda_i^2/f_i$. The abundance then simplifies to 
\begin{equation}
 \frac{\Omega_{\alpha(i)}h^2}{0.04}\simeq
 \left(\frac{\Lambda_i}{\Lambda_i^{\rm ref}}\right)
 \left(\frac{f_i}{f_i^{\rm ref}}\right)^{3/2},
 \qquad
 \begin{aligned}
\bm\Lambda^{\rm ref}&=(0.7,\,5,\,77)\,\mathrm{GeV},\\
 \bm f^{\rm ref}&=(30,\,8,\,1.3)\times10^{11}\,\mathrm{GeV}.
 \end{aligned}
\end{equation}

\begin{figure}
    \centering
    \includegraphics[width=\linewidth]{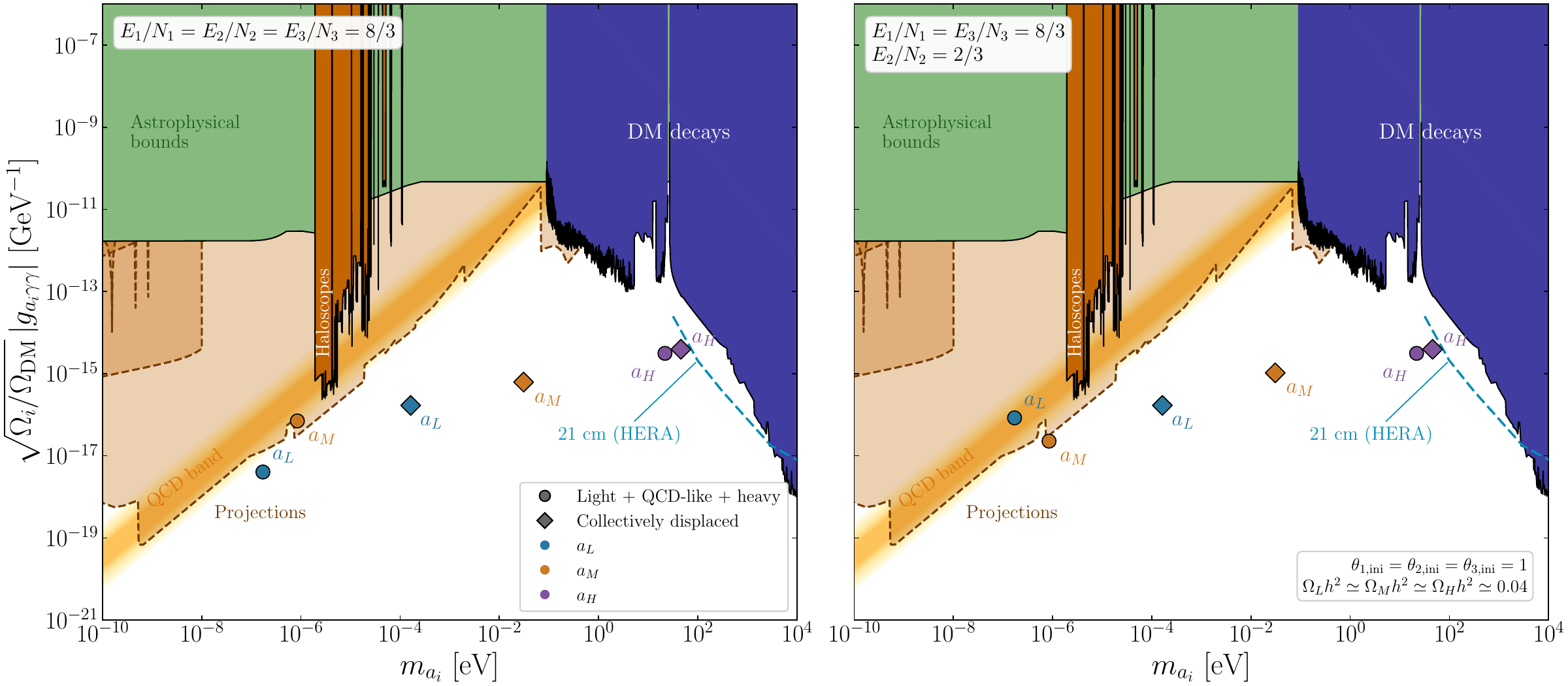}
    \caption{Photon couplings weighted by the DM fractions for the hierarchical (circles) and collectively displaced (diamonds) benchmarks. Blue, orange and purple denote the light, intermediate and heavy states, each contributing $\Omega_\alpha h^2\simeq0.04$. The panels show universal (left) and non-universal (right) anomaly coefficients, with bounds and projections as in the two-axion case.}
    \label{fig:3axion_dm_pheno}
\end{figure}

We can now examine the photon couplings of these three-component DM scenarios. In \cref{fig:3axion_dm_pheno}, we show both benchmarks in the mass--coupling plane, with  
each coupling weighted by the corresponding DM fraction. As in the two-axion case, we consider universal and non-universal anomaly coefficient assignments.

For the hierarchical benchmark, the intermediate state remains close to the QCD band in the universal case, while the lighter state has a suppressed photon coupling, similar to what we found in the previous section. Changing the anomaly of the second site increases the light-state coupling and reduces that of the intermediate state, without modifying their masses or abundances. Analogously to the previous case, the heavy-state prediction changes very little between the two panels, since this state is approximately aligned with the first site, and the anomalous coupling is unchanged.

For the collectively displaced benchmark, the scenario is more interesting since all three states lie away from the QCD band. In particular, the intermediate and heavy states can be much heavier than a standard QCD axion with similar photon couplings, while still contributing appreciably to DM. The heavy states of both benchmarks lie in the $\mathcal{O}(10)\,$eV range and approach the projected sensitivity of $21\,$cm observations with HERA~\cite{Sun:2023acy}, although both selected points remain below the forecast shown. These examples therefore motivate searches for decaying DM alongside the haloscope searches relevant to the lighter states.

The full deconstruction of QCD therefore broadens the possibilities discussed in the previous section, allowing a QCD-like DM component to coexist with both lighter and heavier states, or allowing all three components to be displaced from the usual QCD relation. Adding a heavy state approximately decoupled from the two lighter ones need not substantially change the two-axion picture, while all three states can share comparable fractions of the observed DM abundance. The collectively displaced benchmark shows that this is also possible when none of the states follows the usual QCD relation.

These examples motivate searches beyond the standard QCD band. In particular, the region to its right can accommodate several axions with comparable DM abundances, both in scenarios containing a QCD-like state and in those with a large collective displacement. Extending haloscope searches into this region, together with searches for decaying axion DM at masses of $1$--$100\,\mathrm{eV}$, would therefore probe complementary components of these models. Such searches would remain well motivated even if no axion were found within the QCD band.

\section{Conclusions} \label{sec:conclusion}

A single QCD axion is typically not protected from new instantons emerging from embeddings or extensions of QCD, even when protected from the usual gravitational quality problem. Flavour deconstruction provides a well-motivated framework where such new instanton sources are generically present: in order to address the flavour structure of the SM, the SM itself emerges as the diagonal subgroup of a larger gauge symmetry with one separate factor for each fermion family.

In this paper, we have studied the consequences of an axion solution to the strong CP problem in a theory where QCD is deconstructed in flavour. Both the partial $SU(3)_{12}\times SU(3)_3$  and complete $SU(3)_1 \times SU(3)_2 \times SU(3)_3$ deconstructions bring new instanton contributions that typically destabilise a single axion solution to strong CP, since an axion coupled to the diagonal QCD necessarily couples to at least one of the UV groups, and is unable to relax simultaneously the QCD phase and extra generic phases from the UV factors. Nevertheless, because the gauge symmetry contains a finite set of at most three strong groups, the strong CP problem can be reliably solved with at most three axions, one associated with each UV sector. This naturally leads to a multi-axion system containing two or three \textit{QCD axions}, which together solve the strong CP problem.

The phenomenology of this extended QCD axion sector is strongly controlled by the gauge couplings of the UV groups, constrained by their matching conditions to the QCD coupling, and by the scales of spontaneous deconstruction breaking. We find a rich spectrum of phenomenological possibilities already in the partial deconstruction: a QCD-like state is accompanied by a lighter or heavier partner. The phenomenology of the lighter partner is a direct test of the anomaly sector: universal anomaly coefficients lead to a photophobic state that can hide further below the QCD band, while non-universal coefficients lead to a photophilic state accessible to projected experiments that test the left side of the QCD band. At low deconstruction scales, the photophobic state can become further invisible, but the accompanying massive coloron provides complementary targets for direct resonance searches at the LHC and FCC-hh. The heaviest deconstruction scale leads instead to a heavier axion partner, potentially within the reach of direct ALP searches at SHiP.

The complete deconstruction of QCD opens further possibilities: 1) For asymmetric gauge couplings, an additional heavy axion typically accompanies an effective two-axion subsystem containing a QCD-like state and a lighter or heavier partner. With sufficiently hierarchical decay constants, the spectrum can also contain a QCD-like state and two lighter photophobic or photophilic partners. 2) For gauge couplings of similar size, the three UV instanton scales overcome QCD, leading to three axions far to the right of the QCD band and no QCD-like state. We have introduced \mbox{\textit{collective displacement}} as a quantitative measurement of how far the combined system can be separated from the QCD band, as a first application of the generalised sum rule framework of Ref. \cite{FernandezNavarro:2026cyu}. We also find that collectively displaced systems can alleviate sensitivity to the gravitational PQ breaking that otherwise affects the QCD-like state, while increasing sensitivity to PQ-preserving sources of CP violation. Assuming the latter sources are present under different UV assumptions, we have translated quality constraints over collective displacement: this disfavours any collective displacement in the partial deconstruction, while very sizeable displacement remains accessible to the complete deconstruction. In this direction, the UV completions discussed in \cref{sec:UV_completions} introduce PQ-preserving CP violation through radiative corrections, which can destabilise the strong-CP solution in the collectively displaced regime. Their impact is suppressed when a state is sufficiently close to the QCD band. Possible remedies are presented in \cref{app:yukawa_texture_quality}.

Given that flavour deconstruction typically requires vector-like quarks to complete the effective operators generating CKM mixing, we have realised the tantalising possibility that these same quarks also provide the UV group anomalies for the PQ symmetries. This correlates the decay constants of the axions with the scales of flavour deconstruction, leading to a \textit{flavour-PQ connection} that constrains the parameter space and provides an intriguing connection between the origin of flavour and strong CP.

Finally, we have explored the cosmological history of the model and found the possibility that several axions may constitute relevant fractions of the observed dark matter. The instanton contribution controlling the onset of axion oscillations need not be the one determining its present-day mass, modifying the standard predictions for the relic abundance. This provides a rich, computable framework where multi-axion dark matter can be realised, and an excellent UV laboratory for exploring distinct pre- and post-inflationary histories of several PQ symmetries, their associated domain walls and cosmic-string contributions, along with the implications of light, heavy, and collectively displaced axions for dark-matter-based searches. 

The broader implication of our results is that the conventional QCD axion band represents only a fraction of the possible experimental signatures of axion solutions to strong CP. In the flavour deconstruction of QCD, the same gauge structure that generates small quark mixing naturally requires multiple axions, while the calculable UV instanton dynamics determine their distinctive mass-coupling relations. The discovery of axions beyond the QCD band, or of several axions with different masses, couplings and dark-matter abundances, could therefore provide evidence not only for a solution to the strong CP problem, but also for the underlying gauge structure responsible for quark flavour. Axion experiments may thus offer a new window into the flavour structure and ultraviolet completion of the Standard Model.

\acknowledgments
We thank Alessandro Valenti for useful discussions. We thank Mario Reig for his help in comparing our calculation of the instanton scales with that of Ref.~\cite{Fuentes-Martin:2019bue}. The authors acknowledge academic access to ChatGPT and Claude. These tools were used to assist with cross-checking calculations, code development and improvement and manuscript review.

M.F.N. is supported by the Swiss National Science Foundation, project No. 2000-1-240011. The work of M.F.Z. is supported by the Spanish MIU through the National Program FPU (grant number FPU22/03625) and by the Spanish Research Agency (Agencia Estatal de Investigaci\'on) through the grant IFT Centro de Excelencia Severo Ochoa No CEX2025-001574-S -- within the research line Particle Physics in the Standard Model and Beyond (BSM) --, grants PID2025-171019NB-C21 and PID2025-172338NB-I00, funded by MICIU/AEI/10.13039/501100011033 and by ERDF, EU (only the last). M.P. was supported by the Swiss National Science Foundation (SNSF) through grant TMSGI2-225951 until October 2026, and is currently supported by an SNSF postdoctoral Mobility fellowship (239322).

\appendix
\crefalias{section}{appendix}
\crefalias{subsection}{appendix}
\section{The need for multiple axions}
\label{app:single_axion}
\subsection*{Partial deconstruction}

Here we discuss why two axions are generally needed to solve strong CP in the partial deconstruction, while three are needed in the complete deconstruction. To show this, we start first with a single QCD axion and write the potential of the partial deconstruction,
\begin{equation}
V=-\Lambda_{\text{QCD}}^{4}\cos\!\left((N_{12}+N_3)\frac{a}{f_{a}}+\bar{\theta}\right)-\Lambda_{12}^{4}\cos\!\left(N_{12}\frac{a}{f_{a}}+\bar{\theta}_{12}\right)-\Lambda_{3}^{4}\cos\!\left(N_{3}\frac{a}{f_{a}}+\bar{\theta}_3\right),\label{eq:potential_2_axion_app}
\end{equation}
where $N_{12,3}$ are the anomaly coefficients of the single axion under each UV group, with $N_{12}+N_{3}$ the QCD anomaly coefficient, and $\bar{\theta}=\bar{\theta}_{12}+\bar{\theta}_3$ from the matching condition imposed by the gauge structure. Note that for a consistent embedding with QCD as diagonal subgroup, one can have $N_{12}=0$ or $N_{3}=0$ but not both zero simultaneously, and in general they both could be non-zero. In other words, the axion PQ symmetry must be anomalous under at least one of the UV groups to be anomalous under QCD.

Now we perform the field redefinition $a\rightarrow a-f_a \bar{\theta}/(N_{12}+N_3)$ to remove $\bar{\theta}$. The resulting potential is
\begin{equation}
V(a)=-\Lambda_{{\rm QCD}}^{4}\cos\left((N_{12}+N_3)\frac{a}{f_{a}}\right)-\Lambda_{12}^{4}\cos\left(N_{12}\frac{a}{f_{a}}+\bar{\theta}_{\perp}\right)-\Lambda_{3}^{4}\cos\left(N_{3}\frac{a}{f_{a}}-\bar{\theta}_{\perp}\right)\,,
\end{equation}
where 
\begin{equation}
    \bar{\theta}_{\perp}=\frac{N_{3}\bar{\theta}_{12}-N_{12}\bar{\theta}_3}{N_{12}+N_3}
\end{equation}
is the UV CP-phase that remains after shifting $\bar{\theta}$ and is generic assuming both $\bar{\theta}_{12}$ and $\bar{\theta}_3$ are generic. Neutron EDM bounds then require that the residual QCD angle $\bar{\theta}_{\mathrm{ind}}$ induced by the presence of $\bar{\theta}_{\perp}$ in the potential is very small. Minimising the potential around small $\bar{\theta}_{\mathrm{ind}}$ then imposes a bound on $\bar{\theta}_{\perp}$ from the neutron EDM,
\begin{equation}
|\sin\bar\theta_\perp|
\leq 10^{-10}
\frac{
(N_{12}+N_3)^2\Lambda_{\rm QCD}^4
+N_{12}^2\Lambda_{12}^4
+N_3^2\Lambda_3^4
}{
(N_{12}+N_3)
\left|N_{12}\Lambda_{12}^4-N_3\Lambda_3^4\right|
}.
\end{equation}
The bound above is a necessary condition for a vacuum close to the QCD-conserving configuration $a=0$. Other QCD-conserving minima correspond to discrete shifts of $\bar\theta_\perp$, which do not alter the generic constraint on the UV CP phase.

We first consider the regime where both small-instanton contributions are smaller than QCD, $\Lambda_{12},\Lambda_3\ll\Lambda_{\rm QCD}$. In this limit, the bound simplifies to
\begin{equation}
    |\sin\bar\theta_\perp|
\lesssim 10^{-10}
\frac{(N_{12}+N_3)\Lambda_{\rm QCD}^4}
{|N_{12}\Lambda_{12}^4-N_3\Lambda_3^4|}.
\end{equation}
As shown in Fig. \ref{fig:2-axion-lambda-g3}, for $v_{23}=1\,\mathrm{TeV}$ the two instanton scales can become simultaneously small, but their values near the intersection remain at the MeV scale. For illustration, taking $|N_{12}\Lambda_{12}^4-N_3\Lambda_3^4|\sim(10^{-3}\,\mathrm{GeV})^4$, we obtain $|\sin\bar\theta_\perp|\lesssim 3\times10^{-3}(N_{12}+N_3)$. Larger instanton scales strengthen this constraint, while a cancellation between the two contributions can weaken it. Therefore, even in the QCD-dominated regime, generic UV CP phases do not generally satisfy the neutron EDM bound.

The constraint becomes stronger when one of the UV instanton contributions dominates. For example, taking $\Lambda_3\gg\Lambda_{\rm QCD},\Lambda_{12}$ and $N_3\neq0$, Eq. (A.4) gives
\begin{equation}
|\sin\bar\theta_\perp|
\lesssim 10^{-10}
\frac{|N_3|}{N_{12}+N_3}.
\end{equation}
The opposite limit, $\Lambda_{12}\gg\Lambda_{\rm QCD},\Lambda_3$, gives the corresponding result with $N_{12}$ replacing $N_3$. Therefore, for generic anomaly coefficients, the remaining UV CP phase must be suppressed at essentially the same level as the original QCD angle.

An exception arises in this regime if the axion is anomalous only under the UV group with the smaller instanton contribution. For instance, if $\Lambda_3\gg\Lambda_{\rm QCD}$ but $N_3=0$, the $\Lambda_3$ contribution is independent of the axion, and only $\Lambda_{12}$ can displace the QCD minimum. In this case, the neutron EDM constraint imposes
\begin{equation}
|\sin\bar\theta_\perp|
\lesssim 10^{-10} \frac{\Lambda_{\rm QCD}^4}{\Lambda^4_{12}}\,
\Rightarrow \,
\Lambda_{12}\lesssim 2.4\times10^{-4}\,\mathrm{GeV}\,,
\end{equation}
where in this case $\bar\theta_\perp=-\bar\theta_3$, and we have assumed this angle to be $\mathcal{O}(1)$. Similarly, for $N_{12}=0$ the condition becomes $\Lambda_3\lesssim2.4\times10^{-4}\,\mathrm{GeV}$. These possibilities restrict the gauge couplings through the instanton scales calculated in Section \ref{sec:dec2_instantons}. In particular, for $v_{23}=1\,\mathrm{TeV}$, Fig.~\ref{fig:2-axion-lambda-g3} approximately requires $g_3(M_{C_{23}})\gtrsim1.3$ when $N_3=0$, or $g_3(M_{C_{23}})\lesssim1.0$ when $N_{12}=0$. Nevertheless, the CP angle of the UV group without an axion anomaly remains unrelaxed, so satisfying the induced QCD-angle constraint does not automatically eliminate other CP-violating effects associated with the orthogonal broken direction.

A different possibility is a cancellation between the UV instanton contributions,
\begin{equation}
N_{12}\Lambda_{12}^4=N_3\Lambda_3^4.
\end{equation}
For positive anomaly coefficients, this cancellation is sufficient to guarantee a QCD-conserving global minimum for arbitrary $\bar\theta_\perp$, even when $N_{12}\neq N_3$. The symmetric case $N_{12}=N_3=1$ and $\Lambda_{12}=\Lambda_3$ is the simplest example. However, this requires a specific relation between the anomaly coefficients and the instanton susceptibilities which is certainly not generic in flavour deconstruction.

We therefore find that a single axion generically fails to relax the strong CP angle in the partial deconstruction of QCD. Avoiding this conclusion requires sufficiently suppressed instanton contributions, special anomaly assignments, restrictions on the UV phases or cancellations between the UV contributions. Introducing two axions instead allows both UV CP phases to relax independently, as described in Section \ref{sec:dec_2}, without having to impose these restrictions.

\subsection*{Complete deconstruction}

We now consider the complete deconstruction of QCD, where three independent CP phases are present. Again, assuming a single axion with anomaly coefficients $N_i$ under each UV group, we can again shift the axion to remove $\bar\theta=\bar\theta_1+\bar\theta_2+\bar\theta_3$ from the QCD potential. The two remaining independent UV CP phases can be written as
\begin{equation}
\bar\theta_{\perp i} =\bar\theta_i-\frac{N_i}{N_1+N_2+N_3} (\bar\theta_1+\bar\theta_2+\bar\theta_3), \qquad i=1,2\,.
\end{equation}
The phase in the third family cosine can be written as a function of $\bar\theta_{\perp 1,2}$, resulting in the potential
\begin{equation}
\begin{aligned}
V(a)={}&-\Lambda_{\rm QCD}^4 \cos\left((N_1+N_2+N_3)\frac{a}{f_a}\right)-\sum_{i=1}^{2}\Lambda_i^4 \cos\left(N_i\frac{a}{f_a}+\bar\theta_{\perp i}\right)\\
&-\Lambda_3^4 \cos\left(N_3\frac{a}{f_a} -\bar\theta_{\perp1}-\bar\theta_{\perp2}\right).
\end{aligned}
\end{equation}
For hierarchical breaking, we neglect the intermediate instanton contribution $\Lambda_{12}^4$, which is generally smaller than those of the first two UV groups, as discussed in Section~\ref{sec:dec3_strongCP}. As in the partial deconstruction, a QCD-conserving minimum at $a=0$ requires the UV instanton contributions to cancel,
\begin{equation}
N_1\Lambda_1^4\sin\bar\theta_{\perp1} +N_2\Lambda_2^4\sin\bar\theta_{\perp2}-N_3\Lambda_3^4 \sin(\bar\theta_{\perp1}+\bar\theta_{\perp2})=0\,.
\end{equation}
However, unlike the case of partial deconstruction, equal anomaly coefficients and instanton scales do not generally lead to such a cancellation. Indeed, for $N_1=N_2=N_3=1$ and $\Lambda_1=\Lambda_2=\Lambda_3$, the condition becomes
\begin{equation}
\begin{aligned}
&\sin\bar\theta_{\perp1} +\sin\bar\theta_{\perp2} -\sin(\bar\theta_{\perp1}+\bar\theta_{\perp2}) = 4\sin\left(\frac{\bar\theta_{\perp1}}{2}\right) \sin\left(\frac{\bar\theta_{\perp2}}{2}\right) \sin\left(\frac{\bar\theta_{\perp1} +\bar\theta_{\perp2}}{2}\right)\,,
\end{aligned}
\end{equation}
which does not vanish for generic UV phases. Therefore, the symmetric three-site limit does not reproduce the cancellation of the symmetric partial deconstruction. In the regime $\Lambda_i\gg\Lambda_{\rm QCD}$, requiring the induced QCD angle to satisfy the neutron EDM bound imposes
\begin{equation}
4\left| \sin\left(\frac{\bar\theta_{\perp1}}{2}\right) \sin\left(\frac{\bar\theta_{\perp2}}{2}\right)\sin\left(\frac{\bar\theta_{\perp1}+\bar\theta_{\perp2}}{2}\right)\right|\lesssim 10^{-10}\,.
\end{equation}
Therefore, even in the symmetric limit, a single axion generically reintroduces the strong CP problem, requiring a tuning of the independent UV CP phases at the neutron EDM level. This is particularly relevant for the regimes of \cref{fig:three_axion_lambdas} where all three UV instanton scales are larger than QCD. Unlike the partial deconstruction, no choice of non-vanishing anomaly coefficients can generically cancel the contributions from three large UV instantons for arbitrary independent UV CP phases: the axion necessarily  couples to at least one UV group, and all their instanton scales exceed $\LambdaQCD$. For example, taking $N_1=N_2=0$ and $N_3\neq0$, the neutron EDM bound gives
\begin{equation}
|\sin(\bar\theta_{\perp1}+\bar\theta_{\perp2})|\leq 10^{-10}\left(1+\frac{\Lambda_{\rm QCD}^4}{\Lambda_3^4}\right)\,.
\end{equation}
The other two anomaly assignments give analogous bounds on $\bar\theta_{\perp1}$ or $\bar\theta_{\perp2}$, respectively. Therefore, when all three UV instanton scales are larger than QCD, a single axion generically reintroduces the strong CP problem regardless of which UV group carries its anomaly, requiring an independent UV CP phase combination to be tuned at the $10^{-10}$ level. This is particularly relevant for the high-scale one-step breaking regime of Fig.~\ref{fig:three_axion_lambdas}. A single axion can instead survive for generic UV phases if it couples only to a sufficiently small UV instanton contribution, as in the partial deconstruction.

However, unlike the partial deconstruction, the benchmarks of Fig.~\ref{fig:three_axion_lambdas} do not exhibit a region where all three UV contributions are simultaneously much smaller than QCD.
For example, the asymmetric hierarchical benchmark of Fig.~\ref{fig:three_axion_lambdas} allows $\Lambda_2$ to become very small while $\Lambda_1$ and $\Lambda_3$ remain large. A single axion with $N_1=N_3=0$ and $N_2\neq0$
can then satisfy the induced QCD-angle constraint provided $\Lambda_2^4\lesssim 10^{-10}\Lambda_{\rm QCD}^4$. Alternatively, cancellations between the different UV contributions can protect the QCD minimum for special choices of parameters and UV phases. Unlike the $SU(3)^2$ case, however, no weighted equality between the three UV contributions cancels the two independent UV phases. And as before, the CP phases of UV groups without an axion anomaly remain unrelaxed and can introduce CP violation through the coloron sector.

With two axions, one independent UV CP phase generically remains, so similar restrictions arise. An exceptional solution is possible when one axion couples equally to $SU(3)_1$ and $SU(3)_2$, the second axion relaxes the $SU(3)_3$ phase, and $\Lambda_1=\Lambda_2$. The first two UV contributions then exhibit the symmetric cancellation discussed in the previous subsection, while the QCD potential is also minimised.
Again this is certainly not a generic configuration in flavour deconstruction. Introducing three axions instead allows all UV CP phases to relax independently, as in Section~\ref{sec:dec3_strongCP}, without requiring suppressed instanton contributions or special cancellations\footnote{Alternatively, Ref.~\cite{Agrawal:2017evu} considered dealing with the UV groups $\bar{\theta}_i$ through massless quarks mechanisms, by forbidding the diagonal Yukawa couplings with chiral symmetries and generating them through the small instantons. Ref.~\cite{Agrawal:2017evu} already acknowledges having problems to achieve the correct Yukawas while being compatible with the gauge matching conditions. Even if one ignores this, our instanton calculation suggests that generating $y_u$ and $y_s$ would require $g_{1,2}>\sqrt{4\pi}$, outside the perturbative regime. Instead, our multi-axion solution avoids these problems.}.

\section{Small-instantons}
\label{app:small_instantons}
When QCD emerges as a subgroup of a product of UV gauge symmetries, small instantons of the individual UV gauge groups can generate additional contributions to the axion potential~\cite{Agrawal:2017ksf}. In particular, because the QCD coupling satisfies a matching condition (e.g. \cref{eq:Matching}), the gauge couplings of the UV groups can be larger than the QCD coupling, thereby exponentially enhancing their instanton amplitudes and making the axion potential intrinsically sensitive to the UV embedding of QCD~\cite{Agrawal:2017ksf,Csaki:2019vte}.

A full one-instanton calculation for such embeddings, including the constrained-instanton action and an explicit treatment of the fermionic zero modes, was performed in Ref.~\cite{Csaki:2019vte}, building on the constrained-instanton formalism of Ref.~\cite{Affleck:1980mp}. Earlier studies of small-instanton contributions to the axion potential can be found in Refs.~\cite{Holdom:1982ex,FlynnRandall:1987}, as well as in more recent work \cite{Sesma:2024tcd,Aoki:2026zif}. In flavour-deconstructed QCD, this mechanism is particularly interesting because different quark generations are charged under different UV groups, implying that the instanton potential is sensitive not only to the UV gauge structure, but also to the flavour embedding~\cite{Agrawal:2017evu}. Ref.~\cite{Fuentes-Martin:2019bue} studies precisely this mechanism in the context of 4321 models.

This appendix describes the calculation of the small-instanton contributions at zero temperature to the axion potential, which provide the inputs for the axion spectrum discussed in the main text. We consider the RG-improved semiclassical susceptibility and explain how the symmetry-breaking background and fermion zero modes enter the calculation in \cref{app:susceptibility}. In \cref{app:BM_instantons}, we compare representative classes of UV completions. The temperature dependence is treated in \cref{app:thermal_pot}.

\subsection{Instanton susceptibility}
\label{app:susceptibility}
The instanton contribution of a broken $SU(N)$ to a pseudo-Nambu-Goldstone Boson, with an Adler-Bell-Jackiw anomaly under this group, can be captured by the potential
\begin{equation}
V(a)=-\Lambda^4
\cos\left(\frac{a}{f_a}+\bar\theta\right)\,,
\label{eq:instanton_scale_definition}
\end{equation}
where the anomaly coefficient is absorbed in the decay constant $f_a$. This contribution can be evaluated in the dilute instanton-gas approximation (DIGA)~\cite{Callan:1977gz}, using the one-instanton measure of Refs.~\cite{tHooft:1976fv,Bernard:1979qt}. The scale is given by
\begin{align}
\Lambda^4={}&
2\,C_N
\left(\frac{2\pi}{\alpha(M)}\right)^{2N}
e^{-2\pi/\alpha(M)}
M^{b_0}
\left(\prod_{r=1}^{n_m}m_r\right)
{\cal Y}_{F}
\nonumber\\
&\times
\int_0^\infty d\rho\,
\rho^{\,b_0+n_m-5}\,
e^{-4\pi^2 V^2\rho^2}
\left[
1-\frac{b_0\alpha(M)}{2\pi}\log(\rho M)
\right]^{2N-b'/b_0}\,,
\label{eq:chi_instanton_master}
\end{align}
where as usual we define the coupling $\alpha(M)=g^2(M)/(4\pi)$, at the matching scale $M$. The first factors are the standard one-instanton density: $e^{-2\pi/\alpha}$ is the semiclassical weight of the classical action $S_0=8\pi^2/g^2=2\pi/\alpha$; each of the $4N$ zero modes of the gauge bosons contributes a factor $\sqrt{S_0}$, giving $(2\pi/\alpha)^{2N}$; $(\rho M)^{b_0}$ is the one-loop running of the coupling from $M$ to the instanton scale $1/\rho$; and $C_N$ collects the remaining constants (factorial normalisation and finite determinants of Ref.~\cite{Csaki:2019vte}, in the $\overline{\rm MS}$ scheme). The factor of $2$ adds the anti-instanton contribution.

To these contributions we include the symmetry-breaking background, which enters through the constrained-instanton action $S_{\rm br}=4\pi^2V^2\rho^2$, where $V^2=\sum_i v_i^2$ defines the effective symmetry-breaking scale in terms of the contributing vevs $v_i$.
The one-loop coefficient is,
\begin{equation}
 b_0=\frac{11}{3}N-\frac{1}{3}n_{\rm W}
     -\frac{1}{6}n_s^F-\frac{N}{6}n_s^A ,
 \label{eq:b0_instanton}
\end{equation}
where $n_{\rm W}$ counts Weyl fundamentals and antifundamentals (including multiplicities under other groups), $n_s^F$ complex fundamentals and $n_s^A$ real adjoints. We define $b'=b_1/2$, with $b_1$ the standard two-loop gauge beta-function coefficient for the same field content, so that the last factor in \cref{eq:chi_instanton_master} coincides with the RG improvement of Ref.~\cite{Fuentes-Martin:2019bue}. The $n_m$ fermions with vector-like masses are saturated by the explicit factors $m_r\rho$, whereas, for chiral fermions, we use instead the full Higgs-loop result of Ref.~\cite{Csaki:2019vte}. For $F$ Dirac flavours coupled in up/down pairs to the same SM Higgs doublet, closing the fermionic zero modes through Yukawa\footnote{For our numerical predictions, we take the SM $\overline{\mathrm{MS}}$ Yukawa couplings defined at
$1\,\mathrm{TeV}$ from Ref.~\cite{Antusch:2025RunningYukawas}. We evolve them to each instanton matching scale using one-loop diagonal Yukawa RG equations, with SM running below the deconstruction threshold and the appropriate site-dependent colour couplings between hierarchical thresholds.} interactions gives
\begin{equation}
 {\cal Y}_{F}
 =
 \frac{(F/2+1)!}{(12\pi^2)^{F/2}}
 \prod_{f=1}^{F}|y_f|\,,
 \label{eq:yukawa_closure}
\end{equation}
where the factorial accounts for the allowed contractions of all components of the Higgs doublet.
Crucially, \cref{eq:yukawa_closure} is dimensionless and does not introduce additional powers of $\rho$, contrary to the treatment adopted in Ref.~\cite{Fuentes-Martin:2019bue}, where chiral zero modes were replaced by mass insertions $m_f\rho$. Our calculation therefore combines the full constrained one-instanton and fermion treatment of Ref.~\cite{Csaki:2019vte} with the additional two-loop RG factor of Ref.~\cite{Fuentes-Martin:2019bue}. The numerical impact of the latter depends mostly on the explicit benchmark: for moderate couplings $g\approx 1$, it typically changes $\Lambda$ by $\mathcal O(10\%-40\%)$, whereas for larger $g$, it can instead change the scale by a factor of a few.

\subsection{UV Benchmarks}
\label{app:BM_instantons}
\subsubsection*{Computational prescriptions}

\begin{figure}[t]
    \centering
\includegraphics[width=0.98\linewidth]
    {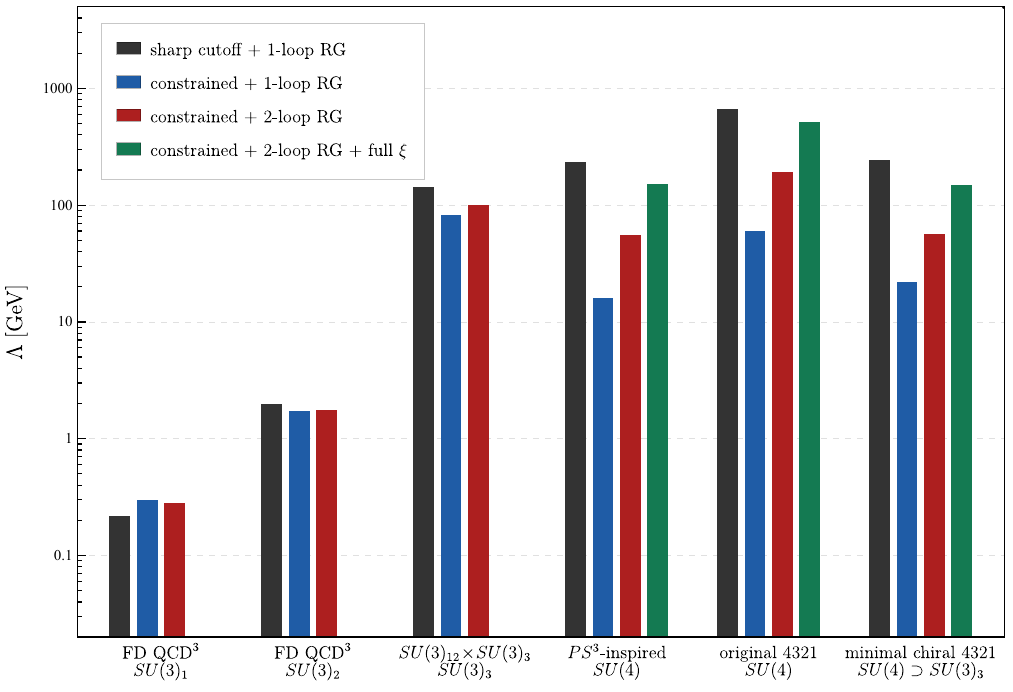}
\caption{
Instanton scales $\Lambda$ for the benchmarks listed in
\cref{tab:final_instanton_benchmarks}. FD denotes flavour-deconstructed QCD, in which different quark families are charged under different $SU(3)$ factors. Black bars show the one-loop result with a sharp cutoff $\rho<M^{-1}$, while blue bars include the suppression due to symmetry breaking through the constrained-instanton action. Red bars additionally include the two-loop RG improvement of Ref.~\cite{Fuentes-Martin:2019bue}. Specifically for the $SU(4)$ benchmarks, green bars preserve the full dependence of the scalar action on the instanton orientation and include the average over orientations.}
    \label{fig:instanton_UV_comparison}
\end{figure}

\begin{table*}[t]
\centering
\footnotesize
\renewcommand{\arraystretch}{1.10}
\setlength{\tabcolsep}{2.5pt}

\begin{tabular}{
|L{3.85cm}|
C{1.1cm}|
C{1.6cm}|
L{3.5cm}|
L{3.4cm}|
C{1.9cm}|
}
\hline
UV gauge groups
& Inst. group
& $\begin{array}{c}
g(M)\\
M \,\,[\rm{TeV}]
\end{array}$
& Scalars and vevs [TeV]
& Fermion content
& $(n_{\rm W},n_s^F,n_s^A)$
\\
\hline

$SU(3)_1 \times SU(3)_2 \times SU(3)_3$
&
$SU(3)_1$
&
$\begin{array}{c}
g_1=1.65\\[-1mm]
M=10
\end{array}$
&
$\Phi_{12}\sim
(\mathbf{3},\overline{\mathbf{3}},\mathbf{1})$,
$\langle\Phi_{12}\rangle
=\dfrac{2.25}{\sqrt{2}}\,\mathbf{1}_3$
&
Chiral $(u,d)$
&
$(4,3,0)$
\\
\hline

$SU(3)_1 \times SU(3)_2 \times SU(3)_3$
&
$SU(3)_2$
&
$\begin{array}{c}
g_2=1.65\\[-1mm]
M=10
\end{array}$
&
$\Phi_{12}\sim
(\mathbf{3},\overline{\mathbf{3}},\mathbf{1})$,
$\Phi_{23}\sim
(\mathbf{1},\mathbf{3},\overline{\mathbf{3}}),\quad$
$\langle\Phi_{12}\rangle
=\langle\Phi_{23}\rangle
=\dfrac{2.25}{\sqrt{2}}\,\mathbf{1}_3$
&
Chiral $(c,s)$
&
$(4,6,0)$
\\
\hline

$SU(3)_{12} \times SU(3)_3$
&
$SU(3)_3$
&
$\begin{array}{c}
g_3=3.0,\\[-1mm]
g_{12}=1.13\\[-1mm]
M=2.27
\end{array}$
&
$\Sigma_{23}\sim
(\mathbf{3},\overline{\mathbf{3}})$,
$\langle\Sigma_{23}\rangle
=\dfrac{1.00}{\sqrt{2}}\,\mathbf{1}_3$
&
Chiral $(t,b)$
&
$(4,3,0)$
\\
\hline

$PS^3$-inspired 4321
\cite{Cornella:2019hct}
&
$SU(4)$
&
$\begin{array}{c}
g_4=3.0\\[-1mm]
M=4.0
\end{array}$
&
$\begin{array}{l}
\Omega_1\sim
(\overline{\mathbf{4}},\mathbf{1},\mathbf{1},-\frac12),\\[-1mm]
\Omega_3\sim
(\overline{\mathbf{4}},\mathbf{3},\mathbf{1},\frac16),\\[-1mm]
\Omega_{15}\sim
(\mathbf{15},\mathbf{1},\mathbf{1},0),\\[-1mm]
\text{vevs: }(1.0,\,2.2,\,1.5)
\end{array}$
&
Chiral $(t,b)$ +
four VLFs with $m=3.0$ TeV
&
$(12,4,1)$
\\
\hline

Original 4321
\cite{DiLuzio:2018zxy}
&
$SU(4)$
&
$\begin{array}{c}
g_4=3.5\\[-1mm]
M=2.5
\end{array}$
&
$\begin{array}{l}
\Omega_1\sim
(\overline{\mathbf{4}},\mathbf{1},\mathbf{1},-\frac12),\\[-1mm]
\Omega_3\sim
(\overline{\mathbf{4}},\mathbf{3},\mathbf{1},\frac16),\\[-1mm]
\Omega_{15}\sim
(\mathbf{15},\mathbf{1},\mathbf{1},0),\\[-1mm]
\text{vevs: }(0.66,\,1.20,\,0.30)
\end{array}$
&
Six VLFs with
$m=1.4$ TeV
&
$(12,4,1)$
\\
\hline

Minimal chiral 4321
&
$SU(4)$
&
$\begin{array}{c}
g_4=3.0\\[-1mm]
M=4.0
\end{array}$
&
$\begin{array}{l}
\Omega_1\sim
(\overline{\mathbf{4}},\mathbf{1},\mathbf{1},-\frac12),\\[-1mm]
\Omega_3\sim
(\overline{\mathbf{4}},\mathbf{3},\mathbf{1},\frac16),\\[-1mm]
\Omega_{15}\sim
(\mathbf{15},\mathbf{1},\mathbf{1},0),\\[-1mm]
\text{vevs: }(1.0,\,2.2,\,1.5)
\end{array}$
&
Chiral $(t,b)$
&
$(4,4,1)$
\\
\hline
\end{tabular}

\caption{
Benchmark parameters for the comparison of instanton scales.
All dimensionful entries are in TeV. For the $SU(4)$ calculation
assuming constant $V$, the vevs $\langle\Omega_1\rangle$,
$\langle\Omega_3\rangle$ and $\langle\Omega_{15}\rangle$ enter
through a single effective scale $V$, whereas the full-$\xi$
result retains their dependence on the instanton orientation.
The final column counts Weyl fundamentals, complex fundamental
scalars and real adjoint scalars.
}
\label{tab:final_instanton_benchmarks}
\end{table*}
In order to illustrate how the small-instanton contributions depend on the gauge coupling, symmetry-breaking pattern and fermion embedding, we compare in \cref{fig:instanton_UV_comparison} six representative benchmarks, whose input parameters are summarised in \cref{tab:final_instanton_benchmarks}. For each benchmark we show three computational prescriptions:
\begin{itemize}
    \item The \emph{sharp-cutoff + 1-loop RG} result uses the one-loop instanton density and replaces the suppression due to symmetry breaking by the sharp restriction $\rho<M^{-1}$. This provides a useful comparison with early estimates of small instanton contributions, where a hard cutoff was imposed on the integral~\cite{Agrawal:2017ksf}.

    \item In the \emph{constrained + 1-loop RG} approach, the sharp cutoff is replaced by the constrained-instanton action $\exp[-4\pi^2V^2\rho^2]$, and the instanton size is integrated over its full range. 

    \item Finally, the \emph{constrained + 2-loop RG} result
    refines the calculation with the additional RG-improvement factor $\left[1-\frac{b_0\alpha(M)}{2\pi}\log(\rho M)\right]^{2N-b'/b_0}$ introduced in Ref.~\cite{Fuentes-Martin:2019bue}. We use this prescription for all benchmarks in our comparison of instanton scales.
\end{itemize}
The three computations therefore separately illustrate the effect of replacing a sharp instanton-size cutoff by the physical constrained action and the additional impact of the two-loop RG improvement. 

In the $SU(3)$ benchmarks, the bifundamental scalar vevs are proportional to the identity and therefore all three gauge directions are treated equally. In the $SU(4)$ benchmarks, $\langle\Omega_3\rangle$ has equal entries along the three colour directions, whereas $\langle\Omega_1\rangle$ points along the fourth (lepton) direction generally with a different magnitude. The adjoint vev $\langle\Omega_{15}\rangle\propto\operatorname{diag}(1,1,1,-3)$ also distinguishes the colour and lepton directions. In this case, the suppression depends on the instanton's overlap with this fourth direction, parametrised by $\xi$, and we must average over its possible orientations~\cite{Csaki:2019vte}. For the three $SU(4)$ benchmarks, we consequently show a fourth prescription:
\begin{itemize}
    \item The \emph{constrained + 2-loop RG+full $\xi$} takes into account that the background of different scalar representations are not isotropic in $SU(4)$ space, so their contribution to the constrained action depends on the orientation $\xi$ of the minimally embedded BPST instanton. This prescription preserves this dependence and averages the instanton density over the corresponding $SU(4)$ orientations, rather than replacing the scalar background by a single effective value of $V$. 
\end{itemize}

\subsubsection*{Comparison between benchmarks}

The first three benchmarks in \cref{fig:instanton_UV_comparison}
illustrate the dependence on the flavour assignment of chiral fermions. The small
$u,d$ Yukawa couplings strongly suppress the first-site contribution, while the larger $c,s$ Yukawas correspond to a higher scale despite the additional suppression from the presence of
two bifundamental links. The high scale of the third-family benchmark reflects both the larger
$y_ty_b$ factor and the larger gauge coupling, which reduces
the exponential suppression of the instanton density.

The two realisations of 4321 models, already studied\footnote{While working on this project, we noticed a discrepancy between the numerical values quoted in Ref.~\cite{Fuentes-Martin:2019bue} and those obtained by evaluating their formulas. Keeping the treatment of fermion masses as in Ref.~\cite{Fuentes-Martin:2019bue}, we obtain $\Lambda_{SU(4)}\simeq 80~\mathrm{GeV}$ for the original 4321 benchmark and $\Lambda_{SU(4)}\simeq20~\mathrm{GeV}$ for the $PS^3$-inspired benchmark, instead of the quoted values $140~\mathrm{GeV}$ and $40~\mathrm{GeV}$, respectively. We then independently checked the calculation against the constrained-instanton treatment of Ref.~\cite{Csaki:2019vte}, including the two-loop RG improvement used in Ref.~\cite{Fuentes-Martin:2019bue}. For the original 4321 benchmark, where the $SU(4)$-charged fermions are vector-like, this gives, as expected, the same result. For the $PS^3$-inspired benchmark, the third-generation fermions are chiral under $SU(4)$, and replacing the $t,b$ mass insertions by the chiral fermion zero mode treatment of Ref.~\cite{Csaki:2019vte} changes the result from $\Lambda_{SU(4)}\simeq20~\mathrm{GeV}$ to $\Lambda_{SU(4)}\simeq40~\mathrm{GeV}$.} in Ref.~\cite{Fuentes-Martin:2019bue}, provide a complementary comparison. In both cases the relevant configuration is an $SU(4)$ instanton, but the fermion embeddings are different: in the $PS^3$-inspired construction of Ref.~\cite{Cornella:2019hct}, the
third-generation SM fermions are chiral under $SU(4)$, which provides an additional $y_ty_b$ suppression, together with four vector-like mass insertions. In the original 4321 construction of Ref.~\cite{DiLuzio:2017vat,DiLuzio:2018zxy}, all chiral fermions are instead charged under $SU(3)'$, while the vector-like fermions are charged under $SU(4)$. Combined with the larger value of the corresponding gauge coupling, this produces a much larger instanton scale. Notice also the nearly coincident green bars for the $PS^3$-inspired and minimal chiral benchmarks: for the chosen masses, the suppression from the
four additional vector-like fermions is largely compensated
by their effects on the running and instanton normalisation.

\subsection{Temperature dependence of the axion potential}
\label{app:thermal_pot}
In this appendix, we extend the calculation of small instantons of \cref{app:susceptibility} to include the temperature dependence of the symmetry-breaking vevs, the plasma screening and the remaining thermal determinant correction, which are required for the cosmological evolution.

For the QCD susceptibility, we use a power-law approximation to the lattice result~\cite{Borsanyi:2016ksw},
\begin{equation}
\chi_{\rm QCD}(T)\equiv\Lambda_{\rm QCD}^4(T)=\chi_0\,\min\!\left[1,\left(T_{\rm QCD}/T\right)^{8}\right],
\qquad \chi_0=m_\pi^2f_\pi^2\,\frac{m_um_d}{(m_u+m_d)^2},
\end{equation}
with $T_{\rm QCD}\simeq160$~MeV, so that $\Lambda_{\rm QCD}(0)=\chi_0^{1/4}\simeq76$~MeV and the QCD-like axion mass falls as $T^{-4}$ above the crossover.

The small-instanton contributions of the broken $SU(3)_{12}$ and $SU(3)_3$ factors are computed in \cref{app:susceptibility} using the constrained-instanton prescription with two-loop renormalisation-group improvement. Normalising the instanton size as $x=M\rho$, we use the finite-temperature expression
\begin{equation}
\begin{aligned}
\chi_I(T)\equiv\Lambda_I^4(T) &=\mathcal K_I\,M^4\!\int_0^\infty\!dx\,x^{\,q-1}\,e^{-\kappa(T)\,x^2} \bigg[1-\frac{b_0\,\alpha_I(M)}{2\pi}\ln x\bigg]^{\,2N-b'/b_0}e^{d_I \mathcal{P}(\frac{\pi xT}{M})},\\[0.6ex] \kappa(T)&\equiv\frac{4\pi^2V_{\rm eff}^2(T)}{M^2},\qquad q\equiv b_0+n_m-4 , 
\end{aligned}
\label{eq:dm_chiI}
\end{equation}
where $I$ labels the site, $N=3$, and $b_0$, $b'$ and $n_m$ are defined in \cref{app:susceptibility}. The dimensionless constant $\mathcal K_I$ collects the $\rho$-independent prefactors of \cref{eq:chi_instanton_master}, where we neglect thermal corrections to the Yukawas of the chiral fermions. The matching scale is the zero-temperature coloron mass, cf.~\cref{eq:coloron_site,eq:coloron_mass_basis}. Temperature enters only through $V_{\rm eff}(T)$, which contains the thermal vevs and the plasma screening, and through the thermal determinant $e^{d_I\mathcal P}$.

The Gaussian combines the previous constrained-instanton action from the link condensate, $S_{\rm br}=4\pi^2\rho^2V_{\rm br}^2(T)$, with the leading Pisarski--Yaffe plasma-screening contribution \cite{Pisarski:1980md,Gross:1980br}. These contributions have the same $\rho^2$ dependence and are added together in \begin{equation}
V_{\rm eff}^2(T)=V_{\rm br}^2(T)+\frac{c_{C}}{12}T^2,\qquad c_{C}=2N+\frac{n_W}{2}+n_s^F.
\label{eq:dm_PY}
\end{equation}
The quantity $V_{\rm br}(T)$ is determined by the temperature-dependent link condensate, which in our convention is given by $V_{\rm br}(0)=v_{23}/\sqrt{2}$. As in \cref{eq:b0_instanton}, $n_s^F$ counts complex scalars in the fundamental representation, while $n_{\rm W}$ is the number of Weyl fermions. 

Finally, the factor $e^{d_I\mathcal P(\lambda)}$ contains the remaining finite contribution to the one-loop thermal determinant beyond the explicit Gaussian screening term ~\cite{Gross:1980br,Boccaletti:2020mxu}. For fundamental fermions and complex fundamental scalars, $d_I=1+\frac{2N-n_{\rm W}+n_s^F}{12}$, and
\begin{equation}
\begin{aligned}
\mathcal P(\lambda)\equiv-12A(\lambda)
&\simeq p_0\ln\!\left(
1+p_1\lambda^2+p_2\lambda^4+p_3\lambda^6+p_4\lambda^8
\right), \quad
\lambda\equiv\pi\rho T=\frac{\pi xT}{M},\\
\end{aligned}
\label{eq:dm:Athermal}
\end{equation}
where the coefficients $p_i$ are given in Ref.~\cite{Boccaletti:2020mxu}. $A(\lambda)$ is the finite, zero-temperature-subtracted
function entering the fluctuation determinant around the periodic
finite-temperature instanton, with $A(0)=0$. 
In the limit $T \to 0$, we recover the expression of \cref{app:susceptibility}.

To specify $V_{\rm eff}^2(T)$, we model the melting of the link condensate below $T_c$ by
$V_{\rm br}^2(T)=V_0^2(1-T^2/T_c^2)$ in the mean-field
approximation. Combining this with the screening term in
\cref{eq:dm_PY} gives
\begin{equation}
V_{\rm eff}^2(T)
=
V_0^2\left(1-\frac{T^2}{T_c^2}\right)\Theta(T_c-T)
+\frac{c_{C}}{12}T^2,
\qquad
T_c\equiv\zeta_c v_{23}.
\label{eq:dm:VeffT}
\end{equation}
The massless thermal coefficients follow the matter counting
in the leading Debye mass
$m_D^2=g_I^2T^2(N+n_{\rm W}/4+n_s^F/2)/3$. For $T>T_c$ the condensate term vanishes and Eq.~\eqref{eq:dm_chiI} reduces to the high-temperature dilute-instanton-gas expression of the unbroken $SU(3)_I$~\cite{Gross:1980br}, with the infrared suppression provided by thermal screening rather than by the condensate, while the matching scale $M_C$ is kept fixed. The critical temperature is parametrised as $T_c=\zeta_c v_{23}$, where $\zeta_c$ is an $\mathcal{O}(1)$ coefficient that depends on
the scalar potential and thermal corrections from gauge and Yukawa interactions, and which we set to unity. The abundances are approximately insensitive to $\zeta_c$ when oscillations begin well above $T_c$ and the subsequent evolution through the transition remains adiabatic, with negligible entropy production. Our modelling of the transition in \cref{eq:dm:VeffT}, using the mean-field approximation and neglecting the coloron and radial-mode masses in the screening, provides a phenomenological interpolation between the broken and symmetric phases, and affects only states whose onset falls within a factor of a few of $T_c$.

Although we use the two-loop RGE improved formula of \cref{eq:dm_chiI}, it is useful, for analytical purposes, to report the one-loop thermal instanton potential and to neglect the RG-improvement factor as well as the non-Gaussian determinant i.e. 
$\mathcal P(\lambda)\to0$. In that case, performing the $\rho$ integral, gives the closed form
\begin{equation}
\frac{\Lambda_I^4(T)}{\Lambda_I^4(0)}=\left[\left(1-\frac{T^2}{T_c^2}\right)\Theta(T_c-T)+\frac{c_{C}}{12}\frac{T^2}{V_0^2}\right]^{-\frac{b_0+n_m-4}{2}},
\label{eq:dm:LamT}
\end{equation}
where $\Lambda_I(0)$ is the zero-temperature instanton scale computed in \cref{app:susceptibility}, evaluated in the same approximation as the thermal expression. In \cref{tab:thermal_instanton_scaling}, we show the parameters controlling the analytical thermal behaviour for $SU(3)_{12} \times SU(3)_3$ and $SU(3)_1 \times SU(3)_2 \times SU(3)_3$. For the latter, the two bifundamental links $\phi_{12}$ and $\phi_{23}$ can restore the symmetry at different temperatures, and we therefore apply the same mean-field prescription independently to each condensate. For hierarchical breaking, $v_{12}\gg v_{23}$, the first two site contributions approximately saturate below the upper scale, while the third-site contribution saturates below the lower scale. The intermediate $SU(3)_{12}$ additionally generates $\Lambda_{12}(T)$, which we evaluate using the two-site prescription with couplings matched at the upper breaking scale.

\begin{table}[t]
\centering
\small
\renewcommand{\arraystretch}{1.15}
\setlength{\tabcolsep}{3.5pt}
\begin{tabular}{l|lccccccc}
\hline
Setup & Inst. group & Chiral flavours & $n_{\rm W}$ & $n_s^F$
& $b_0$ & $c_{C}$ & $V_{\rm{br},I}(0)^2$ & $\gamma_I$ \\
\hline
\multirow{2}{*}{$SU(3)_{12} \times SU(3)_3$}
& $SU(3)_{12}$ & $(u,d,c,s)$ & $8$ & $3$ & $47/6$ & $13$
& $v_{23}^2/2$ & $23/12\simeq1.92$ \\
& $SU(3)_3$ & $(t,b)$ & $4$ & $3$ & $55/6$ & $11$
& $v_{23}^2/2$ & $31/12\simeq2.58$ \\
\hline\hline
\multirow{4}{*}{\shortstack{$SU(3)_1 \times SU(3)_2$\\ \\$\times SU(3)_3$}}
& $SU(3)_1$ & $(u,d)$ & $4$ & $3$ & $55/6$ & $11$
& $v_{12}^2/2$ & $31/12\simeq2.58$ \\
& $SU(3)_2$ & $(c,s)$ & $4$ & $6$ & $26/3$ & $14$
& $(v_{12}^2+v_{23}^2)/2$ & $7/3\simeq2.33$ \\
& $SU(3)_3$ & $(t,b)$ & $4$ & $3$ & $55/6$ & $11$
& $v_{23}^2/2$ & $31/12\simeq2.58$ \\
& $SU(3)_{12}$ (interm.) & $(u,d,c,s)$ & $8$ & $3$ & $47/6$ & $13$
& $v_{23}^2/2$ & $23/12\simeq1.92$ \\
\hline
\end{tabular}
\caption{
Analytical thermal behaviour $\Lambda_I^2(T)\propto T^{-\gamma_I}$, with
$\gamma_I=(b_0+n_m-4)/2$ and $n_m=0$.
Here $n_{\rm W}$ counts Weyl flavours, $n_s^F$ counts complex fundamentals including bifundamental multiplicities. The three-site powers apply above both critical temperatures. The additional intermediate $SU(3)_{12}$ contribution is present for hierarchical breaking, and the validity range for the power law is $T_{c,23}\ll T\ll M_{C_{12}}$.
}
\label{tab:thermal_instanton_scaling}
\end{table}

\subsection{Instanton-induced corrections to \texorpdfstring{$y_b$}{yb}}
\label{app:instayb}

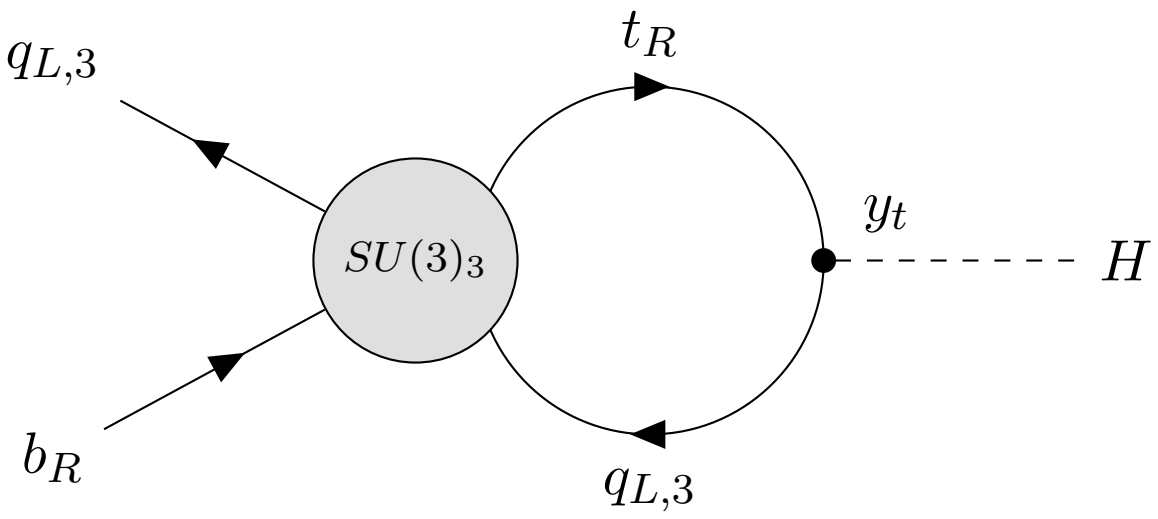
\begin{figure}[tb]
    \centering
    \begin{tikzpicture}
    \begin{feynman}
      \draw[fermion] (0.4,0) arc[start angle=180, end angle=0, radius=1.15];
      \draw[fermion] (2.7,0) arc[start angle=0, end angle=-180, radius=1.15];
      \node at (1.55, 1.50) {$t_R$};
      \node at (1.55,-1.52) {$q_{L,3}$};
      \vertex[circle, draw, fill=gray!25, minimum size=1.35cm, inner sep=0pt, font=\scriptsize]
        (I) at (0,0) {$SU(3)_3$};
      \vertex (q) at (-2.4, 1.3) {$q_{L,3}$};
      \vertex (b) at (-2.4,-1.3) {$b_R$};
      \vertex[dot, label={[xshift=2pt]above right:$y_t$}] (y) at (2.7,0) {};
      \vertex (h) at (4.7,0) {$H$};
      \diagram*{
        (q) -- [anti fermion] (I) -- [anti fermion] (b),
        (y) -- [scalar] (h),
      };
    \end{feynman}
    \end{tikzpicture}
    \caption{$SU(3)_3$ instanton contribution to the bottom Yukawa coupling. The top-quark zero modes are closed with a $y_t$ insertion, leaving the operator $\bar q_{L,3} H b_R$.}
    \label{fig:yb_instanton}
\end{figure}

Besides generating the vacuum energy (see \cref{app:susceptibility}), instantons contribute to quark Yukawa couplings, as discussed in Ref.~\cite{Agrawal:2017evu}. An $SU(3)_3$ instanton has fermion zero modes associated with both $t$ and $b$. Saturating the top zero mode with an insertion of $y_t$ and leaving the bottom quarks and the Higgs external generates a correction to $y_b$. This contribution is shown diagrammatically in \cref{fig:yb_instanton}. In order to describe this effect, we introduce three quantities, all evaluated at the matching scale $M$:
\begin{itemize}
\item $y_b^0$ is the perturbative coefficient of the dimension-four bottom Yukawa operator.

\item $\Delta y_b$ is the additive contribution generated by small $SU(3)_3$ instantons. At leading order, it requires no insertion of $y_b^0$ and can therefore be nonzero even when $y_b^0=0$. Its phase depends on $a_3/f_3$. In the SM, $\Delta y_b =0$.

\item $y_b=y_b^0+\Delta y_b$ is the full coefficient of the dimension-four bottom Yukawa operator. At the axion vacuum we impose $|y_b(M)|=|y_b^{\rm SM}(M)|$, where $y_b^{\rm SM}(M)$ is the running Yukawa inferred from the bottom mass. In the models considered in this paper and for the following analysis, we neglect higher-dimensional operators modifying the relation between the bottom Yukawa and the bottom mass e.g. $\left(H^{\dagger} H\right) \bar{q}_{L, 3} H b_R$.

\end{itemize}

The size of the instanton effect can be parametrised as
\begin{equation}
 |\Delta y_b|=\kappa_3|y_t^0|\,,\qquad
 \kappa_b\equiv\kappa_3\frac{|y_t^{\rm SM}(M)|}{|y_b^{\rm SM}(M)|}
 \simeq\frac{|\Delta y_b(M)|}{|y_b^{\rm SM}(M)|}\,,
 \label{eq:instayb_Rb}
\end{equation}
where $\kappa_3$ is the instanton contribution and $\kappa_b$ measures the relative correction with respect to the measured SM value at a scale $M$. Since the instanton correction to $y_t$ is proportional to the small perturbative bottom Yukawa $y_b^0$, the dominant instanton effect is in $y_b$, and we use $\lvert y_t^0\rvert \simeq \lvert y_t^{\rm SM}(M)\rvert$ in \cref{eq:instayb_Rb}. For comparable instanton amplitudes, the large ratio $y_t/y_b$ also gives a larger relative enhancement than for the light families\footnote{In the fully deconstructed model, similar instanton corrections are present for the light quarks, each of them being enhanced by the ratio of its partner Yukawa. At $1\,\mathrm{TeV}$, these ratios are $y_d/y_u\simeq2.2$, $y_c/y_s\simeq12$ and $y_t/y_b\simeq62$, so, for comparable $\kappa_i$, the largest relative effect is expected in $y_b$. In the partially deconstructed model, the corrections to light quarks are further suppressed because the $SU(3)_{12}$ instanton requires additional Yukawa insertions to saturate the zero modes of the other light family.}.

In the following, we compute this correction in the scenario where the instanton effect on $y_b$ is the largest: we consider $SU(3)_3$ with only third-family SM quarks and decoupled VLF (to avoid the suppression associated with their mass insertions). In both partial and complete deconstruction, this site couples to one bifundamental link, giving $(n_{\rm W},n_s^F,n_s^A)=(4,3,0)$ and $V_3^2=v_{23}^2/2$. In the conventions of
\cref{eq:chi_instanton_master}, the instanton effect $\kappa_3$ is
\begin{equation}
 \kappa_3=\frac{4\pi^2}{3}\,C_3 \left(\frac{2\pi}{\alpha_3(M)}\right)^6 e^{-2\pi/\alpha_3(M)}\int_0^\infty\frac{d\rho}{\rho}\, (\rho M)^{b_0}e^{-2\pi^2v_{23}^2\rho^2} \left[1-\frac{b_0\alpha_3(M)}{2\pi}\log(\rho M) \right]^{6-b'/b_0}\,.
 \label{eq:instayb_kappa}
\end{equation}
Crucially, the suppressions originating from the bottom Yukawa and the closed Higgs loop are absent because both the Higgs and the bottom are external fields in this effect.

The presence of these effects has two important implications: they affect the amplitude of the vacuum contribution to the axion potential and the phase that needs to be relaxed to solve the strong CP problem.

\paragraph{Vacuum contribution: } As we have studied in \cref{app:susceptibility}, small $SU(3)_3$ instantons induce an axion potential. In the presence of chiral fermions, their contribution is proportional to $|y_t^0y_b^0|$, which enters $\mathcal{Y}_F$. Crucially, this contribution involves the \emph{perturbative Yukawas}, because it originates from closing loops involving the SM fermion and the Higgs. Instanton effects in $y_b^{\rm SM}$ modify $y_b^0$, since $y_b^0$ has to re-adjust in order to keep $y_b^{\rm SM}$ fixed at the scale $M$. Neglecting the instanton effects in the top, we can write $y_b^0=(1-\kappa_b)y_b^{\rm SM}$. In the axion potential, this correction shows up as
\begin{equation}
    V \supset -(1-\kappa_b)\Lambda_3^4 \cos \left(\bar{\theta}_3 + \frac{a_3}{f_3} \right) \,,
\end{equation}
and implies that the effective $SU(3)_3$ susceptibility in the potential is \emph{reduced} as the instanton contribution to $y_b^{\rm SM}$ increases. In this equation, $\Lambda_3$ denotes the susceptibility calculated using $y_b^{\rm SM}(M)$ instead of $y_b^0$ such that the correction due to instanton effects appears explicitly in the prefactor. We will use this convention in the remainder of this appendix.

\paragraph{Fermion phase: } A similar suppression occurs for the phase. For simplicity, let us choose the bottom Yukawa to be real at the vacuum. The perturbative Yukawa is real, while the $SU(3)_3$ instanton
contributes a term carrying a phase,
\begin{equation}
\frac{y_b(a_3)}{y_b^{\rm SM}(M)}
\simeq (1-\kappa_b)
+\kappa_b e^{-i(\bar\theta_3+a_3/f_3)} .
\end{equation}
Near the vacuum, a small displacement of $a_3$ rotates only the instanton contribution of this sum but changes the phase of the full bottom Yukawa. Since the physical QCD angle is a combination of the gauge topological angles and fermion contributions to the phase, this effect shows up in the axion potential as an effective \emph{reduction} of the phase that needs to be relaxed in order to solve the QCD strong CP problem.

Combining these two effects implies that the axion potential takes the form
\begin{equation}
\begin{aligned}
V \simeq & -\Lambda_{12}^4 \cos \left(\bar{\theta}_{12}+\frac{a_{12}}{f_{12}}\right)-(1-\kappa_b)\Lambda_3^4 \cos \left(\bar{\theta}_{3}+\frac{a_{3}}{f_{3}}\right) \\
& -\Lambda_{\mathrm{QCD}}^4 \cos \left(\bar{\theta}_{12}+ \frac{a_{12}}{f_{12}}+\arg \left[\kappa_b+\left(1-\kappa_b\right) e^{i (\bar{\theta}_3+a_3/f_3)}\right]\right)
\end{aligned}
\end{equation}
where we have considered the scenario of partial deconstruction (the implications of this effect naturally carry to the fully deconstructed scenario). In the limit $\kappa_b \to 1$, $y_b$ is entirely generated by instantons, $\Lambda_3$ completely drops out from the potential and the strong CP problem can be solved with only one axion, $a_{12}$. This is essentially the massless quark solution to the strong CP problem~\cite{Agrawal:2017evu}, with $y_b$ kept non-zero and generated entirely through instantons, while the surviving chiral symmetry of the bottom is used to remove the strong CP problem of the third site. Crucially, for $0\leq\kappa_b<1$, the aligned minimum remains at $\langle a_i\rangle/f_i=-\bar\theta_i$. At $\kappa_b=1$, the potential becomes independent of $a_3$, so the aligned point belongs to a continuous family of minima.

Besides these effects, the instantons can also generate a regime where $\kappa_b >1 $, which obviously implies a tension with the measured bottom Yukawa in the SM. In this case, one might be tempted to change the sign of $y_b^0$ in order to rescue an overshoot of $\kappa_b$. This is however not possible. Consider only the third family site: the potential is minimised at $\langle a_3 \rangle /f_3 = -\theta_3 -\text{arg} \,y_b^0$ modulo $2 \pi$. Using $\Delta y_b(a_3) = \kappa_3 |y_t^0|e^{-i(\theta_3+a_3/f_3)}$ gives $\text{arg}\, \Delta y_b = \text{arg} \, y_b^0$. Changing the sign in $y_b^0$ makes the axion minimum shift by $\pi$ and $\Delta y_b$ flip sign as well. At the vacuum, we therefore have
\begin{equation}
\left|y_b^{\mathrm{SM}}(M)\right|=\left|y_b^0\right|+\left|\Delta y_b\right|, \quad \frac{\left|y_b^0\right|}{\left|y_b^{\mathrm{SM}}(M)\right|} \simeq 1-\kappa_b
\end{equation}
and a negative $y_b^0$ can never rescue\footnote{In the presence of higher-dimensional operators e.g. $\left(H^{\dagger} H\right) \bar{q}_{L, 3} H b_R$, $\kappa_b$ can be rescued provided that the additional contribution cancels part of the instanton-induced mass. In the models considered in this paper and neglecting this possibility, the axion vacuum always aligns both contributions to $y_b$, and the observed bottom mass cannot be reproduced for $\kappa_b > 1$. } $\kappa_b > 1$.

These instanton effects can be sizeable in the models we consider, particularly at large couplings. For illustration, the TeV-scale $g_3=3$ benchmark of \cref{tab:final_instanton_benchmarks} gives $\kappa_b\sim2$, whereas the hierarchical three-site model with $g_3=2.5$ in \cref{fig:regions} gives $\kappa_b\sim0.1$.
\begin{figure}[t]
 \centering
 \includegraphics[width=\linewidth]{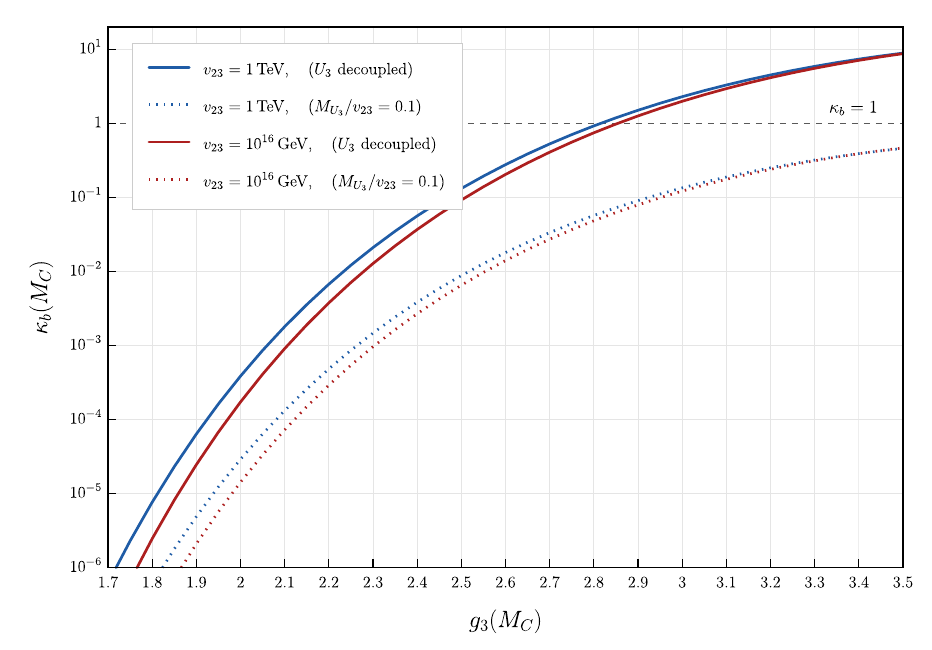}
 \caption{Relative instanton correction $\kappa_b$ as a function of
 $g_3$ for $v_{23}=10^3\,\mathrm{GeV}$ (blue) and
 $10^{16}\,\mathrm{GeV}$ (red). Solid curves 
 show the effects without VLF while dotted curves include a VLF with $M_{U_3}=0.1v_{23}$. The presence of an active VLF implies the suppression of the instanton effect due to the insertion of additional zero modes.}
 \label{fig:instayb_Rb}
\end{figure}
Figure~\ref{fig:instayb_Rb} illustrates the rapid growth with $g_3$:
the instanton correction is negligible for $g_3\lesssim2$, but reaches $\kappa_b\sim1$ near $g_3\simeq2.8$--$2.9$. Furthermore, this effect is largely insensitive to the scale of symmetry breaking. As shown in the same Figure, the two very different choices of vev display very similar curves $\kappa_b(g_3)$, which illustrates that, at fixed couplings and mass ratios, rescaling the breaking scale largely cancels after rescaling $\rho$, leaving only running and matching effects. The dotted curves show the same effects including an active VLF $U_3$ with $M_{U_3}=0.1v_{23}$, whose extra zero modes suppress the instanton contributions. For this mass ratio and in the regime where $M_{U_3}\rho\ll1$, $\kappa_b$ remains below unity over the range shown. Although $U_3$ is already present in our UV completions, its mass is not fixed by CKM mixing, and the suppression associated with this VLF disappears in the decoupling limit. Furthermore, we stress that, for the $v_{23}=1$ TeV scenario, this requires a 100 GeV VLF whose phenomenology is heavily constrained. This dotted curve should therefore be interpreted as an illustration of the required VLF mass in order to significantly suppress the instanton effects. Additional chiral fermions similarly require further Yukawa insertions, thereby suppressing the instanton effect in $y_b$. 

Finally, we point out that including the effect of $\kappa_b$ in the axion potential naturally affects the masses and photon couplings of the two (or three) axions, and hence their phenomenology. In particular, in the large $g_3$ limit, the axions enter a regime where the contribution of $\Lambda_3$ in the axion potential grows more slowly than $1-\kappa_b$ falls to zero, implying that the heavy axion becomes $a_{12}$ dominated, while the light axion becomes mostly $a_3$ and moves to the left of the parameter space as $\kappa_b \to 1$. Ultimately, this light axion can even cross the QCD band for sufficiently small but positive values of $(1-\kappa_b)$. Nevertheless, considering the models and benchmarks studied in this paper, we choose not to further discuss these effects based on the following conclusions regarding the dependence of the axion phenomenology on $\kappa_b$:
\begin{itemize}
    \item The regime in which the contribution of $\Lambda_3$ to the axion potential is sufficiently reduced in order to significantly affect the axion phenomenology only occurs at vanishingly small values of $(1-\kappa_b)$, hence arbitrarily close to the region where the models overshoot the SM bottom Yukawa. This is due to the fact that, for the phenomenology to change dramatically, $(1-\kappa_b)$ has to be of similar size as $(\LambdaQCD/\Lambda_3)^4$. Neglecting RGE effects and the presence of VLF, $\Lambda_3$ scales roughly as 
    \begin{equation}
    \Lambda_{3} \simeq  \kappa_b^{1 / 4}\left(\frac{v_{23}}{1\, \mathrm{TeV}}\right)68 \,\, \mathrm{GeV}\,,
    \end{equation}
    implying that, even in the most favourable case with $v_{23}=1$ TeV and $\kappa_b = 0.99$, $(1-\kappa_b)^{1/4}\Lambda_3$ is still two orders of magnitude larger than $\LambdaQCD$ and the phenomenology of the heavy axion is dominated by $\Lambda_3$. As illustrated in \cref{fig:instayb_Rb} (solid), this regime is reached for $g_3 \approx 2.8$ in the absence of VLF (or equivalently in the decoupling limit). The presence of VLF with masses comparable to $v_{23}$ pushes the region where $\kappa_b \approx 1$ to even larger $g_3$, thereby postponing the region of parameter space where we expect significant departure from the phenomenology considered in the main text. This is due to the fact that additional insertions of VLF masses suppress $\kappa_b$ more strongly than $\Lambda_3$ at fixed $g_3$. The inclusion of a VLF can therefore ensure $\kappa_b < 1$ over the full range of $g_3$, up to the perturbativity limit, as shown in \cref{fig:instayb_Rb} (dotted).
    
    \item While the phenomenology of our models remains therefore mostly unaffected as significant changes only occur in a tiny region close to $\kappa_b=1$, we nevertheless note that regions where $\kappa_b \geq 1$ are reached for values of $g_3$ well below the perturbativity limit, typically $\mathcal{O}(2.8) \lesssim g_3 < \sqrt{4\pi}$, depending on the precise benchmark considered and in the absence of VLFs. A detailed study of UV completions that avoid an overshoot in the bottom Yukawa is beyond the scope of this work. Nevertheless, we have checked that all displayed mass–coupling points remain attainable while reproducing the observed bottom Yukawa, by lowering the VLF masses or adjusting the remaining free parameters. Additional fermion zero-mode insertions can suppress the instanton contribution. Alternatively, additional interactions with independent phases could provide compensating contributions to $y_b$, provided that the strong-CP solution is preserved.

\end{itemize}

\section{Quality problem(s)}
\label{app:quality}

In this Appendix, we provide a general treatment of the quality problem in multi-axion models. As we have seen, the additional small-instanton contributions break all the PQ symmetries of the low-energy theory, but  do not by themselves spoil the solution to strong CP nor constitute a quality problem. In the present construction, these instanton phases are the same physical phases corresponding to the UV $\theta_i$ terms. Each axion of the UV gauge factor therefore relaxes an independent phase, and the effective QCD angle vanishes at the common minimum. This system is consequently a general-PQ theory, according to the classification in Ref.~\cite{FernandezNavarro:2026cyu}: the breaking beyond QCD has full rank, but its phases are correlated by the gauge structure and the minimum remains CP conserving. This distinction is important, as large values of $\Lambda_I$ may displace all the axions from the QCD line without reducing the quality of the solution, whereas a much smaller contribution with an independent phase can reintroduce the strong CP problem.
\subsection{Explicit PQ breaking and vacuum misalignment}
\label{subsec:explicitPQbreaking}
The quality of a multi-axion theory is most transparently formulated by
computing how additional contributions to the potential shift its minimum
in axion field space. We work with the dimensionless angular variables $\bm\vartheta=(a_1/f_1,\ldots,a_N/f_N)^T$, shifted such that the CP-conserving minimum of the QCD and UV-instanton potential lies at $\bm\vartheta=0$. The unperturbed part of the potential can be written as
\begin{equation}
 V_0(\bm\vartheta)= -\chi_{\rm QCD}\cos(\bm n^T\bm\vartheta)-\sum_I\chi_I\cos(\bm q_I^T\bm\vartheta)\,, \qquad \bm n=(1,\ldots,1)^T\,,
 \label{eq:quality_good_potential}
\end{equation}
where $\chi_I\equiv\Lambda_I^4$ and the integer vectors $\bm q_I$ specify the UV and intermediate instanton sectors. We collect every additional source whose phase is not fixed by the same strong-angle structure in
\begin{equation}
 \delta V=-\sum_A\epsilon_A^4
 \cos\!\left(\bm p_A^T\bm\vartheta-\delta_A\right)\,.
 \label{eq:quality_bad_potential}
\end{equation}
The vectors $\bm p_A$ are the PQ charges of the corresponding operators and $\delta_A$ are the physical CP-violating phases. Expanding around the unperturbed minimum, the angular Hessian is
\begin{equation}
 \bm K\equiv
 \left.\frac{\partial^2V_0}{\partial\bm\vartheta\,
 \partial\bm\vartheta^T}\right|_{\bm\vartheta=0}
 =\chi_{\rm QCD}\bm n\bm n^T+
 \sum_I\chi_I\bm q_I\bm q_I^T 
 \,.
 \label{eq:quality_hessian}
\end{equation}
For $\epsilon_A^4$ smaller than the relevant eigenvalues of $\bm K$, the
shift of the minimum and the induced QCD angle are
\begin{align}
 \delta\bm\vartheta
 &=\bm K^{-1}\sum_A\epsilon_A^4\bm p_A\sin\delta_A
 +\mathcal O(\epsilon^8)\,,\nonumber\\
 \bar\theta_{\rm ind}
 &=\bm n^T\delta\bm\vartheta
 =\sum_A\epsilon_A^4\sin\delta_A\,
 \bm n^T\bm K^{-1}\bm p_A\,,
 \label{eq:quality_master}
\end{align}
with the usual quality criterion $|\bar\theta_{\rm ind}|\lesssim10^{-10}$.
Equation~\eqref{eq:quality_master} is therefore the appropriate generalisation of the usual single-axion estimate~\cite{Barr:1992qq,Dine:2022mjw}. Moreover, it is basis independent and shows explicitly that the induced QCD angle depends both on the potential curvature and on the direction of the perturbation. Directions with small curvature contribute only if they overlap with both the perturbation and the QCD anomaly vector, as encoded in $\bm n^T\bm K^{-1}\bm p_A$. This is closely related to the collective displacement discussed in Section \ref{sec:Displacement}, which is instead governed by the projection $\chi_{\rm QCD}\bm n^T\bm K^{-1}\bm n$.

For uncorrelated phases, a useful estimate of quality is obtained by adding the individual contributions to $\bar\theta_{\rm ind}$ in quadrature, while a phase-independent bound is obtained by summing their absolute values. If a breaking is not a small perturbation, one must instead minimise the complete periodic potential, select the global minimum, verify that its Hessian is positive and evaluate $\bm n^T\bm\vartheta_{\rm min}$ modulo $2\pi$. 

For example, for the $SU(3)^2$ scenario we obtain explicitly, for a given PQ-breaking source $A$,
\begin{equation}
\delta V_A=-\epsilon_A^4
\cos(p_{A,12}\vartheta_{12}+p_{A,3}\vartheta_3-\delta_A)\,,
\end{equation}
where $\epsilon_A^4$ and $\delta_A$ denote the amplitude and CP-violating phase of the explicit PQ-breaking contribution, respectively. At first order, these terms induce a residual strong CP angle,
$\bar{\theta}_{\rm ind}^{\rm PQ}$, given by
\begin{equation}
\bar{\theta}_{\rm ind}^{\rm PQ}
=
\sum_A\epsilon_A^4\sin\delta_A\,
\frac{\chi_3p_{A,12}+\chi_{12}p_{A,3}}
{\chi_{12}\chi_3+\chi_{\rm QCD}(\chi_{12}+\chi_3)}\,.
\label{eq:two_site_explicit_quality}
\end{equation}
In the absence of cancellations between sources, each contribution must therefore satisfy 
\begin{equation}
    \epsilon_A^4|\sin\delta_A|\,|\chi_3p_{A,12}+\chi_{12}p_{A,3}|\lesssim10^{-10}[\chi_{12}\chi_3+ \chi_{\rm QCD}(\chi_{12}+\chi_3)]\,.
\end{equation}
In the regime $\chi_{12},\chi_{3}\gg \chi_{\mathrm{QCD}}$, Eq.~\eqref{eq:two_site_explicit_quality} reads
\begin{equation}
\bar{\theta}_{\rm ind}^{\rm PQ}
\approx
\sum_A\epsilon_A^4\sin\delta_A\,
\left(\frac{p_{A,12}}
{\chi_{12}}+\frac{p_{A,3}}{\chi_3}\right)\,.
\label{eq:two_site_explicit_quality_displacement}
\end{equation}
Large values of the UV instanton susceptibilities can therefore suppress the induced CP angle and ameliorate the PQ-breaking quality problem suggested by quantum gravity, possibly induced by operators that we discuss in the following. Note that this scenario $\chi_{12},\chi_{3}\gg \chi_{\mathrm{QCD}}$ leads to a regime where the axions are collectively displaced from the QCD band, with a dedicated treatment developed in Section \ref{sec:Displacement}. Now assume that PQ-breaking is induced from a scalar operator\footnote{Note that integrating out heavy fermions can modify the coefficients of PQ-breaking operators, introducing suppression by heavy-particle masses in addition to the Planck scale~\cite{Bonnefoy:2022vop}.}
\begin{equation}
 \mathcal O_A=\frac{c_A}{M_*^{d_A-4}}
 \prod_\alpha \phi_\alpha^{n_{A\alpha}}
 (\phi_\alpha^\dagger)^{\bar n_{A\alpha}}+\mathrm{h.c.}\,,
 \label{eq:quality_operator}
\end{equation}
whose dimension is given by $d_A=\sum_\alpha(n_{A\alpha}+\bar n_{A\alpha})$, its contribution after symmetry breaking is parametrically
\begin{equation}
 \epsilon_A^4\simeq 2|c_A|M_*^4\prod_\alpha \left(\frac{v_\alpha}{\sqrt{2}M_*}\right)^{n_{A\alpha}+\bar n_{A\alpha}},
 \qquad p_{A,i}=\sum_\alpha(n_{A\alpha}-\bar n_{A\alpha})X_{\alpha i}\,.
 \label{eq:quality_operator_matching}
\end{equation}
where $X_{\alpha i}$ is the charge
of $\phi_\alpha$ under $U(1)_{\textrm{PQ},i}$. Equations~\eqref{eq:quality_master} and \eqref{eq:quality_operator_matching} give a direct operator-by-operator test. For a site-local operator, for instance, the bound is
\begin{equation}
 \epsilon_A^4<
 \frac{10^{-10}}{|\bm n^T\bm K^{-1}\bm p_A|}
 \qquad (|\sin\delta_A|\sim1)\,.
 \label{eq:quality_operator_bound}
\end{equation}
If QCD provides the dominant curvature of the axion potential and $M_*$ is the reduced Planck scale, an order-one monomial built from a field with a vev of $10^6,10^9,10^{12}$ or $10^{15}\,\mathrm{GeV}$ must first appear roughly at dimension $8,10,14$ or $26$, respectively~\cite{DiLuzio:2020wdo}. A large $\chi_I$ can relax this bound if the operator predominantly perturbs an angular direction whose potential curvature is controlled by $\chi_I$. Therefore, heavier axions and collective displacement alleviate the PQ-breaking quality problem as shown before, including the operators induced by quantum gravity. Alternatively, this problem can be alleviated with smaller PQ-breaking vevs, which suppress the operator amplitudes. Heavier axions, including collective displacement, can further allow smaller $f_i$ compatible with experimental bounds, while in our UV completion of Section \ref{sec:UV_completions} these scales are also constrained by the flavour--PQ relations as $f_1\sim 10v_{12}$ and $f_2\sim 100v_{23}$, but $f_3$ remains arbitrary.

The charge assignments of the ultraviolet completions also require particular care. The PQ-breaking scalars $\Phi_i$ are gauge singlets, therefore the gauge symmetry displayed in the model does not forbid $\Phi_i$, $(\Phi_i)^2$ or mixed singlet monomials. For a bifundamental link $\phi_{ij}\sim(\bm{3}_i,\overline{\bm{3}}_j)$, $\det\phi_{ij}$ is a gauge-invariant operator of dimension three. Under the minimal charge assignments of Section \ref{sec:UV_completions}, it carries three units of the link phase and is a source of explicit breaking. However, if present it actually breaks a linear combination of global symmetries that also involves an extra anomaly-free direction from the determinant phase, and leaves two (for $SU(3)^2$) or three (for $SU(3)^3$) anomalous PQ symmetries with alternative charge assignments unbroken, as discussed in Appendix \ref{app:ALP}. The two-site theory contains $\det\phi_{23}$ and its phase, while the three-site theory contains both $\det\phi_{12}$ and $\det\phi_{23}$ and their phases, together with products of these determinants and the PQ singlets at higher-dimensional level.  An ultraviolet completion of the quality mechanism should impose a gauge or discrete gauge symmetry that forbids all low-dimensional PQ-breaking operators involving the scalar singlets, including combinations between these and the deconstruction scalars. 

The fermion completion introduces a second class of possible effects. The phase entering a UV instanton is not the bare $\theta_i$ alone, but the invariant combination involving the determinants of the coloured-fermion mass matrices and the spurions used to close the zero modes. Complex vector-like masses, link Yukawa couplings and higher-dimensional flavour operators therefore have to be included when identifying the physical strong phases. If all these interactions preserve the PQ symmetries, perturbative loops cannot generate a potential that explicitly breaks them. By contrast, an additional heavy interaction that explicitly breaks a PQ symmetry can generate new harmonics through threshold corrections or a Coleman--Weinberg potential. PQ-preserving interactions can also provide different ways of saturating the zero modes of a given instanton, which can yield amplitudes with a relative CP-violating phase. In \cref{app:yukawa_texture_quality}, we show how a small $SU(3)_2$ instanton can resolve the exchange of the vector-like quarks responsible for CKM mixing, shifting the phase of the amplitude of the charm site relative to QCD.

There is also a constraint beyond the usual $\bar\theta_{\rm QCD}$ projection. Explicit breaking leaves residual components of $\delta\bm\vartheta$ orthogonal to $\bm n$ (one in the two-site theory, two in the three-site theory). In the deconstructed theory, these phases multiply operators containing one or more colorons. After the colorons and vector-like quarks are
integrated out they can induce quark (chromo-)electric dipoles and the Weinberg three-gluon operator. The strong-CP quality condition is $|\bm n^T\delta\bm\vartheta|<10^{-10}$, while phenomenological viability also requires the independent coloron projections to satisfy the neutron-EDM bounds obtained from explicit threshold matching. They are not captured by $\bar\theta_{\rm ind}$ and cannot in general be removed by making a
single linear combination of axions high quality.

\subsection{PQ-preserving CP violation}
\label{sec:two_site_heavy_quality}

There is a further effect which is conceptually distinct from the explicit PQ breaking in Eq.~\eqref{eq:quality_bad_potential}. Higher-dimensional interactions may preserve all the PQ symmetries and nevertheless introduce new CP-odd or flavour-violating spurions into the dynamics that generates the axion potential~\cite{Valenti:2022tsc,Bedi:2022qrd}. This is sometimes referred to as the \emph{heavy-axion quality problem}. The same small instantons that increase the axion masses are then sensitive to these spurions, and the minimum of their potential need no longer coincide with the CP-conserving point. Unlike explicit PQ breaking, generic CP-odd coefficients for these PQ-preserving operators are not required by the argument against exact global symmetries in quantum gravity. Their values depend on the UV completion, although they can also be generated by ordinary heavy particles in the flavour or PQ sector.

Using the angular variables of
\cref{eq:quality_hessian}, their leading contribution is
\begin{equation}
 \delta V_{\rm CP}
 =\sum_I\epsilon_I^4\sin(\bm q_I^T\bm\vartheta)
 +\epsilon_{\rm QCD}^4\sin(\bm n^T\bm\vartheta),
 \label{eq:quality_CP_potential}
\end{equation}
where the last term describes
an additional infrared QCD contribution. At linear order, the induced QCD angle is
\begin{equation}
 \bar\theta_{\rm ind}^{\rm CP}
 =-\bm n^T\bm K^{-1}\sum_I\epsilon_I^4\bm q_I
 -D^{-2}\frac{\epsilon_{\rm QCD}^4}{\chi_{\rm QCD}},
 \qquad
 D^{-2}=\chi_{\rm QCD}\bm n^T\bm K^{-1}\bm n .
 \label{eq:quality_CP_master}
\end{equation}
For simultaneous breaking with one instanton sector per site, the induced angle becomes
\begin{equation}
 \bar\theta_{\rm ind}^{\rm CP}
 =-(1-D^{-2})\sum_I\frac{\epsilon_I^4}{\chi_I}
 -D^{-2}\frac{\epsilon_{\rm QCD}^4}{\chi_{\rm QCD}}.
 \label{eq:quality_CP_displacement}
\end{equation}
For the $SU(3)^2$ case, for example, this takes the form
\begin{equation}
\bar\theta_{\rm ind}^{\rm CP}
=-\frac{\chi_3\epsilon_{12}^4+\chi_{12}\epsilon_3^4}
{\chi_{12}\chi_3+\chi_{\rm QCD}(\chi_{12}+\chi_3)}
=-(1-D^{-2})
\left(\frac{\epsilon_{12}^4}{\chi_{12}}
+\frac{\epsilon_3^4}{\chi_3}\right).
\end{equation}
Thus, when $D\simeq1$, QCD suppresses the induced angle even
though the individual UV angles shift. The collectively displaced
regime $D\gg1$ has no such suppression.
For hierarchical breaking, one instead uses
\cref{eq:quality_CP_master}, including the intermediate sector
with $\bm q_{12}=(1,1,0)^T$.

\begin{figure}
    \centering
    \begin{tikzpicture}[baseline=(I.base)]
\begin{feynman}
  \draw[fermion] (0.4,0) arc[start angle=180, end angle=0, radius=1.2];
  \draw[fermion] (0.4,0) arc[start angle=-180, end angle=0, radius=1.2];
  \node at (1.6, 1.52) {$q_r$};
  \node at (1.6,-1.52) {$q_s$};
  \vertex[circle, draw, fill=gray!25, minimum size=1.35cm, inner sep=0pt, font=\scriptsize]
    (I) at (0,0) {$SU(3)_I$};
  \vertex[square dot, label={right:$\dfrac{\widehat C^A_{rs,I}}{\Lambda_{F,I}^2}$}] (O) at (2.8,0) {};
  \diagram*{
    (O) -- [fermion, bend right=22] (I),
    (O) -- [fermion, bend left=22] (I),
  };
\end{feynman}
\end{tikzpicture} $\quad$
    \begin{tikzpicture}[baseline=(I.base)]
\begin{feynman}
  \draw[fermion] (45:0.55)  arc[start angle=225, end angle=45,   radius=0.85];
  \draw[fermion] (45:2.25)  arc[start angle=45,  end angle=-135, radius=0.85];
  \draw[fermion] (-45:0.55) arc[start angle=135, end angle=315,  radius=0.85];
  \draw[fermion] (-45:2.25) arc[start angle=-45, end angle=135,  radius=0.85];
  \node at (0.20, 1.85) {$q_r$};
  \node at (0.20,-1.85) {$q_s$};
  \draw[scalar] (45:2.25) arc[start angle=45, end angle=-45, radius=2.25];
  \node at (2.60,0) {$H$};
  \vertex[circle, draw, fill=gray!25, minimum size=1.35cm, inner sep=0pt, font=\scriptsize]
    (I) at (0,0) {$SU(3)_I$};
  \vertex[dot, label={above right:$y_r$}] (yr) at (45:2.25) {};
  \vertex[dot, label={below right:$y_s$}] (ys) at (-45:2.25) {};
  \vertex[crossed dot, label={left:$\dfrac{c_{\tilde{G},I}}{\Lambda_{\tilde{G},I}^2}$}] (W) at (-2.6,0) {};
  \diagram*{
    (I) -- [gluon] (W),
    (I) -- [gluon, bend left=45] (W),
    (I) -- [gluon, bend right=45] (W),
  };
\end{feynman}
\end{tikzpicture}
    \caption{Instanton contributions of $SU(3)_I$ with a CP-violating operator insertion, see \cref{eq:quality_CP_insertions}. \textit{Left}. A chirality-changing four-quark operator closes the zero modes of $q_r$ and $q_s$, replacing the Higgs loop with $y_r y_s$. \textit{Right}. The zero modes are closed by Yukawa insertions and the CP-odd triple gluonic operator attaches to the instanton gauge field. 
    }
    \label{fig:quality_CP_insertions}
\end{figure}
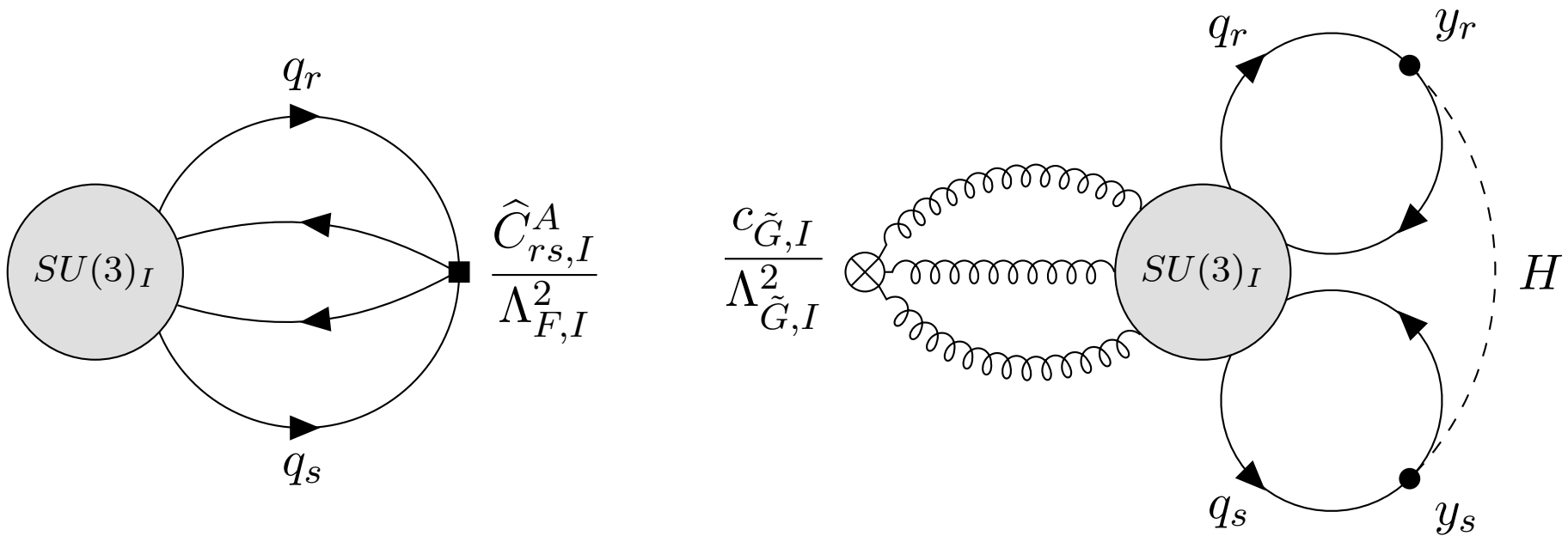

The coefficients $\epsilon_I^4$ can be calculated using the same
instanton measure that determines the susceptibilities~\cite{Bedi:2022qrd,Bedi:2024wqg}:
\begin{equation}
 \chi_I=\int_0^\infty d\rho\,w_I(\rho),
 \qquad
 \langle\rho^{-2}\rangle_I
 =\frac{\int_0^\infty d\rho\,w_I(\rho)\rho^{-2}}{\chi_I}.
 \label{eq:quality_rho_moment}
\end{equation}
Here we consider the CP-odd three-gluon operator,
\begin{equation}
\Delta\mathcal L_W
=\sum_{I=12,3}\frac{c_{\tilde{G},I}}{\Lambda_{\tilde{G},I}^2}
f^{abc}\widetilde G^a_{I,\mu}{}^\nu
G^b_{I,\nu}{}^\rho G^c_{I,\rho}{}^\mu,
\label{eq:weinberg_gluon_operator}
\end{equation}
which is a $SU(3)_I$ generalisation of the triple-gluonic SMEFT operator $Q_{\tilde{G}}$. We also consider chirality-changing four-quark operators,
\begin{equation}
\Delta\mathcal L_F=
\sum_{I,r,s,A}\frac{C^A_{rs,I}}{\Lambda_{F,I}^2}
Q^A_{quqd,rs,I}+\mathrm{h.c.}\,,
\qquad
\widehat C^A_{rs,I}\equiv\operatorname{Im}C^A_{rs,I}\,,
\label{eq:four_fermion_CPvio}
\end{equation}
where $r,s$ denote the relevant quark flavours and $A$ labels the singlet and octet colour contractions. The leading insertions then give
\begin{align}
 \epsilon_{\tilde{G},I}^4
 =\chi_I\frac{384\pi^2}{5g_I^3}
 \frac{c_{\tilde{G},I}}{\Lambda_{\tilde{G},I}^2}
 \langle\rho^{-2}\rangle_I, \quad 
 \epsilon_{F,I}^{4,rs,A}
 =\chi_I\frac{12[1+\delta_{j(r),j(s)}]}{5(F_I/2+1)}
 \kappa^A_{rs}\frac{\widehat C^A_{rs,I}}{y_ry_s}
 \frac{\langle\rho^{-2}\rangle_I}{\Lambda_{F,I}^2},
 \label{eq:quality_CP_insertions}
\end{align}
with $\epsilon_I^4=\epsilon_{\tilde{G},I}^4
+\sum_{rs,A}\epsilon_{F,I}^{4,rs,A}$, while $F_I$ counts chiral Dirac flavours, $j(r)$ labels the generation, and $\kappa^A_{rs}$ accounts for
the colour and spin contraction. Notice that the description in terms of local operators is valid when the particles generating
these interactions are sufficiently heavy compared with the inverse
sizes of the instantons dominating the integrals. Otherwise, their
dynamics must be included explicitly in the instanton calculation. 
Neglecting RG improvement allows one to obtain an analytic formula,
$w_I(\rho)\propto\rho^{b_{0,I}+n_{m,I}-5}
e^{-4\pi^2V_I^2\rho^2}$, which yields
\begin{equation}
 \langle\rho^{-2}\rangle_I
 \simeq\frac{8\pi^2V_I^2}{b_{0,I}+n_{m,I}-6},
 \qquad b_{0,I}+n_{m,I}>6,
 \label{eq:quality_rho_analytic}
\end{equation}
where $V_I$ and $n_{m,I}$ are defined in
\cref{app:susceptibility}. 

The coupled axion dynamics therefore explains why a heavy axion
need not spoil the strong-CP solution even if operators of this kind are present: when $D\simeq1$, the axions can compensate the shifted UV instanton minima, suppressing their contribution to $\bar\theta_{\rm ind}$. This protection does not extend to all sources of observable CP violation. Infrared contributions can still shift the QCD minimum, and the CP-odd operators can also generate EDMs directly. A viable model must therefore satisfy both $|\bar\theta_{\rm ind}|\lesssim10^{-10}$ and the experimental bounds on these additional EDM contributions.

In conclusion, as discussed in Section \ref{sec:quality_dec_3}, the regions of parameter space that contain a QCD-like axion suffer the usual PQ-breaking quality problem, while the presence of the non-standard partners neither ameliorates nor worsens this quality problem. The remaining regions of parameter space are those of collective displacement, where all axions receive masses by UV instantons larger than $\LambdaQCD$. These ameliorate the PQ-breaking quality problem suggested by quantum gravity, but increase sensitivity to PQ-preserving sources of CP violation in the UV. In either case, our results show that one needs care to preserve the strong CP solution when building UV completions of the flavour deconstruction of QCD.

\subsection{Quality problem from the Yukawa texture}

\label{app:yukawa_texture_quality}

The flavour structure responsible for quark mixing can also affect the alignment of the axion potential. When the colour groups break to diagonal QCD, gauge matching fixes $\theta_{\rm QCD}=\sum_i\theta_i$. For the physical angles, this relation further requires the phase of $\det(Y_uY_d)$ to coincide with the sum of the quark phases entering the individual small-instanton amplitudes. The distinction arises because a QCD instanton couples to all quark families, whereas an instanton of a given $SU(3)_i$ couples only to the fermions charged under that group. Complex flavour couplings can therefore shift the relative minima of the instanton potentials even when all interactions preserve the PQ symmetries. A related effect from flavour-dependent threshold corrections was discussed in Ref.~\cite{Agrawal:2017evu}.

\subsubsection*{EFT analysis}
Consider a product of $N$ colour groups and denote by $I$ any diagonal subgroup that appears in the breaking sequence, including QCD itself. Writing $i\in I$ for its constituent UV sites, we define
\begin{equation}
  \Delta_I \equiv \bar\theta_I-\sum_{i\in I}\bar\theta_i
  = \left(\theta_I-\sum_{i\in I}\theta_i\right)
+\arg\mathcal A_I-\sum_{i\in I}\arg\mathcal A_i =\arg\!\left(\frac{\mathcal A_I}{\prod_{i\in I}\mathcal A_i}\right).
  \label{eq:texture_phase_general}
\end{equation}
Here we write the instanton amplitude for group $I$ as $e^{i\theta_I}\mathcal A_I$, so that its contribution to the vacuum energy depends on the angle $\bar\theta_I=\theta_I+\arg\mathcal A_I$. When we integrate out a heavy quark, its phase is absorbed into the matched gauge angle, leaving $\bar\theta_I$ unchanged. For nonzero amplitudes, Eq.~\eqref{eq:texture_phase_general} therefore compares physical phases and is invariant under quark rephasings. For an elementary site the two phases coincide by definition, giving $\Delta_i=0$.

At leading order, when the fermion zero modes are closed by local Yukawa insertions, this parametrisation has a simple expression in the site basis. Let $Y_q^{(I)}$ denote the block of $Y_q$ whose left- and right-handed quarks belong to $I$, with $Y_q^{(\rm QCD)}=Y_q$. After accounting for the heavy mass phases, the light-quark contribution is
\begin{equation}
  \Delta_I^{(Y)}
  =\sum_{q=u,d}\arg\!\left[
     \frac{\det Y_q^{(I)}}{\prod_{i\in I}\det Y_q^{(i)}}\right].
  \label{eq:texture_phase_yukawa}
\end{equation}
At this order, alignment holds if and only if the product of the up- and down-sector determinant ratios in Eq.~\eqref{eq:texture_phase_yukawa} is real and positive for every diagonal subgroup $I$ in the breaking sequence. The two phases may therefore cancel, irrespective of how the CKM mixing is distributed between $Y_u$ and $Y_d$. To see what this condition implies for a texture, consider the breaking $SU(3)_1\times SU(3)_2\to SU(3)_{12}$, with one family per site. In either charge sector the determinant ratio is
\begin{equation}
  \frac{\det Y_q^{(12)}}{Y^q_{11}Y^q_{22}}
  =1-\frac{Y^q_{12}Y^q_{21}}{Y^q_{11}Y^q_{22}} .
\end{equation}
Both off-diagonal entries can be nonzero without introducing a phase,
for instance if the fraction on the right is real and smaller than one. A simpler possibility is $Y^q_{21}=0$, in which case $Y^q_{12}$ may carry an arbitrary phase. This observation extends to any number of sites: block-triangular Yukawa matrices have factorised determinants. They therefore allow for tree-level alignment while their off-diagonal entries generate the observed mixing angles and CKM phase.

This is precisely the texture realised in the UV completions of \cref{sec:UV_completions}. The vector-like up-type quarks couple through the bifundamental fields in one direction in site space. Integrating them out therefore generates the upper off-diagonal entries of $Y_u$, while $Y_d$ remains diagonal. For partial deconstruction, \cref{eq:uv_minimal_two_site} gives $\det Y_u=(\det Y_u^{(12)})y_t$. For complete deconstruction, \cref{eq:uv_minimal_three_site} gives $\det Y_u^{(12)}=y_u y_c$ and $\det Y_u=y_u y_c y_t$, so the determinant factorises also at the intermediate step. Thus each determinant ratio in Eq.~\eqref{eq:texture_phase_yukawa} is unity at tree level. 

It is then natural to ask whether this alignment is stable under radiative corrections. In the effective theory below the flavour-messenger thresholds, the flavour spurions $Y_uY_u^\dagger Y_u$ and
$Y_dY_d^\dagger Y_u$ transform in the same way as $Y_u$. Consequently, the entries below the diagonal that vanish at tree level can be generated at one loop. Explicitly, for upper-triangular $Y_u$ and diagonal $Y_d$, writing $Y_{ij}=(Y_u)_{ij}$, we have
\begin{equation}
 (Y_uY_u^\dagger Y_u)_{21}=Y_{11}\big(Y_{22}Y_{12}^*+Y_{23}Y_{13}^*\big).
\end{equation}
The factor of $Y_{11}$ follows from the chiral symmetry of $u_{1R}$ when its Yukawa coupling vanishes. To determine whether the generated entry shifts an instanton phase, we must follow the determinant of the entire block entering that amplitude.

For general $Y_u$ and $Y_d$, we define $H_q=Y_qY_q^\dagger$. Keeping the link vevs as background fields, the flavour-dependent one-loop light-quark Yukawa running is~\cite{Agrawal:2017evu}
\begin{equation}
 16\pi^2 \dv{Y_u}{\ln \mu}=\frac32(H_u-H_d)Y_u+\cdots,\qquad16\pi^2\dv{Y_d}{\ln\mu}=\frac32(H_d-H_u)Y_d+\cdots ,
 \label{eq:texture_yukawa_running}
\end{equation}
where terms proportional to one $Y_q$ with real flavour-universal coefficients do not affect its determinant phases. Keeping the quark fields in the site basis as the scale varies, we can therefore obtain the running of $\Delta_I^{(Y)}$ by differentiating the determinant phases in \cref{eq:texture_phase_yukawa}.
\begin{equation}
 \frac{\mathrm d\Delta_I^{(Y)}}{\mathrm d\ln\mu}=\sum_{q=u,d}\left(\omega_q^{(I)}-\sum_{i\in I}\omega_q^{(i)}\right), \qquad\omega_q^{(I)}=\operatorname{Im}\operatorname{Tr}\big[(Y_q^{(I)})^{-1}\left(\dv{Y_q^{(I)}}{\ln\mu}\right)\big].
 \label{eq:texture_phase_running}
\end{equation}
To evaluate the running for a given site, we first compute the matrix products in \cref{eq:texture_yukawa_running} with all families included and then select the entries belonging to $I$. For the full up-quark matrix, the trace reduces to that of $H_u-H_d$, which is real. The same argument applies to the down sector, so both full determinant phases are unchanged at this order. An individual site, however, can receive loop contributions from quarks on other sites. These can shift the phase of its determinant.

For partial deconstruction, the up and charm quarks share the same colour site, so the $SU(3)_{12}$ instanton probes $\det Y_u^{(12)}=Y_{11}Y_{22}-Y_{12}Y_{21}$. We choose a basis for the right-handed up quarks on this site in which $Y_{21}=0$ at tree level. Differentiating the determinant before evaluating it on this texture gives
\begin{equation}
 \dv{\arg\det Y_u^{(12)}}{\ln\mu}
 =\operatorname{Im}\!\left[
   \frac{1}{Y_{11}}\dv{Y_{11}}{\ln\mu}
  +\frac{1}{Y_{22}}\dv{Y_{22}}{\ln\mu}
  -\frac{Y_{12}}{Y_{11}Y_{22}}\dv{Y_{21}}{\ln\mu}
 \right].
 \label{eq:texture_partial_cancellation}
\end{equation}
The first term is real. For the other two, \cref{eq:texture_yukawa_running} gives
\begin{equation}
 \operatorname{Im}\!\left(\frac{1}{Y_{22}}\dv{Y_{22}}{\ln\mu}\right)
 =\operatorname{Im}\!\left(\frac{Y_{12}}{Y_{11}Y_{22}}\dv{Y_{21}}{\ln\mu}\right)
 =\frac{3}{32\pi^2}\operatorname{Im}\!\left(
   \frac{Y_{12}Y_{23}Y_{13}^*}{Y_{22}}\right).
 \label{eq:running_Y22_two_sites}
\end{equation}
Thus the phase acquired by $Y_{22}$ cancels against the contribution from the newly generated $Y_{21}$ in the $SU(3)_{12}$ determinant. This running preserves alignment in the partially deconstructed model. In complete deconstruction the charm quark has its own colour site, and the up-type zero modes of an $SU(3)_2$ instanton are closed by $Y_{22}$ alone. Its phase therefore runs as in \cref{eq:running_Y22_two_sites}. In sequential breaking the elementary $SU(3)_2$ and the intermediate $SU(3)_{12}$ probe the single entry and the two-family determinant, respectively.

For the three-site texture of \cref{eq:uv_minimal_three_site}, the only diagonal Yukawa phase with nonzero running at this order is that of the charm site,
\begin{equation}
  \left.\dv{\arg Y_{22}}{\ln\mu}\right|_Y
  =\frac{3}{32\pi^2}\,
    \operatorname{Im}\!\left(\frac{Y_{12}Y_{23}Y_{13}^*}{Y_{22}}\right).
    \label{eq:running_Y22}
\end{equation}
The charm phase is singled out by the upper-triangular texture of \cref{eq:uv_minimal_three_site}. Since $Y_{11}$ is the only nonzero entry in the first column and $Y_{33}$ the only one in the last row, their one-loop corrections are proportional to the respective entries with real coefficients. The correction to $Y_{22}$, however, also contains $Y_{23}Y_{13}^*Y_{12}$, whose phase can differ from that of $Y_{22}$.

To relate this running to the observed CKM phase, in the basis where $Y_d$ is diagonal, we note that the shortest product that is invariant and can have an imaginary part involves all three families, in the sequence $1\to2\to3\to1$. In the product $(H_u)_{12}(H_u)_{23}(H_u)_{31}$ the three phase differences sum to zero, while complex conjugation reverses the sign of its imaginary part.

This gives a direct connection to the Jarlskog invariant. Using $H_u=V_{\rm CKM}^\dagger\operatorname{diag} (y_u^2,y_c^2,y_t^2)V_{\rm CKM}$, unitarity gives
\begin{equation}
 \operatorname{Im}\!\big[(H_u)_{12}(H_u)_{23}(H_u)_{31}\big]
 =J_{\rm CKM}(y_u^2-y_c^2)(y_u^2-y_t^2)(y_c^2-y_t^2),
 \label{eq:texture_jarlskog}
\end{equation}
where $J_{\rm CKM}=\operatorname{Im}(V_{ud}V_{cs}V_{us}^*V_{cd}^*)$
and $y_u,y_c,y_t$ are the positive Yukawa eigenvalues.
For the observed, nondegenerate quark masses, a nonzero $J_{\rm CKM}$
therefore requires an imaginary part in this product.

For our upper-triangular texture, we obtain 
\begin{equation}
 (H_u)_{12}(H_u)_{23}(H_u)_{31}
 =|Y_{33}|^2\left(Y_{12}Y_{22}^*Y_{23}Y_{13}^*
                   +|Y_{13}Y_{23}|^2\right),
    \label{eq:product_Hs}
\end{equation}
where only the first term in parentheses can have an imaginary part. Dividing that term by $|Y_{22}|^2$ gives precisely $Y_{12}Y_{23}Y_{13}^*/Y_{22}$, the combination entering the charm-site running above. Thus, for this texture, setting its imaginary part to zero would also set $J_{\rm CKM}=0$. If the first two families share a site, the same correction cancels in the phase of their block determinant. Whether the running induces a nonzero physical mismatch in the three-site theory also depends on the finite threshold corrections to the amplitudes in \cref{eq:texture_phase_general}.

To turn this running into an estimate of the mismatch, we need the two scales between which it acts. The upper one is the scale at which the texture is defined. The entries below the diagonal vanish where the off-diagonal operators are generated, that is, at the flavour-messenger threshold $M_F\equiv\min(M_{12},M_{23})$, and tree-level matching gives $\Delta^{(Y)}_I=0$ there. The lower one is set by the instanton. The QCD amplitude depends on $\arg\det(Y_uY_d)$, which does not run at this order, so the evolution below the deconstruction scale plays no role. An instanton of $SU(3)_2$ of size $\rho$ instead closes its fermion zero modes with $Y_{22}$ evaluated at $\mu\simeq1/\rho$. The running between $M_F$ and $1/\rho$ therefore leaves $\bar\theta_{\rm QCD}$ unchanged, but modifies the part of it that is carried by the charm site and relaxed by the second axion. Integrating \cref{eq:running_Y22},
\begin{equation}
 \Delta_{\rm QCD}
 =-\Big\langle \arg Y_{22}\big|_{1/\rho}-\arg Y_{22}\big|_{M_F}\Big\rangle_2
 =\frac{3}{32\pi^2}\,
  \mathrm{Im}\!\left(\frac{Y_{12}Y_{23}Y_{13}^*}{Y_{22}}\right)
  \big\langle\ln(M_F\rho)\big\rangle_2 ,
 \label{eq:texture_running_mismatch}
\end{equation}
where $\langle\cdot\rangle_2$ is the average over the sizes of the $SU(3)_2$ instantons, as in \cref{eq:quality_rho_moment}. Combining \cref{eq:product_Hs,eq:texture_jarlskog} at leading order in the mixing angles gives $\mathrm{Im}(Y_{12}Y_{23}Y_{13}^*/Y_{22})\simeq-y_t^2J_{\rm CKM}$, so that
\begin{equation}
 \Delta_{\rm QCD}
 \simeq-\frac{3}{32\pi^2}\,y_t^2J_{\rm CKM}\,\big\langle\ln(M_F\rho)\big\rangle_2
 \simeq-1.3\times10^{-7}\,\big\langle\ln(M_F\rho)\big\rangle_2 ,
 \label{eq:texture_running_number}
\end{equation}
for $y_t^2J_{\rm CKM}\simeq1.4\times10^{-5}$ at $10^{7}$~GeV.

\Cref{eq:texture_running_mismatch} treats the off-diagonal entries of $Y_u$ as fixed local couplings between the two scales, which requires the operators that generate them to be local at the instanton scale, $M_F>1/\rho$. If instead $M_F<1/\rho$, the instanton resolves the flavour messengers, the running is absent, and the alignment is determined entirely by the ultraviolet completion. The integrand of \cref{eq:chi_instanton_master} gives $1/\rho\simeq4\,v$ for the $SU(3)_2$ instantons for simultaneous breaking and $1/\rho\simeq3\,v_{12}$ for hierarchical breaking, while $V_{cb}$ fixes $M_{23}\simeq25\,c_{23}\,v_{23}$ in \cref{eq:complete_Yukawas_effective}. Hierarchical breaking therefore has no running, since $M_{23}$ lies well below $1/\rho\simeq3\times10^{3}\,v_{23}$ for any perturbative $c_{23}$. For simultaneous breaking the running is present, but $M_F\leq M_{23}$ exceeds $1/\rho$ by at most a factor of a few, and $\langle\ln(M_F\rho)\rangle_2$ is of order one.

A logarithm of order one does not dominate over the finite terms that accompany it. The one-loop matching at $M_F$ generically carries the same loop factor and the same combination of Yukawa couplings as \cref{eq:texture_running_mismatch}, with a number of order one in place of the logarithm. Equivalently, moving either end of the running by a factor of two changes $\Delta_{\rm QCD}$ by an amount comparable to \cref{eq:texture_running_number} itself. These threshold corrections must therefore be included, and \cref{eq:texture_running_number} should be read as the natural size of the one-loop mismatch, $|\Delta_{\rm QCD}|\sim10^{-7}$, not as a prediction of its value or sign.

The mismatch enters the axion potential as a relative offset between the cosines. In the variables of \cref{eq:quality_good_potential}, where the minima of the elementary-site potentials lie at $\bm\vartheta=0$, each composite sector is displaced by its own $\Delta_I$,
\begin{equation}
 V_0\to-\chi_{\rm QCD}\cos\!\big(\bm n^T\bm\vartheta+\Delta_{\rm QCD}\big)
 -\sum_I\chi_I\cos\!\big(\bm q_I^T\bm\vartheta+\Delta_I\big),
 \label{eq:texture_offset_potential}
\end{equation}
with $\Delta_i=0$ for the elementary sites. To first order this is the perturbation of \cref{eq:quality_CP_potential} with $\epsilon_I^4=\chi_I\Delta_I$ and $\epsilon_{\rm QCD}^4=\chi_{\rm QCD}\Delta_{\rm QCD}$. The physical QCD angle is now the argument of the first cosine at the minimum, $\bm n^T\delta\bm\vartheta+\Delta_{\rm QCD}$, and \cref{eq:quality_CP_master} gives
\begin{equation}
 \bar\theta_{\rm ind}
 =\big(1-D^{-2}\big)\,\Delta_{\rm QCD}
 -\sum_{I\neq{\rm QCD}}\chi_I\,\Delta_I\;\bm n^T\bm K^{-1}\bm q_I ,
 \label{eq:texture_theta_ind}
\end{equation}
where the sum runs over the intermediate sectors. For simultaneous breaking only the first term is present.

As for the operators of \cref{sec:two_site_heavy_quality}, the outcome depends on the axion spectrum. With a QCD-like axion, $1-D^{-2}\simeq\chi_{\rm min}/\chi_{\rm QCD}$, where $\chi_{\rm min}$ is the smallest UV susceptibility, and the mismatch is relaxed: the lightest axion still sits at the minimum of the QCD potential, while the heavier ones absorb the offset. In the collectively displaced regime each axion follows its own site and $\bar\theta_{\rm ind}\to\Delta_{\rm QCD}$. With $|\Delta_{\rm QCD}|\sim10^{-7}$, the neutron EDM bound then requires $1-D^{-2}\lesssim10^{-3}$. Unlike those operators, this contribution is not suppressed by a heavy scale. It depends on the deconstruction scale only through the logarithm and the running of $y_t$, and its size is set by the top Yukawa coupling because the mixing originates in the up sector. These conclusions hold barring a cancellation against the threshold corrections at $M_F$, which the effective theory does not fix.

If $M_2$ lies below the scale $1/\rho$ of a charm-site instanton, the messenger is still dynamical at that scale. The light-Yukawa logarithm in \cref{eq:texture_running_mismatch} is then absent for that instanton. If this hierarchy holds for the dominant instanton sizes, the averaged running contribution is suppressed. A finite phase can still arise from messenger exchange, as we discuss below. Alternatively, a UV completion could admit a left-right parity acting within each colour site. If the couplings and vevs respect this parity, the Yukawas satisfy $(Y_q)_{ij}=(Y_q)_{ji}^*$ and each site block has a real determinant. More generally, parity exchanges an instanton with its anti-instanton on the same site, so the matched amplitudes are real.

\subsubsection*{Contributions from UV completions}

A UV completion of the off-diagonal Yukawa entries introduces heavy vector-like quarks, with the phases in \cref{eq:texture_phase_yukawa} computed taking into account both the light and heavy quarks. Let us first show that these additional contributions do not generate a mismatch at tree level. Let $\mathcal M_q$ collect all Yukawa couplings and masses of the quarks of charge $q$ in the site basis, with the scalar link fields set to their vevs and the Higgs field factored out of the rows of the light doublets,
\begin{equation}
 \mathcal M_q=\begin{pmatrix}Y_q^{(0)}&\Lambda_q\\[2pt] \mu_q&M_q\end{pmatrix},
 \qquad
 \det\mathcal M_q=\det M_q\,\det\!\big(Y_q^{(0)}-\Lambda_qM_q^{-1}\mu_q\big).
 \label{eq:texture_uv_schur}
\end{equation}
Here $Y_q^{(0)}$ contains the renormalisable Yukawa couplings of the light quarks, $M_q$ the masses of the heavy quarks, and $\Lambda_q$ and $\mu_q$ the couplings between the two. The second determinant is that of the Yukawa matrix obtained by integrating out the heavy quarks at tree level, while the first carries the heavy mass phase absorbed in the matched gauge angle. Tree-level matching therefore reproduces \cref{eq:texture_phase_yukawa} with the matched Yukawa couplings, to all orders in $v_{ij}/M$. If, in addition, the link fields couple the sites in one direction only, $\mathcal M_q$ is block triangular in site space. Its determinant factorises into those of the site blocks, and $\Delta_I=0$ for every $I$, whether or not the heavy quarks of a site are active with respect to their instantons.

The completion of \cref{sec:UV_completions} is of this type. The PQ charges of \cref{tab:uv_two_panel} allow $\overline U_{iL}\phi_{ij}$ to couple to the right-handed quarks of site $j$, but forbid the couplings of $\overline U_{jL}\phi_{ij}^\dagger$ to those of site $i$. In the basis $(q_{iL},U_{iL})$ and $(u_{iR},U_{iR})$, the blocks of $\mathcal M_u$ within site $i$ and from site $i$ to site $j$ are
\begin{equation}
 \mathcal M_u^{(i)}=\begin{pmatrix}Y_{ii}&\lambda_i\\ 0&M_i\end{pmatrix},
 \qquad
 \mathcal M_u^{(i\to j)}=\frac{v_{ij}}{\sqrt2}\begin{pmatrix}0&0\\ \kappa_{ij}&\eta_{ij}\end{pmatrix},
 \qquad
 \mathcal M_u^{(j\to i)}=0,
 \label{eq:texture_uv_blocks}
\end{equation}
so that $\det\mathcal M_u=\prod_iY_{ii}M_i$. 

The partial deconstruction has the same structure, with a three-dimensional block for the light families. For three sites, \cref{eq:texture_uv_schur} gives the texture of \cref{eq:uv_minimal_three_site} with
\begin{equation}
 Y_{12}=-\frac{\lambda_1\kappa_{12}\,v_{12}}{\sqrt2\,M_1},\qquad
 Y_{23}=-\frac{\lambda_2\kappa_{23}\,v_{23}}{\sqrt2\,M_2},\qquad
 Y_{13}=\frac{\lambda_1\eta_{12}\kappa_{23}\,v_{12}v_{23}}{2M_1M_2}.
 \label{eq:texture_uv_matching}
\end{equation}
However, this implicitly treats every entry of $\mathcal M_q$ as a constant mass insertion, assuming that the exchange is local and described by operators of the type considered in \cref{sec:two_site_heavy_quality}, which are suppressed by powers of $1/(M\rho)$. While this is a valid treatment for QCD instantons, and for any instanton much larger than the Compton wavelength of the heavy quarks exchanged between sites, such a description fails when the particles that generate the operators are not heavy compared to the inverse size of the dominant instantons. This is precisely the case in the scenario of full deconstruction, as the flavour scales are now the masses of the vector-like quarks, $M_{12}=M_1$ and $M_{23}=M_2$.
\cref{eq:texture_uv_matching} together with the observed $V_{cb}$ and $V_{ub}$ requires
\begin{equation}
 M_2\simeq25\,|\lambda_2\kappa_{23}|\,v_{23},
 \qquad
 M_1\simeq \frac{1}{\sqrt{2}\left|V_{t d} / V_{t s}\right|}\left|\frac{\lambda_1 \eta_{12}}{\lambda_2}\right| v_{12} \simeq 3.4\left|\frac{\lambda_1 \eta_{12}}{\lambda_2}\right| v_{12} \,,
 \label{eq:texture_uv_masses}
\end{equation}
which have to be compared with $1/\rho\simeq4\,v$ and $1/\rho\simeq3\,v_{12}$ for the $SU(3)_2$ instantons in simultaneous and hierarchical breaking. In other words, this issue arises in this scenario because the instantons are generated at the scale corresponding to the mass of the vector-like quarks, and are therefore sensitive to the momentum-dependent correction generated from the exchange of these particles, which are not captured by the simple mass insertions described in \cref{app:susceptibility}.

The case of $SU(3)_2$ provides an illustrative example of how this effect arises and its impact on the PQ quality. In \cref{app:susceptibility}, the charm zero modes of an $SU(3)_2$ instanton are closed by Higgs exchange. In the fully deconstructed scenario, there are two ways to close the charm part of this amplitude: the Higgs can couple $c_L$ directly to $c_R$ through $Y_{22}\simeq y_c$, or it can couple $c_L$ to $U_{2R}$, which mixes with $c_R$ through exchange of $U_1$ because both right-handed fields couple to $U_{1L}$ through the bifundamental scalar $\phi_{12}$. In the vacuum, the link scalar $\phi_{12}$ has the same value everywhere. At low momentum, the mixing it induces between $c_R$ and $U_{2R}$ can therefore be absorbed into the normalisation of the right-handed fields, leaving the phase of the QCD determinant unchanged.

Now consider the same two contributions in the background of a small $SU(3)_2$ instanton. Since the link field carries $SU(3)_2$ colour, it responds to the instanton and varies across its core. This matters because the scalar enters the two contributions differently. The direct Higgs coupling connects $c_L$ to $c_R$ on site 2. In the indirect contribution, the Higgs couples $c_L$ to $U_{2R}$ on site 2, but the exchanged quark $U_1$ belongs to site 1. This contribution therefore uses the link field twice, once to connect $U_{2R}$ to $U_1$ and once to connect $U_1$ back to $c_R$. Because the link field varies within the instanton, the mixing with $U_1$ also varies with position. This changes the shape of the right-handed quark zero mode that couples to $U_1$ and hence the weight of the vector-like quark contribution when the zero modes are closed by Higgs exchange. Since the two contributions already carry a relative phase from the couplings responsible for CKM violation, changing their relative size can therefore shift the phase of their sum, even when the indirect contribution is smaller than the direct charm term. Therefore, although the vector-like quark interactions preserve PQ, the resulting phase shifts the value of the second axion preferred by $SU(3)_2$ instantons. If the other site potentials hold their axions close to their respective minima, these axions can only partly compensate the shift, leaving a residual $\bar\theta_{\rm QCD}$ in the vacuum.

For an $SU(3)_j$ instanton of size $\rho$, with $j=2,3$, the two contributions described above give a phase to the site amplitude
\begin{equation}
 \delta_j(\rho)=\beta_j(\rho)\,\mathcal J_j,\qquad
 \mathcal J_j\equiv\operatorname{Im}\!\left(
 \frac{\lambda_j\,\eta_{j-1,j}^*\,\kappa_{j-1,j}}{Y_{jj}}\right),
 \label{eq:texture_uv_phase}
\end{equation}
to first order in the messenger correction. Here $\mathcal J_j$ is invariant under quark rephasings, while the real coefficient $\beta_j(\rho)$ gives the weight of the heavy-quark exchange and includes both the classical link field and its fluctuations. For the charm site, \cref{eq:texture_uv_matching} relates this invariant to the CKM matrix,
\begin{equation}
 \mathcal J_2\,\frac{v_{12}^2}{2M_1^2}
 =\left|\frac{\lambda_2}{\lambda_1}\right|^2
 \operatorname{Im}\!\left(\frac{Y_{12}Y_{23}Y_{13}^*}
 {Y_{22}|Y_{23}|^2}\right)
 \simeq-\left|\frac{\lambda_2}{\lambda_1}\right|^2
 \frac{J_{\rm CKM}}{|V_{cb}|^2}.
 \label{eq:texture_uv_J2}
\end{equation}
The same combination of Yukawa couplings enters the running in
\cref{eq:running_Y22}, and $J_{\rm CKM}/|V_{cb}|^2\simeq1.8\times10^{-2}$.
For hierarchical breaking $M_2\rho\ll1$, so $U_2$ is active and we
average over the $SU(3)_2$ instanton sizes using
\cref{eq:chi_instanton_master}. For simultaneous breaking
$M_2\rho\simeq6\,|\lambda_2\kappa_{23}|$, so $U_2$ is heavy for
couplings of order one. At leading order we find\footnote{For
$M_1\rho\gg1$, the two limits of $2M_1^2\beta_2/v_{12}^2$ are
$1/3+2/(5x_{12})$ for $M_2\rho\ll1$ and
$[4/5+48/(35x_{12})]/(M_2\rho)^2$ for $M_2\rho\gg1$, with
$x_{12}=2\pi^2v_{12}^2\rho^2$. In the hierarchical benchmark
$\langle1/x_{12}\rangle_2=2/3$ from \cref{eq:quality_rho_analytic}.}
\begin{align}
 \langle\delta_2\rangle_2
 &\simeq-\frac35\,\frac{J_{\rm CKM}}{|V_{cb}|^2}
 \left|\frac{\lambda_2}{\lambda_1}\right|^2
 \simeq-1.1\times10^{-2}\left|\frac{\lambda_2}{\lambda_1}\right|^2
 &&\text{(hierarchical)},\label{eq:texture_uv_hierarchical}\\
 \delta_2(\rho)
 &\simeq-\frac{0.9\times10^{-3}}{|\lambda_1\kappa_{23}|^2}
 &&\text{(simultaneous, $1/\rho\simeq4v$)}.
 \label{eq:texture_uv_simultaneous}
\end{align}
There is no corresponding phase on the first site. On the third site $\lambda_3$ and $\eta_{23}$ are independent of the CKM matching, and $\mathcal J_3$ vanishes if either coupling is absent. The phase $\delta_3$ is also suppressed by $(M_3\rho)^{-2}$ for $M_3\rho\gg1$ at fixed couplings. In partial deconstruction this is the only such contribution, with $U_{12}$ in place of $U_2$.

The exchange leaves the phases of the QCD and intermediate $SU(3)_{12}$ amplitudes unchanged at this order. In the notation of \cref{eq:texture_phase_general}, the phases $\langle\delta_j\rangle_j$ are part of the angles $\bar\theta_j$ relaxed by the site axions, and the mismatch appears in the composite sectors,
\begin{equation}
 \Delta_{\rm QCD}=-\langle\delta_2\rangle_2-\langle\delta_3\rangle_3,
 \qquad \Delta_{12}=-\langle\delta_2\rangle_2,
 \label{eq:texture_uv_Delta}
\end{equation}
where $\Delta_{12}$ is present only for hierarchical breaking. These mismatches add to the running contribution of \cref{eq:texture_running_mismatch}.
Inserting the mismatch into \cref{eq:texture_theta_ind} gives
\begin{equation}
 \bar\theta_{\rm ind}=-\big(1-D^{-2}\big)
 \left[\frac{\chi_\parallel}{\chi_\parallel+\chi_{12}}\,
 \langle\delta_2\rangle_2+\langle\delta_3\rangle_3\right],
 \qquad \chi_\parallel\equiv\frac{\chi_1\chi_2}{\chi_1+\chi_2},
 \label{eq:texture_uv_theta}
\end{equation}
with $\chi_{12}=0$ for simultaneous breaking. The finite charm-site phase arises from tree-level exchange of heavy quarks. For simultaneous breaking and couplings of order one, it is about four orders of magnitude larger than the running contribution of
\cref{eq:texture_running_number}. Barring a cancellation between the two site contributions, the neutron EDM bound requires
\begin{equation}
 1-D^{-2}\lesssim10^{-7}|\lambda_1\kappa_{23}|^2,\qquad
 \big(1-D^{-2}\big)\frac{\chi_\parallel}{\chi_\parallel+\chi_{12}}
 \lesssim10^{-8}\left|\frac{\lambda_1}{\lambda_2}\right|^2
 \label{eq:texture_uv_bound}
\end{equation}
for simultaneous and hierarchical breaking, respectively.

A QCD-like axion can adjust to compensate the shift. When the site controlling this response is weak, the first condition reads $\chi_{\rm min}\lesssim10^{-7}|\lambda_1\kappa_{23}|^2\chi_{\rm QCD}$. In the collectively displaced regime of \cref{sec:Displacement}, the site potentials hold the axions close to their respective minima and $1-D^{-2}$ is of order one. For simultaneous breaking the bound then fails for couplings of order one. Even for $|\lambda_1\kappa_{23}|=4\pi$, the two site contributions would have to cancel to about one part in $10^5$. For hierarchical breaking, the charm contribution requires $\chi_\parallel/(\chi_\parallel+\chi_{12}) \lesssim10^{-8}$. These conclusions are specific to the completion of \cref{sec:UV_completions}, in which the right-handed quarks of a site mix with a heavy quark of the neighbouring one.

A different limit arises when both flavour messengers are light compared with $1/\rho$. Resolving $U_2$ alone removes the light-Yukawa logarithm of \cref{eq:texture_running_mismatch} at that size, while exchange of $U_1$ can still generate a finite phase. To keep the observed mixing fixed, consider the rescaling $(M_i,\kappa_{ij},\eta_{ij})\to \epsilon(M_i,\kappa_{ij},\eta_{ij})$ at fixed $\lambda_i$ and link vevs. The three Yukawa entries in \cref{eq:texture_uv_matching} remain fixed, while $\mathcal J_2\propto\epsilon^2$. At Euclidean momentum $p$, the $U_1$ propagator supplies a factor $M_1^2/(p^2+M_1^2)$ relative to its zero-momentum value. If $p\sim1/\rho$ dominates the exchange,
\cref{eq:texture_uv_J2} gives, for $M_1\rho\ll1$,
\begin{equation}
 |\delta_2(\rho)|\sim\left|\frac{\lambda_2}{\lambda_1}\right|^2
 \frac{|J_{\rm CKM}|}{|V_{cb}|^2}\,|C_2(\rho)|\,(M_1\rho)^2,
 \label{eq:texture_uv_light_scaling}
\end{equation}
where $C_2$ is a dimensionless overlap, up to possible logarithms. For illustration, with simultaneous breaking, $D\gg1$, $|\lambda_2/\lambda_1|=1$ and a negligible third-site phase, the neutron EDM bound requires $M_1\rho\lesssim7\times10^{-5}$ for $|C_2|\simeq1$. Thus, at large flavour deconstruction scales required for a sizeable collective displacement, lowering the heavy-quark mass $M_1$ provides a simple solution to satisfy the neutron EDM bound.

\section{UV completion: scalar potential, PQ charges and fermion couplings} \label{app:ALP}

The minimal UV completion of Sec.~\ref{sec:UV_completions} contains one complex PQ singlet for each colour factor and one bifundamental for each link, along with a simple choice of PQ charges. Here we discuss that this choice of PQ charges is not unique, and that there are other options that retain the Yukawa structure of Eq.~\eqref{eq:uv_minimal_lagrangian} and the corresponding flavour-PQ connection from generating small CKM mixing, but affect the scalar potential and the mass of extra angular mode originating from the bifundamental fields.

\paragraph{Minimal PQ charges.}
We first consider $SU(3)_{12}\times SU(3)_3$, with the minimal charge assignments of Sec.~\ref{sec:UV_completions}. 
Neglecting terms involving the light electroweak Higgs doublet that are not relevant for our discussion, the scalar potential is
\begin{equation}
\begin{aligned}
V_0 ={}&
\sum_{i=12,3}
\left(m_i^2|\Phi_i|^2+\lambda_i|\Phi_i|^4\right)
+\lambda_{12,3}|\Phi_{12}|^2|\Phi_3|^2+m_{\phi_{23}}^2\operatorname{Tr}(\phi_{23}^\dagger\phi_{23})
+\lambda_{\phi 1}
\left[\operatorname{Tr}(\phi_{23}^\dagger\phi_{23})\right]^2\\
&+\lambda_{\phi 2}
\operatorname{Tr}\left[(\phi_{23}^\dagger\phi_{23})^2\right]
+\sum_{i=12,3}\lambda_{i\phi}|\Phi_i|^2
\operatorname{Tr}(\phi_{23}^\dagger\phi_{23}).
\end{aligned}
\end{equation}
The determinant $\det\phi_{23}$ has PQ charge $(3,0)$ and is forbidden, as is $\Phi_{12}^\dagger\det\phi_{23}$. Consequently, the renormalisable interactions leave an additional anomaly-free global $U(1)$, spontaneously broken by $\langle\phi\rangle$. A simple solution is allowing $\det\phi_{23}$, this removes the extra phase while two anomalous PQ symmetries survive given by the less minimal PQ charges of \cref{tab:app_uv_2site}b. Alternatively, if the renormalisable determinant is forbidden, the lowest-dimensional scalar operator fixing this phase and preserving the minimal PQ assignments is
\begin{equation}
\Delta V_6=-\left[\frac{c_{23}}{M_*^2}(\Phi_{12}^\dagger)^3\det\phi_{23}+\mathrm{h.c.}\right].
\label{eq:app_uv_dim6}
\end{equation}
This operator admits a simple tree-level UV origin: a heavy gauge-singlet complex scalar $S_{23}$ with PQ charges $(3,0)$, which does not disrupt the axion anomaly sector or flavour deconstruction sector. The couplings of the pseudo-Nambu-Goldstone to quarks are protected by an accidental $U(2)^3$ flavour symmetry inherited from the deconstruction gauge structure, and the CKM originates from the up sector. The leading phenomenology would come from $D\rightarrow \pi a$ or down-sector processes induced at loop level. We estimate that a GeV scale mass closes the $D\rightarrow \pi a$ decay and could be safe, and certainly also TeV scale masses. For illustration purposes, even for TeV scale $\langle \phi_{23} \rangle$ (and correspondingly $\langle \Phi_{12}\rangle \sim 100\,\mathrm{TeV}$ from \cref{eq:uv_minimal_two_site}) we find the mass of the pseudo-Goldstone mode to be above GeV scale for $M_{*} \lesssim10^9\,\mathrm{GeV}$, while a TeV scale mass requires $M_* \lesssim 10^6\,\mathrm{GeV}$.

\paragraph{Renormalisable alternatives.}
Instead, we can also consider renormalisable alternatives. The same fermion content and all Yukawa couplings in Eq.~\eqref{eq:uv_minimal_two_site}, including the interactions generating CKM mixing, can be retained with either of the two PQ assignments in Table~\ref{tab:app_uv_2site}. Unlike the minimal model, some SM quarks now carry vector-like PQ charges and Table \ref{tab:app_uv_2site}a has PQ charges different from unit. In Table \ref{tab:app_uv_2site}a $\Phi_{12}$ has charge $(3,0)$ while $\phi_{23}$ retains charge $(1,0)$, and the renormalisable term $-\kappa\Phi_{12}^\dagger\det\phi_{23}+\mathrm{h.c.}$ is allowed. In Table \ref{tab:app_uv_2site}b, $\phi_{23}$ has zero PQ charge, allowing the bare determinant term $-\mu\det\phi_{23}+\mathrm{h.c.}$, with $\mu$ of mass dimension one, which is the typical coupling used in models of flavour deconstruction to lift these phases from bifundamentals. Indeed, both terms lift the additional Goldstone without affecting the messenger origin of the effective Yukawa operators.

\begin{table}[t]
\centering
\begin{minipage}[t]{0.48\linewidth}
\centering
\textbf{(a) Non-unit charges}\par\smallskip
\footnotesize
\renewcommand{\arraystretch}{1.08}
\begin{tabular}{@{}lc@{}}
\toprule
Field & $(U(1)^{\mathrm{PQ}}_{12},U(1)^{\mathrm{PQ}}_{3})$\\
\midrule
$q_{aL},u_{aR},d_{aR}$ & $(-2,0)$\\
$q_{3L},u_{3R},d_{3R}$ & $(0,0)$\\
$U_{12L}$ & $(1,0)$\\
$U_{12R}$ & $(-2,0)$\\
$U_{3L}$ & $(0,1)$\\
$U_{3R}$ & $(0,0)$\\
\midrule
$\Phi_{12}$ & $(3,0)$\\
$\Phi_3$ & $(0,1)$\\
$\phi_{23}$ & $(1,0)$\\
\bottomrule
\end{tabular}
\end{minipage}\hfill
\begin{minipage}[t]{0.48\linewidth}
\centering
\textbf{(b) PQ-neutral $\phi_{23}$}\par\smallskip
\footnotesize
\renewcommand{\arraystretch}{1.08}
\begin{tabular}{@{}lc@{}}
\toprule
Field & $(U(1)^{\mathrm{PQ}}_{12},U(1)^{\mathrm{PQ}}_{3})$\\
\midrule
$q_{aL},u_{aR},d_{aR}$ & $(0,0)$\\
$q_{3L},u_{3R},d_{3R}$ & $(1,0)$\\
$U_{12L}$ & $(1,0)$\\
$U_{12R}$ & $(0,0)$\\
$U_{3L}$ & $(1,1)$\\
$U_{3R}$ & $(1,0)$\\
\midrule
$\Phi_{12}$ & $(1,0)$\\
$\Phi_3$ & $(0,1)$\\
$\phi_{23}$ & $(0,0)$\\
\bottomrule
\end{tabular}
\end{minipage}
\caption{Alternative PQ charges for $SU(3)_{12}\times SU(3)_3$, with $a=1,2$. The Higgs and leptons are PQ neutral. Both assignments preserve the renormalisable Yukawa interactions in Sec.~4 and lift the link determinant phase with a renormalisable scalar interaction.}
\label{tab:app_uv_2site}
\end{table}

The three scalar interactions discussed above give masses to the
additional pseudo-Goldstone mode, denoted $B$ in the following. In the limit
$\langle\Phi_{12}\rangle\gg v_{23}$, these are
\begin{equation}
\begin{aligned}
\text{minimal:}\qquad
m_B^2 &\simeq
\frac{3|c_{23}|}{\sqrt{2}M_*^2}
\langle\Phi_{12}\rangle^3 v_{23},\\
\text{Table \ref{tab:app_uv_2site}a:}\qquad
m_B^2 &\simeq
\frac{3|\kappa|}{\sqrt{2}}
\langle\Phi_{12}\rangle v_{23},\\
\text{Table \ref{tab:app_uv_2site}b:}\qquad
m_B^2 &=
\frac{3|\mu|}{\sqrt{2}}v_{23}. \label{eq:app_uv_masses}
\end{aligned}
\end{equation}
In the minimal and Table \ref{tab:app_uv_2site}a models, the surviving axion contains a small component of the bifundamental phase, with mixing angles parametrically $\sim v_{23}/\langle\Phi_{12}\rangle$. The Table \ref{tab:app_uv_2site}b model has no such mixing, because the bare determinant lifts directly the bifundamental phase.

The Table \ref{tab:app_uv_2site}a assignment has a colour anomaly coefficient of three, but the corresponding discrete transformations are identified with the centre of the colour gauge group, leaving a single physical vacuum~\cite{Lazarides:1982tw}. Table \ref{tab:app_uv_2site}b also has $N_{\mathrm{DW}}=1$, since SM quarks and $U_{3L,R}$ are charged vector-like under $U(1)^{\mathrm{PQ}}_{12}$.  The different PQ charge assignments can also modify the derivative couplings of the axions to quarks, which in the minimal model do not couple directly to SM quarks but only through mixing or loops, we expand on this at the end of this section.

In both cases, the pseudo-Goldstone mode can easily have a mass at least at the deconstruction scale. In Table \ref{tab:app_uv_2site}a, maintaining $v_{23}\ll\langle\Phi_{12}\rangle$ without large cancellations in the scalar potential typically requires $|\kappa|\lesssim v_{23}/\langle\Phi_{12}\rangle$. For Table \ref{tab:app_uv_2site}b, we require $|\mu|\gtrsim v_{23}$ for order-one scalar quartics.

\paragraph{Complete deconstruction.}
For $SU(3)_1\times SU(3)_2\times SU(3)_3$, the minimal charge assignment has two additional link phases, lifted by
\begin{equation}
\Delta V_6^{(3)}=-\left[\frac{c_{12}}{M_{*,12}^2}(\Phi_1^\dagger)^3\det\phi_{12}
+\frac{c_{23}}{M_{*,23}^2}(\Phi_2^\dagger)^3\det\phi_{23}+\mathrm{h.c.}\right].
\label{eq:app_uv_3site_dim6}
\end{equation}
A separate heavy singlet $S_{12}$ or $S_{23}$ of PQ charge $(3,0,0)$ or $(0,3,0)$, respectively, UV-completes each operator above. Because $v_{12}$ must be much larger than the TeV scale due to coloron flavour bounds, the new pseudo-Goldstone mode from $\phi_{12}$ is typically much heavier than the one from $\phi_{23}$ discussed before.

\begin{table}[t]
\centering
\begin{minipage}[t]{0.48\linewidth}
\centering
\textbf{(a) Non-unit charges}\par\smallskip
\footnotesize
\renewcommand{\arraystretch}{1.08}
\begin{tabular}{@{}lc@{}}
\toprule
Field & $(U(1)^{\mathrm{PQ}}_{1},U(1)^{\mathrm{PQ}}_{2},U(1)^{\mathrm{PQ}}_{3})$\\
\midrule
$q_{1L},u_{1R},d_{1R}$ & $(-2,-2,0)$\\
$q_{2L},u_{2R},d_{2R}$ & $(0,-2,0)$\\
$q_{3L},u_{3R},d_{3R}$ & $(0,0,0)$\\
$U_{1L}$ & $(1,-2,0)$\\
$U_{1R}$ & $(-2,-2,0)$\\
$U_{2L}$ & $(0,1,0)$\\
$U_{2R}$ & $(0,-2,0)$\\
$U_{3L}$ & $(0,0,1)$\\
$U_{3R}$ & $(0,0,0)$\\
\midrule
$\Phi_1$ & $(3,0,0)$\\
$\Phi_2$ & $(0,3,0)$\\
$\Phi_3$ & $(0,0,1)$\\
$\phi_{12}$ & $(1,0,0)$\\
$\phi_{23}$ & $(0,1,0)$\\
\bottomrule
\end{tabular}
\end{minipage}\hfill
\begin{minipage}[t]{0.48\linewidth}
\centering
\textbf{(b) PQ-neutral $\phi_{12,23}$}\par\smallskip
\footnotesize
\renewcommand{\arraystretch}{1.08}
\begin{tabular}{@{}lc@{}}
\toprule
Field & $(U(1)^{\mathrm{PQ}}_{1},U(1)^{\mathrm{PQ}}_{2},U(1)^{\mathrm{PQ}}_{3})$\\
\midrule
$q_{1L},u_{1R},d_{1R}$ & $(0,0,0)$\\
$q_{2L},u_{2R},d_{2R}$ & $(1,0,0)$\\
$q_{3L},u_{3R},d_{3R}$ & $(1,1,0)$\\
$U_{1L}$ & $(1,0,0)$\\
$U_{1R}$ & $(0,0,0)$\\
$U_{2L}$ & $(1,1,0)$\\
$U_{2R}$ & $(1,0,0)$\\
$U_{3L}$ & $(1,1,1)$\\
$U_{3R}$ & $(1,1,0)$\\
\midrule
$\Phi_1$ & $(1,0,0)$\\
$\Phi_2$ & $(0,1,0)$\\
$\Phi_3$ & $(0,0,1)$\\
$\phi_{12}$ & $(0,0,0)$\\
$\phi_{23}$ & $(0,0,0)$\\
\bottomrule
\end{tabular}
\end{minipage}
\caption{PQ charges for the two renormalisable scalar completions of $SU(3)_1\times SU(3)_2\times SU(3)_3$. All gauge representations are those of the minimal model in Sec.~4; only PQ assignments change. The SM quarks carry the same charges for left- and right-handed components of each family.}
\label{tab:app_uv_3site}
\end{table}

The two renormalisable alternatives extend straightforwardly, with charges listed in Table~\ref{tab:app_uv_3site}, leading to the following phase-lifting interactions
\begin{equation}
\begin{aligned}
\text{Table \ref{tab:app_uv_3site}a:}\quad&\Delta V=-\left[\kappa_{12}\Phi_1^\dagger\det\phi_{12}
+\kappa_{23}\Phi_2^\dagger\det\phi_{23}+\mathrm{h.c.}\right],\\
\text{Table \ref{tab:app_uv_3site}b:}\quad&\Delta V=-\left[\mu_{12}\det\phi_{12}
+\mu_{23}\det\phi_{23}+\mathrm{h.c.}\right].
\end{aligned}
\label{eq:app_uv_3site_ren}
\end{equation}
In both models, the masses of the two additional pseudo-Nambu-Goldstone modes follow from the corresponding expressions in Eq.~\eqref{eq:app_uv_masses}, using $\langle\Phi_1\rangle$ and $v_{12}$ for the $\phi_{12}$ phase, and $\langle\Phi_2\rangle$ and $v_{23}$ for the $\phi_{23}$ phase. The renormalisable Yukawa interactions and flavour--PQ scale correlations of \cref{sec:UV_completions} are preserved, leaving precisely three anomalous axions
at energies below the masses of these additional pseudoscalars, while domain wall numbers remain unity.

\paragraph{Fermion couplings and flavour-violation.}

Here we discuss the couplings of axions to SM fermions, where flavour-violating effects are induced at tree-level in the axion sector after integrating out the heavy fermions. Following Ref.~\cite{Palavric:2026vej}, we see that these effects come from the matching of the VLFs to dimension-7 operators in the axion EFT. At leading order, after EWSB, these operators generate the usual dimension-5 fermion coupling
\begin{align}
\mathcal L_{\rm eff}\supset
-\frac{\partial_\mu a_i}{f_i|M_i|^2}
(\bar q_{iL}\tilde H)\,
\lambda_i\lambda_i^\dagger\gamma^\mu
(\tilde H^\dagger q_{iL}) \longrightarrow
\sum_i\frac{\partial_\mu a_i}{f_i}\,
\overline{\boldsymbol u}_L\gamma^\mu C^u_{a_i,L}\boldsymbol u_L, 
\end{align}
with $\lambda_i$ couplings defined in Eq.~\eqref{eq:uv_minimal_lagrangian}, and with the Wilson Coefficients for the two scenarios of flavour deconstruction given by
\begin{align}
SU(3)_{12}\times SU(3)_3:\qquad
C^u_{a_{12},L}
&\simeq
-\frac{v_{\rm EW}^2}{2|M_{12}|^2}
\begin{pmatrix}
\lambda_{12}\lambda_{12}^\dagger & 0\\
0 & 0
\end{pmatrix},
 \quad C^u_{a_3,L}\simeq -\frac{v_{\rm EW}^2|\lambda_3|^2}{2|M_3|^2}\,P_3 ,\\
SU(3)_1\times SU(3)_2\times SU(3)_3:\qquad C^u_{a_i,L}&\simeq-\frac{v_{\rm EW}^2|\lambda_i|^2}{2|M_i|^2}\,P_i,\qquad i=1,2,3 .
\end{align}
Here $\lambda_{12}=(\lambda_1,\lambda_2)^T$, and $P_i$ projects onto the $i$th quark generation in the interaction basis. For this UV extension, RH and down quarks get no leading interaction.

Since CKM mixing originates entirely in the up sector, the coefficients in the quark mass basis are $\widehat C^u_{a_i,L}=V_{\rm CKM}C^u_{a_i,L}V_{\rm CKM}^\dagger$. In the partial deconstruction, the same $\lambda_{12}$ controls the $a_{12}$ current and the light-to-top Yukawa entries. Consequently, the leading light-quark coefficients satisfy
\begin{align}
\bigl[\widehat C^u_{a_{12},L}\bigr]_{cc}
&\simeq -\frac{m_t^2|V_{cb}|^2}
{|\kappa_{12,3}\langle\phi_{23}\rangle|^2},
&
\frac{\bigl[\widehat C^u_{a_{12},L}\bigr]_{uc}}
{\bigl[\widehat C^u_{a_{12},L}\bigr]_{cc}}
&\simeq \frac{V_{ub}}{V_{cb}} .
\end{align}
The $uu$ entry is suppressed relative to $cc$ by $|V_{ub}/V_{cb}|^2$, while $a_3$ couples predominantly to the top quark.

In the complete deconstruction, the dominant diagonal entries for $a_1$, $a_2$ and $a_3$ are $uu$, $cc$ and $tt$, respectively. The off-diagonal adjacent-generation entries are suppressed by one power of the corresponding link ratio, of order $|V_{us}|$ or $|V_{cb}|$. Their coefficients receive contributions from both the quark rotation and the link corrections to the matching. Finally, since $M_i\simeq y_i f_i/\sqrt{2}$, the dimensionful diagonal couplings scale as $|\lambda_i/y_i|^2v_{\rm EW}^2/f_i^3$. The couplings of each axion mass eigenstate follow by rotating these site contributions to the axion mass basis, so even a small admixture of the site with the smaller decay constant can dominate the fermion coupling.

Although these couplings are generally suppressed, the axion decay constants can be low enough for their effects to be observable. In this scenario, charm decays may provide a direct probe of the axion couplings~\cite{Carmona:2021seb,Hiller:2025zgr}, while couplings to the top quark can induce flavour-violating interactions in the down sector at loop level~\cite{Choi:2017gpf,Gavela:2019wzg,Bauer:2020jbp}. This phenomenology has been studied extensively for QCD axions~\cite{Bjorkeroth:2018dzu,MartinCamalich:2020dfe,DiLuzio:2023ndz,Alonso-Alvarez:2023wig} and for ALPs~\cite{Bauer:2021mvw,Alda:2025uwo}. More recently, Ref.~\cite{Palavric:2026vej} explored the relation between heavy-fermion phenomenology and the ALP Wilson coefficients, a connection of which our model is a concrete example.

\bibliographystyle{JHEP}
\bibliography{Refs}

\end{document}